\documentclass[11pt,a4paper]{article}
\pdfoutput=1 
\usepackage{jheppub}
\usepackage[utf8]{inputenc}
\usepackage{amsmath,amssymb,amsthm}
\usepackage{physics,mathtools,float}
\usepackage{hyperref}
\usepackage{caption}
\usepackage{subcaption}
\usepackage{graphicx,xcolor}

\usepackage{colortbl}
\usepackage{hyperref}
\hypersetup{
    colorlinks=true,
    linkcolor=blue,
    filecolor=blue,      
    urlcolor=blue,
    citecolor=red}

\def\CH{\mathcal{H}}

\def\CN{\mathcal{N}}
\def\CO{\mathcal{O}}

\renewcommand{\Im}{\operatorname{Im}}
\renewcommand{\Re}{\operatorname{Re}}

\title{Stringy corrections to the bouncing singularity and its resolution in a hyperbolic black hole near the Rindler temperature}
\author{Sa\v{s}o Grozdanov}
\affiliation{Faculty of Mathematics and Physics, University of Ljubljana, SI-1000, Ljubljana, Slovenia}
\affiliation{Higgs Centre for Theoretical Physics, University of Edinburgh, Edinburgh, EH8 9YL, Scotland}

\abstract{I investigate how the singularity of a black hole is seen in a dual thermal two-point function and how its imprint is resolved. I study a scalar operator in four-dimensional $\mathcal N = 4$ supersymmetric Yang-Mills theory with $N$ colours and 't Hooft coupling $\lambda$ on hyperbolic space $H^3$. At the Rindler temperature, $\beta = 1/T = 2\pi$, the bulk geometry has no curvature singularity and the analytically continued retarded correlator is regular at $\tau = \pi$ for all $N$ and $\lambda$. In the classical dual, heating the state gives a black hole with a spacelike curvature singularity. The two bouncing geodesics predict singularities in the correlator at times that approach $\tau = \pi$ as $\beta \to 2\pi$. I then ask whether the leading change in the correlator, which is quadratic in $\beta - 2\pi$, is singular at this separation. In the planar limit ($N \to \infty$) and at small $\lambda$, the first singularity appears as a logarithm at two loops. At $\lambda = \infty$, Einstein gravity gives a fifth-order pole, while the $\alpha'^3$ correction to supergravity gives an eleventh-order pole. Most importantly, however, after resumming the leading tree-level string contributions to all orders in $\alpha' = \lambda^{-1/2}$, I find that the leading change in the correlator is finite and smooth at $\tau = \pi$. The bouncing singularity is thus resolved, and expanding in $\alpha'$ reproduces both poles, including their coefficients. Finally, assuming convergence of the thermal OPE on $H^3$, I find that at finite $N$ and any fixed temperature above the Rindler temperature, the continued retarded correlator is regular at both bouncing times. The leading semiclassical instanton contribution to the coefficient of $(\beta - 2\pi)^2$ nevertheless has a pole at $\tau = \pi$, although the expansion about the instanton breaks down before this time is reached.}

\usepackage{etoolbox}
\let\printcontents\tableofcontents
\makeatletter
\renewcommand{\tableofcontents}{%
 \begingroup
 \renewcommand{\baselinestretch}{1}\small
 \patchcmd{\l@section}{1.0em \@plus\p@}{.50em \@plus\p@}{}{}%
 \printcontents
 \endgroup}
\makeatother
\renewcommand{\afterTocRuleSpace}{\clearpage}

\begin{document}
\maketitle

\section{Introduction and summary}

Understanding the physics of gravity and spacetime near singularities is one of the central open problems in theoretical physics, and also one of the most important reasons for seeking a theory of quantum gravity that allows for concrete calculations. While string theory allows for finite and controllable calculations in a theory of quantum gravity, doing so in spacetimes with a classical curvature singularity is currently not doable in practice, with one of the reasons being our inability to quantise strings in generic black-hole target spaces.
Hence, a seemingly simple question such as ``what does an observer falling into a black hole experience as he or she approaches the singularity?'' remains an open problem. Nevertheless, some understanding of regions of spacetime with large curvature can be obtained with the help of the holographic duality (AdS/CFT correspondence) \cite{Maldacena:1997re,Gubser:1998bc,Witten:1998qj}. In particular, this can be done using the dual conformal field theory (CFT) observables. Hence, a `dual' question to the resolution of a singular geometry can be to ask whether the black-hole singularity leaves an identifiable imprint on a (dual) boundary observable, and what becomes of that imprint as the classical bulk approximation is relaxed.

One such observable is a two-point function of CFT operators in the state dual to a two-sided AdS-Schwarzschild black hole. There, a spacelike geodesic can join its two boundaries, with its turning point behind the horizon. As the energy of the geodesic increases, the turning point approaches the curvature singularity, the two legs become
null, and the time separation of their boundary endpoints approaches a finite (complex) value \cite{Fidkowski:2003nf,Festuccia:2005pi} (see also Refs.~\cite{Ceplak:2024bja,Dodelson:2025jff,Grozdanov:2026cut}). This limiting trajectory is called a \emph{bouncing geodesic}, and the separation of its endpoints is the \emph{bouncing time}. Why is this time visible in a boundary correlator? For a scalar field in Einstein gravity, the Hadamard form of the retarded propagator gives a singularity on the lightcone of its source. This singularity propagates along bulk null geodesics. When the endpoints are taken to the AdS boundary, their separation therefore fixes the location of a singularity of the boundary retarded correlator \cite{Grozdanov:2026cut,Grozdanov:2026ktq}. For the bouncing geodesic, this is a singularity at complex time, referred to as the \emph{bouncing singularity}, and the arguments for the existence of such singularities in the CFT correlator are independent of the operator dimension.

There are now several ways to identify the bouncing time. For the AdS black
brane, it can be read from the contribution of the energy-momentum tensor and its
composites to the boundary operator product expansion (OPE)
\cite{Ceplak:2024bja}, or from the large-frequency behaviour of a thermal spectral function \cite{Afkhami-Jeddi:2025wra,Jia:2025jbi,Jia:2026ryl}. More recently, Ref.~\cite{Jia:2026qvp} related the bouncing time, the highly damped quasinormal modes and the large-order behaviour of the multi-stress-tensor OPE coefficients to the same bulk action, and Ref.~\cite{Valach:2026xjk} showed how the quasinormal spectrum also determines the exponent and the coefficient of the singularity at zero spatial separation. A bouncing singularity has also been found in thermal correlators on a Wilson line \cite{Giombi:2026kdz}. Even outside AdS, the bouncing time of a certain `boundary correlator' can be encoded in the spacing of highly damped quasinormal modes when the black hole is enclosed in a reflecting cavity \cite{Grozdanov:2026ktq,Grozdanov:2026lnc}. These results suggest a further question. What becomes of the bouncing singularity of Einstein gravity at finite string length or upon including quantum gravity corrections?

In this paper, I address this question in the prototypical holographic theory. Specifically, I compute a thermal two-point function in four-dimensional (4$d$)
$\mathcal N = 4$ supersymmetric Yang-Mills theory (SYM) with gauge group $SU(N)$
and 't Hooft coupling $\lambda = g_{\rm YM}^2N$.
I place the theory on the unit hyperbolic space $H^3$, which allows for an exact starting point for the analysis. At the
Rindler inverse temperature $\beta = 2\pi$, the thermal state is conformally equivalent to
the vacuum restricted to a ball \cite{Casini:2011kv}. At infinite $N$ and
infinite $\lambda$, the corresponding bulk geometry is a wedge of pure
AdS. Heating the state then produces a hyperbolic black hole of positive mass, with a spacelike curvature singularity analogous to that of the AdS-Schwarzschild black hole and planar black brane. Let $\tau$ denote the (complexified) Euclidean time separation between the two boundary insertions. The bouncing geodesic that approaches the future singularity and its time reverse, which approaches the past singularity, give the two complex separations $\tau_+$ and $\tau_-$ (stated below in Eq.~\eqref{eq:bounce-time}). As $\beta \to 2\pi$, both bouncing times approach $\tau = \pi$, halfway around the thermal circle. Then, I study the leading change in the retarded scalar correlator as the state is heated away from the Rindler temperature.
In Einstein gravity, which is dual to the $\CN = 4$ SYM at infinite $N$ and infinite $\lambda$, this change has a pole at the common bouncing time. Most importantly, however, when planar stringy effects are included that are resummed to all orders in $\alpha'$, the correlator becomes smooth.

To make these statements more precise, consider a scalar operator $\mathcal O$ whose conformal
dimension is protected by supersymmetry and is  $\Delta = 2$ for all $\lambda$. I denote its
Euclidean two-point function by
$G_\beta(\tau) = \langle\mathcal O(\tau)\mathcal O(0)\rangle_\beta$, with the two operators
inserted at the same point on $H^3$ and separated by a Euclidean time $0 < \tau < \beta$. At the
Rindler temperature, the conformal map to the vacuum fixes this correlator at every separation. In the
normalisation in which $\langle\mathcal O(x)\mathcal O(0)\rangle_{\rm vac} = |x|^{-4}$, one finds
\begin{equation}
 G_{2\pi}(\tau) = \frac{1}{ \left[ 2\sin(\tau/2) \right]^4 }. 
 \label{eq:intro-vac}
\end{equation}
Since the bouncing singularity is directly observable in the real-time, retarded Green's function \cite{Grozdanov:2026cut}, I will focus on this correlator, which encodes causal linear response. It is defined by 
\begin{equation}
 G^R_\beta(t) = i\theta(t)\langle[\mathcal O(t), \mathcal O(0)]\rangle_\beta .
\end{equation}
With the choice of the sign (opposite to that of Ref.~\cite{Son:2002sd}),  the spectral function is $\rho_\beta = 2  \Im G^R_\beta$ in frequency space. It is this positive-time expression (where $\theta(t) = 1$)
that I continue to $t = i\tau$, along the path shown in Figure~\ref{fig:path}. The ordinary
Euclidean ordering of scalar operators is regular near $\tau = \pi$. At the Rindler temperature,
the two orderings in the commutator agree at separated times. Exchanging
the insertions takes $\tau$ to $-\tau$ in Eq.~\eqref{eq:intro-vac},
and the fourth power of the sine is single-valued and even. Thus,
$G^R_{2\pi}(i\pi) = 0$, even though each ordering gives $1/16$. I  then vary $\beta$ while keeping the insertion times fixed, so as to `measure' the response to the changes of the state alone.

It is useful to see what the first temperature derivative computes. Differentiating the thermal
trace with respect to $\beta$ inserts the Hamiltonian. At $\beta = 2\pi$, this gives an integral
of the vacuum three-point function of the energy-momentum tensor and two scalars, {which} is fixed by the conformal
Ward identity \cite{Osborn:1993cr}. For the Hamiltonian defined by the integral of the conformal
energy-momentum tensor, the Euclidean correlator, for example, gives
\begin{equation}
 \left.\partial_\beta  G_\beta( \pi )\right|_{\beta = 2\pi} = -\frac{1}{12\pi}.
 \label{eq:intro-ward}
\end{equation}
At zero coupling, the choice of Hamiltonian in this calculation matters
because the free conformal scalar has a surface term
\cite{Lee:2014zaa}. For the
retarded correlator, one must take the difference of the two orderings
of the same integrated three-point function. Section~\ref{sec:heating}
shows that these are equal for $0 < \tau < \pi$ and that both tend to the value in Eq.~\eqref{eq:intro-ward} as $\tau \to \pi^-$. The first derivative of $G^R_\beta(i\tau)$ at $\beta = 2\pi$ therefore vanishes also in this limit. Thus, as the state is heated by an infinitesimal amount above the Rindler temperature, the retarded correlator is given to leading order by
\begin{equation}
 G^R_\beta(i\tau) = \frac{(\beta - 2\pi)^2}{2}
  \left. \partial_\beta^2 G^R_\beta( i \tau)\right|_{\beta = 2\pi}
  +O\big((\beta - 2\pi)^3\big).
 \label{eq:intro-heat}
\end{equation}
Here, differentiating the thermal trace twice inserts two copies of the Hamiltonian, so the leading term in $G^R_\beta$ can be calculated from a vacuum four-point function of two energy-momentum tensors and two scalars (schematically, $\partial_\beta^2 G^R_\beta \sim \langle HH\CO\CO \rangle$). In the expressions below, I keep the leading term in $G^R_\beta$, of order $(\beta - 2\pi)^2$ at fixed $\tau < \pi$, and only then approach the limiting bouncing time from below, writing $\delta = \pi - \tau$. All of the details behind the statements discussed above are presented in Sections~\ref{sec:setup} and \ref{sec:ordering}.

Consider first the planar limit $N \to \infty$ of the theory. At weak coupling, the
one-loop contribution to the leading change in $G^R_\beta$ is finite at $\delta = 0$. The first
singularity appears at two loops, in the imaginary part of the
retarded correlator (see Section~\ref{sec:weak}). On the other hand, at infinite coupling ($\lambda \to \infty$), the holographic calculation from Einstein gravity predicts a pole (see Section~\ref{sec:einstein}). The leading singularities found perturbatively in $\lambda \ll 1$ and at infinite coupling are:
\begin{align}
\lambda \ll 1: \qquad G^R_\beta(i\tau)
 &\sim (\beta - 2\pi)^2    \frac{i\lambda^2}{2048\pi^2} \ln\delta , \\
\lambda \to \infty: \qquad G^R_\beta(i\tau)
 &\sim \frac{(\beta - 2\pi)^2}{16  \delta^5} ,
\end{align}
for $\tau = \pi - \delta$, with $\delta \ll 1$.

What happens to the $\lambda \to \infty$ Einstein gravity pole when stringy corrections are included in the calculation of the dual CFT correlator? In units of the AdS radius, the string length is $\ell_s = \sqrt{\alpha'} =  \lambda^{-1/4}$. In the bulk, the vacuum four-point function describes the scattering of two scalar perturbations and two gravitational perturbations at a right angle. At a time separation $\delta$ from the bouncing time, the dominant contribution to the correlator comes from bulk energies of order $1/\delta$. Thus, when $\delta$ is of order the string length $\ell_s$, the scattering energy is of order $1/\ell_s$, and massive string states can be excited. At tree level
in string theory, taking $\ell_s =  \lambda^{-1/4}$ small with $z = \delta/\ell_s = \delta \lambda^{1/4}$ fixed, the dual retarded correlator at large $\lambda$ can be expressed as (see Section~\ref{sec:string})
\begin{equation}\label{eq:intro-profile1}
\lambda \gg 1: \qquad G^R_\beta(i\tau) \simeq \frac{(\beta - 2\pi)^2}{16 } \lambda^{5/4} F(z),
\end{equation}
where $F$ is obtained by integrating the string scattering amplitude over the energy. Most importantly, at the bouncing time $z = \delta \lambda^{1/4} = 0$, $F$ is both finite and smooth, giving
\begin{equation}\label{eq:intro-profile2}
 F(0) = 0.00336306 - 0.02090584 \, i .
\end{equation}
Thus, $G_\beta^R$ in Eq.~\eqref{eq:intro-heat} has a
smooth leading string result precisely where the perturbative calculation in $\lambda$ and $1/\sqrt{\lambda}$ resulted in singularities. To recover the strongly coupled (classical supergravity) result, one needs to take the limits $\ell_s \ll \delta \ll 1$ in the same integral expression for $F$, which then recovers a series expansion $F(z) \sim z^{-5} + 75600 \, \zeta(3)z^{-11} + \cdots $, and gives the retarded correlator
\begin{equation}\label{eq:intro-match}
\lambda \gg 1: \qquad G^R_\beta(i\tau) \sim \frac{(\beta - 2\pi)^2}{16} \left[\frac{1}{\delta^5} + \frac{75600\zeta(3)}{\lambda^{3/2}\delta^{11}}  + \cdots\right] ,
\end{equation}
matching precisely the Einstein gravity result and the leading $\alpha'^3 = 1/\lambda^{3/2}$-dependent supergravity correction.\footnote{For details regarding the $\alpha'^3$-corrected theory, see Refs.~\cite{Gubser:1998nz,Paulos:2008tn,Buchel:2004di,Grozdanov:2014kva,Grozdanov:2016vgg}.} Details will be discussed below in Sections~\ref{sec:iib} and \ref{sec:string}, with Figure~\ref{fig:profile} comparing both approximations with the resummed stringy result. Note that this calculation determines the leading behaviour for large $\lambda$ at fixed $z$, and that whether the leading term in $G^R_\beta$ stays regular at arbitrary fixed $\lambda$ remains an open question, which is beyond the scope of this work. It is also worth noting that, as will be shown in Section~\ref{sec:geo-limit}, the geodesic analysis in a type IIB supergravity-corrected background is by itself insufficient for determining the subleading pole with $\delta^{-11}$ scaling from a simple $\lambda$-dependent shift of the bouncing time.

The mechanism behind the stringy resolution in Eqs.~\eqref{eq:intro-profile1}--\eqref{eq:intro-profile2} has a precedent  in the physics of vacuum AdS four-point
functions. If the four bulk excitations meet at a point, a local gravitational interaction can give a
singular boundary correlator \cite{Gary:2009ae,Maldacena:2015iua}. Strings scatter increasingly
weakly at high energy and fixed angle \cite{Maldacena:2015iua,Gross:1987kza}, which makes the corresponding string
integral finite. Here, it is precisely the two Hamiltonian insertions in \eqref{eq:intro-heat}
that allow this mechanism to be seen in a thermal two-point function, and that fix the
normalisation of its smooth limit. Related examples include the smoothing of thermal correlators
in the Sachdev--Ye--Kitaev model \cite{Dodelson:2025jff,Buric:2026qsp} and the smoothing of the
reflection amplitude in the exact worldsheet description of near-extremal NS5 branes
\cite{Buric:2026sit}.

One can also hold the temperature fixed above the Rindler value and ask about
the two distinct bouncing times of that black hole. As shown in
Section~\ref{sec:finite-rank}, at $N \to \infty$, the
one-loop correction at weak coupling remains regular at both times, however, no analysis to higher loops is attempted here. At finite $N$, one can ask the same question
about the full correlator. In flat space, Komargodski showed that the
thermal OPE can be continued to the bouncing time of the dual black brane
and that the correlator is regular there \cite{Komargodski:2026oob}.
A complementary calculation in Liouville theory relates smoothing at
finite central charge to the quasinormal spectrum \cite{Liu:2026luf}.
Here, the conformal map from the hyperbolic cylinder gives an explicit
domain in which the thermal OPE can be continued. For every fixed
$0 < \beta < 2\pi$, both classical bouncing times lie strictly inside this
domain. Assuming convergence of the Euclidean OPE in the thermal state,
the two scalar orderings are therefore regular at both times, and so is
their difference in $G^R_\beta$, for finite $N$ and any $\lambda$
(see Section~\ref{sec:finite-rank}).

Why, then, is a separate calculation still required  near the Rindler temperature in order to provide a complete picture of the singularity structure? The reason is that as $\beta \to 2\pi$, the two bouncing times meet precisely on the boundary of the OPE domain. Convergence in its interior does therefore not tell us whether the term of order $(\beta - 2\pi)^2$ in Eq.~\eqref{eq:intro-heat} is regular at that boundary. What explicit calculations in Section~\ref{sec:string-loop} show is that  at strong coupling, the first closed-string loop adds $g_s^2F_{\rm loop}$ to $F$, where $g_s = \lambda/(4\pi N)$, and $F_{\rm loop}(0)$ is finite. In the coefficient of $(\beta - 2\pi)^2$, however, the leading instanton contribution has a pole proportional to $e^{-8\pi^2N/\lambda} \cos\theta_{\rm YM}/\delta^{11}$, where $\theta_{\rm YM}$ is the Yang-Mills vacuum angle. At fixed $\lambda$ and $\delta > 0$, this contribution is exponentially suppressed as $N \to \infty$. At finite $N$, however, the first correction from fluctuations about the instanton becomes as large as the leading term before $\delta$ reaches zero. It therefore remains an open question whether the pole survives in the leading term of $G^R_\beta$ near the Rindler temperature at finite $N$ (see Section~\ref{sec:instanton}). 

\section{The thermal correlator and the classical bouncing times}\label{sec:setup}

\subsection{The four-dimensional theory and the two-point function}

Throughout this work, I consider 4$d$ $\mathcal N = 4$ supersymmetric Yang-Mills theory
with gauge group $SU(N)$ and 't Hooft coupling $\lambda = g_{\rm YM}^2N$.
Space is the unit 3$d$ hyperbolic space $H^3$, and the
Lorentzian (boundary) metric is $ds^2_{\rm bdry} = -dt^2 + dH_3^2$.
The theory contains a gauge field $A_\mu$, six real scalars $X_I$ and
four Weyl fermions $\psi^A$, all in the adjoint representation of $SU(N)$.
Of the local operators made from these fields, I will study the Hermitian
scalar $\mathcal O \propto\operatorname{tr}(X_1^2 - X_2^2)$ with conformal dimension $\Delta =
2$ fixed by supersymmetry for all $\lambda$. The remaining normalisation is fixed by requiring
that its flat space vacuum two-point function
be $\langle\mathcal O(x)\mathcal O(0)\rangle_{\rm vac} = |x|^{-4}$.

The observable of interest is the thermal two-point function of $\mathcal O(t, \bf{x}) $ at a
single spatial point. Let $H$ be the Hamiltonian that generates translations
in time $t$, and let $\beta = 1/T$ be the inverse temperature. In Euclidean
time $\tau$, the two insertions divide a circle of circumference $\beta$ into
intervals of lengths $\tau$ and $\beta - \tau$. Suppressing spatial dependence, the correlator is then given by the trace
\begin{equation}
 G_\beta(\tau)
 = \frac{1}{Z_\beta}\operatorname{Tr}
   \big(e^{-(\beta - \tau)H} \mathcal O \, e^{-\tau H} \mathcal O\big),
 \qquad
 Z_\beta = \operatorname{Tr}e^{-\beta H}, \qquad 0 < \tau < \beta .
 \label{eq:response}
\end{equation}
Note that $H$ is given in terms of the conformal energy-momentum tensor as the spatial
integral over the energy density $T^{00}$. The thermal trace on the hyperbolic space $H^3$ may
be regulated in a finite volume, with the regulator removed after division by $Z_\beta$.

To fix the normalisation of the gauge coupling in this correlator, I use
Hermitian colour
generators with $\operatorname{tr}(T^aT^b) = \delta^{ab}/2$ and
$D_\mu = \nabla_\mu - i[A_\mu,\, \cdot \,]$, where $\nabla_\mu$ includes the
spin connection for the fermions. The field strength is
$F_{\mu\nu} = \partial_\mu A_\nu - \partial_\nu A_\mu - i[A_\mu, A_\nu]$.
In Lorentzian signature, at zero vacuum angle, the action on curved hyperbolic space is
\begin{align}
 S_{\rm YM} = {}&\frac{2}{g_{\rm YM}^2} \int d^4x \, \sqrt{-g} \,
 \operatorname{tr}\bigg[
  -\frac14 F_{\mu\nu}F^{\mu\nu}
  -\frac12 D_\mu X_I D^\mu X_I
  -\frac{R^{(4)}}{12}X_I X_I \nonumber\\
 &\qquad {} + \frac14[X_I, X_J][X_I, X_J]
  +i\psi_A^\dagger\bar\sigma^\mu D_\mu\psi^A
  -\big(\psi^A[\Phi_{AB}, \psi^B] + \mathrm{h.c.} \big)\bigg] .
 \label{eq:ym-action}
\end{align}
Here, $\mu, \nu$ are 4$d$ spacetime indices, $I, J = 1, \ldots, 6$
label the scalars and $A, B = 1, \ldots, 4$ label the fermions. The scalar
curvature is $R^{(4)} = -6$, and its coefficient is fixed by conformal
invariance \cite{Aharony:1999ti,Lee:2014zaa}. In the Yukawa interaction,
the six real scalar fields $X_I$ are written as the entries of an antisymmetric
matrix $\Phi_{AB}$ in the fermion indices $A, B$. In the convention used in
Eq.~\eqref{eq:ym-action}, its entries are defined by
\begin{equation}
 \Phi_{i4} = \tfrac12(X_i + iX_{i + 3}), \qquad
 \Phi_{ij} = \epsilon_{ijk}\Phi_{k4}^{\dagger}, \qquad
 \Phi_{BA} = -\Phi_{AB},
 \qquad i, j, k = 1, 2, 3 ,
\end{equation}
with $\epsilon_{123} = 1$. Thus, for example, the scalar multiplying the first
and fourth fermions is $\Phi_{14} = (X_1 + iX_4)/2$.
The two Weyl indices in this term are contracted
with the antisymmetric spinor tensor, and $\mathrm{h.c.}$ denotes the Hermitian
conjugate. In an orthonormal frame,
$\bar\sigma^\mu = (1, -\boldsymbol\sigma)$, with $\boldsymbol\sigma$ the
three Pauli matrices.

A nonzero Yang-Mills vacuum angle adds the Euclidean term
\begin{equation}
 S_\theta^{\rm E} = -i\theta_{\rm YM} \, k, \qquad
 k = \frac{1}{8\pi^2} \int\operatorname{tr}(F\wedge F).
 \label{eq:theta-action}
\end{equation}
With this normalisation, a self-dual instanton of unit charge on flat
Euclidean space has action $8\pi^2/g_{\rm YM}^2 - i\theta_{\rm YM}$. The contributions from
the instantons to the correlator will only be considered in Section~\ref{sec:instanton}.

The main reason for considering $\CN = 4$ SYM on hyperbolic space is the existence of a
special Rindler temperature at which \eqref{eq:response} is known for any
$N$ and $\lambda$. Indeed, at $\beta = 2\pi$, the thermal state is conformally
equivalent to the Minkowski vacuum restricted to a ball
\cite{Casini:2011kv}. To see what this implies for $G_{2\pi}$, place the
operators at ${\bf x} = 0$ and at Euclidean times $u = \pm \tau/2$.
At the spatial origin, Eq.~\eqref{eq:thermal-ball-map} below gives
\begin{equation}
 x^0 = \pm \tan(\tau/4), \qquad
 \left.\frac{dx^0}{du}\right|_{u = \pm \tau/2}
 = \frac{1}{1 + \cos(\tau/2)},
\end{equation}
where the second expression is the Weyl factor relating flat distances
to cylinder distances at either insertion. Transforming the vacuum two-point function of a scalar operator then gives
\begin{equation}
 G_{2\pi}(\tau)
 = \frac{1}{[1 + \cos(\tau/2)]^4} \, \frac{1}{[2\tan(\tau/4)]^4}
 = \frac{1}{[2\sin(\tau/2)]^4} .
\end{equation}
Importantly, the correlator is finite halfway around the thermal
circle: $G_{2\pi}(\pi) = 1/16$.

The idea is now to `heat' the state, so that $\beta = 1/T < 2\pi$, and study the resulting
change in the analytic structure. To do this, I will use two related correlators. The
first is the ordinary two-sided correlator,
\begin{equation}
 G_{12}(t) = G_\beta(\beta/2 + it),
\end{equation}
where the half-period separates the
two boundaries of the eternal black hole in the bulk description.
The second, and more important for the discussion of singularities (see
Refs.~\cite{Grozdanov:2026cut,Grozdanov:2026ktq,Grozdanov:2026lnc}), is the retarded correlator,
\begin{equation}
 G^R_\beta(t) = i\theta(t)\langle[\mathcal O(t), \mathcal O(0)]\rangle_\beta,
\end{equation}
continued from $t > 0$ to $t = i\tau$. The question is then whether the continued
retarded correlator $G_\beta^R(t)$ develops a bouncing singularity at the time predicted by
the bulk geodesic, and in what regime of the theory that happens. In
Section~\ref{sec:ordering}, this analytic continuation will be defined more carefully in the CFT.

\subsection{The hyperbolic black hole and the infinite-\texorpdfstring{$N$}{N} CFT at infinite coupling}\label{sec:geometry}

I now take the planar limit, $N \to \infty$ at fixed $\lambda$, followed
by $\lambda \to \infty$. In this limit, the bulk metric dual to the thermal
state is determined by 5$d$ Einstein gravity with a negative
cosmological constant (see, e.g., Ref.~\cite{Aharony:1999ti}). Setting the
AdS radius to one, the Einstein-Hilbert action is
\begin{equation}
 I_5 = \frac{1}{16\pi G_5} \int d^5x \, \sqrt{-g} \, (R + 12) .
\end{equation}
Here, $G_5$ is the 5$d$ Newton's constant. For fixed boundary
metric, the action also includes the Gibbons-Hawking term
$(8\pi G_5)^{-1}\int_{\partial M} \sqrt{-h} \, K$ and local counterterms,
where $h$ is the induced metric and $K$ the trace of its extrinsic
curvature. The bulk field equation is $R_{ab} = -4g_{ab}$, and a static hyperbolic black hole solution
with spatial $H^3$ can be written as
\begin{equation}
 ds^2 = -f(r) \, dt^2 + \frac{dr^2}{f(r)} + r^2 dH_3^2, \qquad
 f(r) = r^2 - 1 - \frac{\mu}{r^2}, \qquad \mu = r_h^2(r_h^2 - 1).
 \label{eq:metric}
\end{equation}
The horizon condition sets $f(r_h) = 0$, with the temperature and mass parameters given by
\begin{equation}
 \beta = \frac{4\pi}{\left.\partial_r f(r)\right|_{r = r_h}} = \frac{2\pi r_h}{2r_h^2 - 1}, \qquad
 \mu = - \frac{\beta - 2\pi}{3\pi}
     +\frac{35(\beta - 2\pi)^2}{108\pi^2} + O((\beta - 2\pi)^3).
 \label{eq:mass}
\end{equation}
At $r_h = 1$ one has $\mu = 0$ and $\beta = 2\pi$.
Expanding the first relation in Eq.~\eqref{eq:mass} about $r_h = 1$ gives the mass as a
function of $\beta$ near the Rindler temperature.
Heating the state, so that $\beta < 2\pi$, gives $r_h > 1$ and $\mu > 0$.
The difference between the Rindler geometry and the positive-mass black hole is particularly
clear from the Kretschmann scalar.
For the metric in Eq.~\eqref{eq:metric}, it is
\begin{equation}
 R_{abcd}R^{abcd} = 40 + \frac{72\mu^2}{r^8}.
 \label{eq:kretsch}
\end{equation}
Hence, at $\mu = 0$, the curvature is constant and the spacetime extends smoothly
through $r = 0$. For $\mu > 0$, $f$ is negative inside the horizon, so $r$
is a time coordinate there, and the curvature diverges at the spacelike
surface $r = 0$ (see Figure~\ref{fig:geometry}).

\begin{figure}[tb]
\centering
\includegraphics{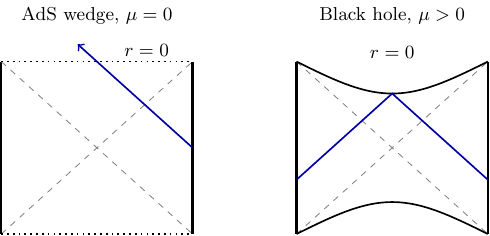}
\caption{Radial conformal diagrams of the hyperbolic black hole. {\bf (Left:)} The spacetime
is plotted for the special Rindler temperature at $\beta = 2\pi$ ($\mu = 0$), which has no
curvature singularity and the null geodesic (blue ray) passes through $r = 0$ into the smooth
AdS extension. {\bf (Right:)} For $\beta < 2 \pi$ ($\mu > 0)$, the black hole has a spacelike
curvature singularity and a bouncing geodesic (in blue) obtained as the turning point
approaches $r = 0$.}\label{fig:geometry}
\end{figure}

\subsection{The bouncing geodesic and the singularity of the retarded correlator}\label{sec:geodesic}

At infinite $N$ and infinite $\lambda$, the bulk field dual to $\mathcal O$
obeys the scalar wave equation in the background specified by the metric \eqref{eq:metric}.
Its retarded propagator is singular on the future lightcone of a point
source. Locally, this follows from the Hadamard form of the propagator. The propagation of singularities theorem then
allows one to follow this singularity along a null geodesic as long as
the geometry is smooth \cite{Grozdanov:2026cut,Grozdanov:2026ktq}. Taking the
endpoints to the AdS boundary then preserves the location of the singularity.
Here, I use this result to determine the complex time at which the
retarded correlator in the dual theory at $N \to \infty$ and $\lambda \to \infty$ is singular.

Consider a radial spacelike geodesic in the positive-mass geometry ($\mu > 0$), and
let a dot denote differentiation with respect to proper length. Time
translation invariance gives a conserved energy per unit mass,
$e = f\dot t$. The unit spacelike norm then gives
\begin{equation}
 -f\dot t^{\, 2} + \frac{\dot r^{\, 2}}{f} = 1, \qquad
 \dot r^{\, 2} = e^2 + f(r).
\end{equation}
The geodesic crosses the horizon, reaches the radius $r_{\min}$ at which
$e^2 + f(r_{\min}) = 0$, and continues to the opposite boundary.
Since $f(r) \simeq -\mu/r^2$ near the singularity,
$r_{\min} \simeq \sqrt{\mu}/|e|$ as $|e| \to \infty$. For every finite $e$, the turning point lies at positive radius.

Away from the turning point, the two legs approach radial null rays
with $dt/dr = \pm 1/f$. Importantly, the magnitude of the real time separation is twice
the principal value of the travel time from $r = 0$ to the boundary
\cite{Fidkowski:2003nf,Grozdanov:2026cut}. To evaluate it, write
\begin{equation}
 \frac{1}{f(r)}
 = \frac{r^2}{(r^2 - r_h^2)(r^2 + r_h^2 - 1)}
 = \frac{1}{2r_h^2 - 1}\left(\frac{r_h^2}{r^2 - r_h^2}
       +\frac{r_h^2 - 1}{r^2 + r_h^2 - 1}\right).
\end{equation}
In this partial fraction expansion, the term proportional to
$1/(r^2 - r_h^2)$ has zero principal value on the positive real axis.
Integrating the remaining term and
using Eq.~\eqref{eq:mass} then gives
\begin{equation}
 2 \, \mathrm{PV}\!\int_0^\infty\frac{dr}{f(r)} = \frac{\pi\sqrt{r_h^2 - 1}}{2r_h^2 - 1}
 = \frac{\beta}{2} \sqrt{1 - r_h^{-2}} .
\end{equation}
Indeed, the principal value gives the real Lorentzian time difference between the two boundaries.
To express both endpoints in the time coordinate of a single exterior, one must also account for the two horizon crossings.
On each leg, a semicircle about the pole at $r = r_h$ contributes
an imaginary time of magnitude
\begin{equation}
 \pi\,\underset{r = r_h}{\mathrm{Res}}\,\frac{1}{f(r)}
 = \frac{\pi}{\left.\partial_r f(r)\right|_{r = r_h}} = \frac{\beta}{4}.
\end{equation}
Together, the two crossings give the Euclidean half-period $\beta/2$.
The trajectory approaching the future singularity and its time reverse, approaching the past
singularity, have opposite real time differences $t$.
Their complex Euclidean separations $\tau = \beta/2 + it$ are therefore
\begin{equation}
 \tau_\pm = \frac{\beta}{2} \left(1 \pm i\sqrt{1 - r_h^{-2}}\right)
 = \frac{\beta}{2} \pm i \left[
       \sqrt{\frac{\pi(2\pi - \beta)}{3}}
       + O\big((2\pi - \beta)^{3/2} \big) \right] .
 \label{eq:bounce-time}
\end{equation}
For every $\mu > 0$, Eq.~\eqref{eq:bounce-time} gives two distinct
bouncing times of the continued retarded correlator in Einstein gravity.
Both, however, approach $\tau = \pi$ as $\mu \to 0$. Why, then, is the Rindler
correlator regular there? At exactly $\mu = 0$, the radial equation reads
$\dot r^{\, 2} = e^2 + r^2 - 1$. For $|e| > 1$, it has no turning point.
The null ray in Figure~\ref{fig:geometry} continues through $r = 0$ into
smooth AdS. Thus, at $\tau = \pi$, there is no bouncing geodesic connecting the chosen
endpoints. This is also immediate from Eq.~\eqref{eq:intro-vac}, since
$G_{2\pi}(\pi) = 1/16$, and continuing either ordering gives the same
value, so $G^R_{2\pi}(i\pi) = 0$.

What remains is for us to specify how the bouncing singularity is reached from real
time. Consider first the ordinary two-sided correlator
$G_{12}(t) = G_\beta(\beta/2 + it)$. Inserting energy eigenstates in Eq.~\eqref{eq:response}, we have
\begin{equation}
 G_{12}(t) = \frac{1}{Z_\beta}\sum_{m, n}
 e^{-\beta(E_m + E_n)/2}
 |\langle m|\mathcal O|n\rangle|^2 e^{-i(E_n - E_m)t} .
\end{equation}
Each weight at $t = 0$ is nonnegative, and real $t$ multiplies it by
a phase. It follows that
\begin{equation}
 |G_{12}(t)| \leq G_{12}(0) = G_\beta(\beta/2)
\end{equation}
for all real $t$, including the two values for which
$\beta/2 + it = \tau_\pm$. The bouncing singularity
can instead be seen by continuing the retarded correlator from positive real time
\cite{Fidkowski:2003nf,Festuccia:2005pi,Grozdanov:2026cut}.\footnote{Related travel times
also enter thermal products and quasinormal spectra
\cite{Dodelson:2023vrw,Grozdanov:2026ktq,Grozdanov:2026lnc,Arnaudo:2026tcy,Saha:2026ows}. For
a derivation of information about quasinormal modes from the thermal OPE and the KMS
condition, see also Ref.~\cite{Barrat:2026jfg}.} In Section~\ref{sec:ordering}, I give this
continuation directly in terms of
the two operator orderings in the thermal trace.

\section{Analytic continuation of the thermal correlator}\label{sec:ordering}

\subsection{The two operator orderings}

The geodesic calculation gave us two complex separations, $\tau_\pm$, where we expect the
retarded correlator to have a singularity. To ask whether the correlator is really singular
there, one must specify how various analytic continuations of time are to be taken in the
correlators at any $N$ and $\lambda$ (see, e.g., Ref.~\cite{Grozdanov:2026cut}). In real time,
the two real-time operator orderings and the retarded correlator
are
\begin{align}
 G_\beta^>(t) &= \langle\mathcal O(t)\mathcal O(0)\rangle_\beta, \qquad
 G_\beta^<(t) = \langle\mathcal O(0)\mathcal O(t)\rangle_\beta, \nonumber\\
 G^R_\beta(t) &= i\theta(t)\big[G_\beta^>(t) - G_\beta^<(t)\big]
 = i\theta(t)\langle[\mathcal O(t), \mathcal O(0)]\rangle_\beta .
 \label{eq:orders}
\end{align}
Now, to see how the ordering fixes the continuation, insert energy eigenstates
in the first trace. Writing $\mathcal O_{mn} = \langle m|\mathcal O|n\rangle$
for the matrix elements of the Hermitian scalar gives the following:
\begin{equation}
 G_\beta^>(t) = \frac{1}{Z_\beta}\sum_{m, n}e^{-\beta E_m}
       |\mathcal O_{mn}|^2 e^{-i(E_n - E_m)t}.
\end{equation}
Then, to understand where this expression converges, set $t = -i\tau$. The weight in the sum becomes
\begin{equation}
 e^{-\beta E_m}e^{-(E_n - E_m)\tau}
 = e^{-(\beta - \tau)E_m}e^{-\tau E_n},
\end{equation}
so both energies are suppressed for $0 < \tau < \beta$.
Exchanging the two operators reverses the sign of $t$. The two
orderings therefore give
\begin{align}
 G_\beta^>(-i\tau) &= G_\beta(\tau), \qquad -\beta < \Im t < 0, \\
 G_\beta^<(+i\tau) &= G_\beta(\tau), \qquad \phantom{-}0 < \Im t < \beta .
\end{align}

The retarded correlator in Eq.~\eqref{eq:orders} compares the two orderings at the same positive real time.
There, $\theta(t) = 1$, and the two orderings are obtained by approaching the real axis from
below and above, respectively. We can then continue their difference to $t = +i\tau$. The
second ordering is already defined there by its thermal trace. For the first ordering, I
continue from $-i\epsilon$ to $+i\epsilon$ through positive real $t$, and then along the
imaginary axis to $+i\tau$ (see Figure~\ref{fig:path}).
Positive real time thus fixes the side on which the path passes $t = 0$ (i.e., to the right).
The radius $\epsilon$ can be varied provided
the path crosses no singularity and introduces no extra winding. Therefore, the continued
retarded correlator can be conveniently expressed as
\begin{equation}
 G^R_\beta(i\tau) = i\big[
 \underbrace{G_\beta^>(i\tau)}_{\text{first ordering, continued}}
 - \underbrace{ G_\beta(\tau)}_{\text{Euclidean correlator}} \big].
 \label{eq:continue}
\end{equation}
At the Rindler temperature, the ordinary Euclidean correlator and its temperature derivatives
are regular near $\tau = \pi$. Nevertheless, a bouncing singularity in $G^R_\beta(i\tau)$
could arise through a singularity in $G_\beta^>$. Finally, note that the path through negative
real time would instead give, for real $\tau$, the complex conjugate of the first ordering
obtained along the path in Figure~\ref{fig:path}.

\begin{figure}[tb]
\centering
\raisebox{-\height}{\includegraphics{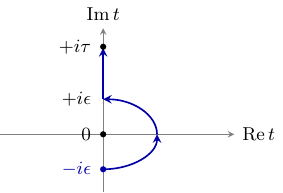}}
\caption{Continuation of the first ordering in Eq.~\eqref{eq:continue} in the complex $t$
plane. Passing through positive real time gives the ordering that enters the retarded
correlator. The second ordering is already defined at $+i\tau$ by the Euclidean
trace.}\label{fig:path}
\end{figure}

\subsection{Expanding the correlator about the Rindler temperature}\label{sec:heating}

First, it is important to note that in taking the temperature derivatives in our calculations,
we will keep the separation of the
two operator insertions fixed. For the continued retarded correlator, we will
take the two derivatives at fixed $0 < \tau < \pi$ and evaluate them at
$\beta = 2\pi$. Only after that will we take the limit of $\tau \to \pi^-$.

To see what the derivatives measure, write \eqref{eq:response} as
\begin{equation}
 G_\beta(\tau) = \frac{1}{Z_\beta}\operatorname{Tr}
 \left(e^{-\beta H}\mathcal O(\tau)\mathcal O(0)\right), \qquad
 \mathcal O(\tau) = e^{\tau H}\mathcal O e^{-\tau H}.
\end{equation}
At fixed $\tau$, the product $\mathcal O(\tau)\mathcal O(0)$ is
independent of $\beta$. Differentiating the Boltzmann weight inserts $-H$, and differentiating
the normalisation subtracts its mean. With
$\Delta H = H - \langle H\rangle_\beta$, the first two derivatives are
\begin{align}
 \partial_\beta G_\beta &= -\langle\Delta H \, \mathcal O(\tau)\mathcal O(0) \rangle_\beta, \nonumber\\
 \partial_\beta^2G_\beta &= \langle(\Delta H)^2 \mathcal O(\tau)\mathcal O(0) \rangle_\beta
 -\langle(\Delta H)^2\rangle_\beta\langle \mathcal O(\tau)\mathcal O(0) \rangle_\beta .
 \label{eq:cumulant}
\end{align}
To evaluate the first line at the Rindler temperature, I use the conformal map to flat space,
placing the two operators at the spatial origin of $H^3$ and at Euclidean times $u = \pm \tau/2$.
If $\chi$ is radial distance on $H^3$, the Euclidean time coordinate $x^0$ and spatial radius
$|{\bf X}|$ in flat space are \cite{Casini:2011kv}
\begin{equation}
 x^0 = \frac{\sin u}{\cosh\chi + \cos u}, \qquad
 |{\bf X}| = \frac{\sinh\chi}{\cosh\chi + \cos u}, \qquad
 x^0_{3, 4} = \pm a, \quad a = \tan(\tau/4).
 \label{eq:thermal-ball-map}
\end{equation}
To compute the first derivative in Eq.~\eqref{eq:cumulant}, we can insert the Hamiltonian at
$u = \pi$, which, by Eq.~\eqref{eq:thermal-ball-map}, maps to $x^0 = 0$. On this slice, we
have
\begin{equation}
 r = |{\bf X}| = \frac{\sinh\chi}{\cosh\chi - 1} > 1, \qquad
 \left.\partial_u x^0\right|_{u = \pi}
 = -\frac{1}{\cosh\chi - 1} = -\frac{r^2 - 1}{2}.
\end{equation}
Hence, the integral is over the exterior of the unit sphere, with the weight multiplying the
energy density given by $|\partial_u x^0|$. In terms of the conformal energy-momentum tensor
in flat space, the Hamiltonian then takes the form \cite{Casini:2011kv,Lee:2014zaa}
\begin{equation}
 H = \int_{r > 1} d^3{\bf X} \, \frac{r^2 - 1}{2}
 T_{00}(0,{\bf X}),
 \label{eq:exterior-H}
\end{equation}
up to an additive constant which drops out of
Eq.~\eqref{eq:cumulant}. Hence,
\begin{equation}
 \left.\partial_\beta \ln G_\beta(\tau)\right|_{\beta = 2\pi}
 = -\int_{r > 1} d^3{\bf X} \, \frac{r^2 - 1}{2}
 \frac{\langle T_{00}(0,{\bf X})\mathcal O(a, 0)
 \mathcal O(-a, 0)\rangle_{\rm vac}}
 {\langle\mathcal O(a, 0)\mathcal O(-a, 0)\rangle_{\rm vac}},
\end{equation}
where the Weyl factors associated with the two scalar
operators have cancelled. Now, for a scalar primary operator
of dimension $\Delta$, conformal symmetry and the Ward
identity for the energy-momentum tensor completely fix the
three-point function \cite{Osborn:1993cr}. For the choice
of insertion points considered here, we have
\begin{equation}
 \frac{\langle T_{00}(0,{\bf X})\mathcal O(a, 0)
 \mathcal O(-a, 0)\rangle_{\rm vac}}
 {\langle\mathcal O(a, 0)\mathcal O(-a, 0)\rangle_{\rm vac}}
 = \frac{\Delta}{2\pi^2}
 \left(\frac{2a}{r^2 + a^2}\right)^4.
\end{equation}
Performing the angular integration, we therefore find
\begin{equation}
 \left.\partial_\beta\ln G_\beta(\tau)\right|_{\beta = 2\pi}
 = -\frac{16\Delta\,a^4}{\pi}
 \int_1^\infty dr\,\frac{r^2(r^2 - 1)}{(r^2 + a^2)^4}.
\end{equation}
In particular, at $\tau = \pi$ (i.e., $a = 1$), the
integral can be trivially evaluated, giving
\begin{equation}
 \left.\partial_\beta\ln G_\beta(\pi)\right|_{\beta = 2\pi}
 = \frac{16\Delta}{3\pi}
 \left.\frac{r^3}{(1 + r^2)^3}\right|_1^\infty
 = -\frac{2\Delta}{3\pi}.
\end{equation}
Setting $\Delta = 2$ and using $G_{2\pi}(\pi) = 1/16$,
we recover Eq.~\eqref{eq:intro-ward}.

For the retarded correlator, we need the difference of the two orderings in
Eq.~\eqref{eq:continue}. In the radial integral above, $a$ enters only through even powers,
and the denominator $(r^2 + a^2)^4$ can vanish only at $a = \pm i r$.
Since $r \geq 1$, the integral is analytic for $|a| < 1$ and returns to
its original value on taking $a$ to $-a$. Since the vacuum factor $G_{2\pi} = [2\sin(\tau/2)]^{-4}$ itself
also returns to the same value on exchanging the insertions, we have
\begin{equation}
 \left.\partial_\beta G_\beta^>(i\tau)\right|_{\beta = 2\pi}
 = \left.\partial_\beta G_\beta(\tau)\right|_{\beta = 2\pi},
 \qquad
 \left.\partial_\beta G^R_\beta(i\tau)\right|_{\beta = 2\pi} = 0 .
\end{equation}

What happens at $\tau = \pi$? Although $|a| = 1$, the radial integral is regular in a
neighbourhood of both $a = 1$ and $a = -1$. One can therefore exchange the insertions at $|a|
< 1$ and then take the limit $|a| \to 1$ along the real axis. We find that both orderings give
$-1/(12 \pi)$ for the first derivative. Thus, for $0 < \tau < \pi$, the difference in
Eq.~\eqref{eq:continue} vanishes through first order in $\beta - 2\pi$, giving
Eq.~\eqref{eq:intro-heat}. By Eq.~\eqref{eq:cumulant}, the quadratic term involves two
insertions of $H$, and can therefore be computed from the vacuum four-point function $\langle
TT\CO \CO\rangle \sim \langle HH \CO\CO \rangle$. The analysis of this four-point function
will play a central role in deriving many of the results below.

\section{The bouncing singularity and retarded correlator at infinite coupling}\label{sec:einstein}

In Einstein gravity dual to $\CN = 4$ SYM at infinite $\lambda$ and infinite $N$, the bouncing
times found in Section~\ref{sec:geodesic} approach $\tau = \pi$ as the black-hole mass tends
to zero and the temperature reaches the special Rindler temperature. To determine the precise
nature of the singularity the retarded correlator develops in that regime, I compute the
retarded correlator from the classical bulk analysis, first at fixed separation and then in
the limit $\tau \to \pi$.

\subsection{The ingoing scalar wave and the retarded correlator}

For the operator considered here, $\Delta = 2$, the dual bulk scalar has mass $m^2 =
\Delta(\Delta - 4) = -4$ and quadratic action
\begin{equation}
 S_\phi = -\frac{\mathcal N}{2} \int d^5x\sqrt{-g} \,[(\partial\phi)^2 - 4\phi^2].
\end{equation}
The unit vacuum two-point function fixes the overall constant $\mathcal N$. We can write a mode as
\begin{equation}
 e^{-i\omega t}Y_p({\bf x})\phi(r), \qquad
 -\nabla_{H^3}^2Y_p = (1 + p^2)Y_p .
\end{equation}
Varying the action then gives the equation of motion
\begin{equation}
 \frac{1}{r^3} \partial_r \left(r^3 f \partial_r \phi \right) + \left(\frac{\omega^2}{f} - \frac{1 + p^2}{r^2} + 4\right)\phi = 0 .
 \label{eq:wave}
\end{equation}
To compute the retarded correlator, we must impose the ingoing boundary condition
at the future horizon and use the Dirichlet boundary condition at the AdS boundary
\cite{Son:2002sd}. In the time coordinate of Eq.~\eqref{eq:metric}, these
conditions take the form
\begin{equation}
r \to r_h:~ \phi(r) \sim (r - r_h)^{-i\beta\omega/(4\pi)}, \qquad r \to \infty:~
 \phi(r) = \frac{1}{r^2} \big[A\ln(1/r^2) + B + \cdots \big].
 \label{eq:ingoing-boundary}
\end{equation}
The logarithm appears because both independent Frobenius series solutions have the same
leading exponent at the boundary, which arises from the indicial equation at $m^2 = -4$,
$\Delta(\Delta - 4) = -4$, which has a double root at $\Delta = 2$. In
Eq.~\eqref{eq:ingoing-boundary}, the coefficient $A$ of the logarithm is the source for
$\mathcal O$, so that, by linearity, the response to a
unit source is $B/A$. The overall factor can be fixed in the vacuum, where the normalisation
of $\mathcal O$ is known.\footnote{In Euclidean Poincar\'e AdS, with radial coordinate $z$ and
boundary momentum of magnitude $k$, the regular solution is
\begin{equation*}
 \phi(z) = -2Az^2 K_0(kz)
 = Az^2\big[\ln z^2 + \ln k^2 + 2\gamma_{\rm E} - 2\ln 2 + \cdots\big].
\end{equation*}
Thus, in the boundary expansion $\phi = z^2[A\ln z^2 + B + \cdots]$,
we have $B/A = \ln k^2$ up to a constant. The Fourier transform of the vacuum correlator
$1/|x|^4$ is $-\pi^2\ln k^2$ up to a contact term, which follows by transforming $(x^2)^{-2 +
\epsilon}$ and expanding at $\epsilon = 0$.} With the sign of the retarded correlator in
Eq.~\eqref{eq:orders} and Fourier modes $e^{-i\omega t}$, the expressions for the retarded
correlator and the associated spectral function are then
\begin{equation}
 G^R_\beta(\omega, p) = -\pi^2\frac BA
       +\text{local terms}, \qquad
 \rho_\beta(\omega, p) = 2 \Im G^R_\beta(\omega, p)
       = -2\pi^2 \Im\frac BA .
 \label{eq:ingoing-response}
\end{equation}
Eq.~\eqref{eq:ingoing-response} gives the retarded correlator at fixed frequency and
hyperbolic momentum. To obtain the correlator at a single spatial point and at time separation
$t > 0$, we must invert the frequency transform and sum over the harmonics on $H^3$. With the
convention in Eq.~\eqref{eq:orders}, $\rho_\beta$ is the Fourier transform of the commutator.
Since $\rho_\beta$ is odd in $\omega$, combining positive and negative
frequencies gives
\begin{equation}
 i\int_{-\infty}^\infty\frac{d\omega}{2\pi}\,
 e^{-i\omega t}\rho_\beta(\omega, p)
 = \int_0^\infty\frac{d\omega}{\pi}\,\sin(\omega t)\rho_\beta(\omega, p).
\end{equation}
For insertions a distance $\chi$ apart on the unit $H^3$, the sum
over harmonics then amounts to integrating over $p$ with the measure
\begin{equation}
 \frac{p^2dp}{2\pi^2}\,\frac{\sin(p\chi)}{p\sinh\chi}
 \ \xrightarrow{\ \chi \to 0\ }\ \frac{p^2dp}{2\pi^2}.
\end{equation}
Here, the two operators are at the same point, so that, taking
$\chi \to 0$, we obtain
\begin{equation}
 G^R_\beta(t) = \int_0^\infty \frac{p^2dp}{2\pi^2}
       \int_0^\infty \frac{d\omega}{\pi} \,
          \rho_\beta(\omega, p)\sin(\omega t), \qquad t > 0 .
 \label{eq:sine}
\end{equation}
Local counterterms contribute only at coincident insertions. The transform is first evaluated
at real $t > 0$, after which the resulting correlator can be continued to $t = i\tau$ as in
Section~\ref{sec:ordering}.

At $\mu = 0$ (the Rindler temperature), set $y = 1/r^2$, so that $y = 1$ is the horizon and $y = 0$
the boundary, and write the ingoing solution as $\phi_0 = r^{-2}h_0$. Denoting its frequency by
$\nu$ (which at $\mu = 0$ is simply $\omega$), the solution is
\begin{equation}
 h_0(y) = -\frac{\Gamma(a_+)\Gamma(a_-)}{\Gamma(1 - i\nu)}
 (1 - y)^{-i\nu/2} \,
 {}_2F_1(a_+, a_-;1 - i\nu;1 - y), \qquad
 a_\pm = \frac{1 - i\nu \pm ip}{2}.
 \label{eq:unit-rindler-wave}
\end{equation}
The power of $1 - y$ imposes the ingoing condition. Since
$a_++a_- = 1 - i\nu$, the hypergeometric function has a logarithm at
$y = 0$, and the prefactor in Eq.~\eqref{eq:unit-rindler-wave} sets its
coefficient (the source $A_0$) to one. Expanding about $y = 0$, we thus have
\begin{equation}
 h_0(y) = \ln y + B_0 + O(y\ln y), \qquad
 B_0 = \psi(a_+) + \psi(a_-) - 2\psi(1),
\end{equation}
where
$\psi(z) = \partial_z \ln\Gamma(z)$ is the digamma function. The reflection identity for $\psi$ then gives
\begin{equation}
 \rho_{2\pi}(\omega, p) =
 \frac{2\pi^3\sinh(\pi\omega)}{\cosh(\pi\omega) + \cosh(\pi p)} .
\end{equation}
To perform the spatial integral in Eq.~\eqref{eq:sine}, write $f_\omega(p) =
\rho_{2\pi}(\omega, p)/(2\pi^3)$ and compute the cosine transform
\begin{equation}
 \int_0^\infty dp\,\cos(kp) f_\omega(p)
 = \frac{\sin(k\omega)}{\sinh k}
 = \omega - \frac{\omega(\omega^2 + 1)}{6}k^2 + O(k^4).
\end{equation}
Taking minus the second derivative at $k = 0$ gives
\begin{equation}
 \int_0^\infty dp\,p^2 f_\omega(p) = \frac{\omega(\omega^2 + 1)}{3}.
\end{equation}
This odd polynomial has a sine transform (integral of the form in Eq.~\eqref{eq:sine})
supported at $t = 0$, so $G^R_{2\pi}(t)$ vanishes at separated times, as found directly in
Section~\ref{sec:heating}.\footnote{As a check, the Euclidean correlator obtained from the
same spectral function is
\begin{equation*}
 G_\beta(\tau) = \int_0^\infty\frac{p^2dp}{2\pi^2}\int_0^\infty\frac{d\omega}{2\pi} \, \rho_\beta(\omega, p)
 \frac{\cosh[(\beta/2 - \tau)\omega]}{\sinh(\beta\omega/2)} .
\end{equation*}
At $\beta = 2\pi$, the momentum integral just evaluated gives $G_{2\pi}(\tau) =
\tfrac16\int_0^\infty d\omega \, \omega(\omega^2 + 1)\cosh[(\pi -
\tau)\omega]/\sinh(\pi\omega) = [2\sin(\tau/2)]^{-4}$, in agreement with Eq.~\eqref{eq:intro-vac}.}

\subsection{The change in the retarded correlator at small black-hole mass}

Heating the state above the Rindler temperature increases the horizon radius from $r_h = 1$. I therefore use
\begin{equation}
 y = \frac{r_h^2}{r^2}, \qquad \nu = \frac{\beta\omega}{2\pi}, \qquad
 \phi \propto (1 - y)^{-i\nu/2} \quad\text{as}\quad y \to 1 .
\end{equation}
With this choice of $y$, the horizon is at $y = 1$ and the boundary at
$y = 0$ for every temperature. If the ingoing power were expanded at
fixed $\omega$, each order in the mass would bring down logarithms
of $1 - y$. It is, instead, simpler to solve at fixed $\nu$ and then
express the answer at the physical boundary frequency $\omega$.
In terms of the horizon radius, Eq.~\eqref{eq:mass} gives
\begin{equation}
 \eta = 1 - \frac{1}{r_h^{2}}, \qquad \mu = \frac{\eta}{(1 - \eta)^2}, \qquad
 \nu = \frac{\beta\omega}{2\pi} = \frac{\sqrt{1 - \eta}}{1 + \eta} \, \omega .
\end{equation}
To compute the coefficient of $(\beta - 2\pi)^2$ in Eq.~\eqref{eq:intro-heat}, we need the
solution of Eq.~\eqref{eq:wave} to second order in $\eta$, since $\eta = \mu + O(\mu^2)$. To
this order, it turns out that the spectral function is given by precisely the same expression
as at the Rindler temperature, but evaluated at $\nu$ and a specific shifted momentum.

To derive this result, start by eliminating the first derivative from the wave equation. First, we write
\begin{equation}
 x = \ln\frac{y}{1 - y}, \qquad \frac{dy}{dx} = y(1 - y) \equiv P, \qquad
 \phi(r) = \frac{h(x)}{r^2\sqrt{1 + \eta y}} ,
 \label{eq:radial-x}
\end{equation}
and substitute Eq.~\eqref{eq:radial-x} into Eq.~\eqref{eq:wave}. Keeping terms up to second order in $\eta$, gives
\begin{equation}
 \frac{d^2h}{dx^2} + \big[V_0(y;\nu, p) + \eta P Q_1 + \eta^2 P Q_2\big]h = O(\eta^3),
 \qquad V_0(y;\nu, p) = \frac{\nu^2 y - (1 + p^2)P}{4} ,
 \label{eq:radial-x-wave}
\end{equation}
where
\begin{align}
 4Q_1 &= 2 \nu^2 + p^2 - 1 + (1 + p^2)y, \nonumber\\
 4Q_2 &= \nu^2 + (2 - p^2 - 3\nu^2)y - (p^2 + 2)y^2 .
 \label{eq:exterior-mass-potentials}
\end{align}

Consider first the term linear in $\eta$. Both $Q_1$ and $\partial_y V_0$ are linear in $y$,
while $\partial_{p^2}V_0 = -P/4$. Since $\partial_x = P \, \partial_y$, we can therefore write
\begin{equation}
 P Q_1 = \frac{1}{2} \, \partial_x V_0 + c_1 \, \partial_{p^2} V_0, \qquad
 c_1 = -\frac{3\nu^2 + 3p^2 - 1}{2} .
 \label{eq:radial-first-shift}
\end{equation}
Thus, to first order in $\eta$, the potential in Eq.~\eqref{eq:radial-x-wave} is simply the
Rindler potential evaluated at $x + \eta/2$ and $p^2 + \eta c_1$. The same is then true of the
ingoing solution.

At second order, a constant shift of $x$ does not reproduce the coefficient of $y^2$ in $Q_2$.
Generalising slightly the ansatz, we instead allow the shift to depend linearly on $y$ and write
\begin{equation}
 \widetilde x = x + \frac{\eta}{2} + \eta^2(\xi_0 + \xi_1 y), \qquad
 \widetilde y = \frac{e^{\widetilde x}}{1 + e^{\widetilde x}}, \qquad
 \widetilde p^{\, 2} = p^2 + \eta c_1 + \eta^2 c_2 .
 \label{eq:radial-shifts}
\end{equation}
Denoting the solution in Eq.~\eqref{eq:unit-rindler-wave} by $h_0(y;\nu, p)$, we can now look for a solution of the form
\begin{equation}
 h(x) = \frac{1}{\sqrt{\partial_x \widetilde x}} \, h_0(\widetilde y;\nu, \widetilde p) + O(\eta^3) .
 \label{eq:shifted-wave}
\end{equation}
The factor of $1/\sqrt{\partial_x \widetilde x}$ ensures that after differentiating twice, the
terms proportional to $d h_0 / d \widetilde x$ cancel. Using the Rindler wave equation for
$d^2 h_0/ d \widetilde x^2$, we see that Eq.~\eqref{eq:shifted-wave} solves
Eq.~\eqref{eq:radial-x-wave}, provided that
\begin{equation}
 V_0(y;\nu, p) + \eta P Q_1 + \eta^2 P Q_2
 = (\partial_x \widetilde x)^2 V_0(\widetilde y;\nu, \widetilde p) + \frac{1}{2}\partial_x^3 \widetilde x + O(\eta^3) .
 \label{eq:match-rindler}
\end{equation}
Here, $\partial_x \widetilde x = 1 + \eta^2 \xi_1 P$, so that $\partial_x^3 \widetilde x =
\eta^2 \xi_1 P(1 - 6P)$. At order $\eta^2$, dividing both sides by $P$ gives two quadratic
polynomials in $y$. Equating the coefficients of $y^2$, $y$ and $1$ gives, respectively,
\begin{align}
 \xi_1 &= -\frac{p^2 + 5}{16(p^2 + 4)}, \nonumber\\
 \xi_0 &= -\frac{7}{32} + \frac{1 - \nu^2}{32(p^2 + 4)} - \frac{\nu^2}{2(p^2 + 1)}, \nonumber\\
 c_2 &= \frac{6\nu^2 + 27p^2 - 10}{32}
       -\frac{(\nu^2 + 1)^2}{32(p^2 + 4)} - \frac{\nu^4}{2(p^2 + 1)} .
 \label{eq:radial-second-shift}
\end{align}

What remains is to check the two boundary conditions in Eq.~\eqref{eq:ingoing-boundary}. At
the horizon, $\widetilde x - x$ tends to a constant, so $1 - \widetilde y$ is proportional to
$1 - y$ and the wave is still ingoing. At the AdS boundary, $\partial_x \widetilde x \to 1$ and
\begin{equation}
 h_0(\widetilde y;\nu, \widetilde p)
 = \ln\widetilde y + B_0(\nu, \widetilde p) + o(1).
\end{equation}
Since $y = r_h^2/r^2$, we have
\begin{equation}
 \ln \widetilde y = \ln(1/r^2) + \ln r_h^2 + \frac{\eta}{2} + \eta^2\xi_0 + o(1),
 \qquad r \to \infty .
 \label{eq:shifted-log}
\end{equation}
The source is therefore still one and all the terms added to $B_0(\nu, \widetilde p)$ are
real. Thus, by Eq.~\eqref{eq:ingoing-response}, the spectral function is simply
\begin{equation}
 \rho_\beta(\omega, p) = \rho_{2\pi}(\nu, \widetilde p) + O(\eta^3)
 = \frac{2\pi^3\sinh(\pi\nu)}{\cosh(\pi\nu) + \cosh(\pi\widetilde p)} + O(\eta^3) .
 \label{eq:exterior-density}
\end{equation}

Next, we need to consider which terms in Eq.~\eqref{eq:exterior-density} contribute to the
retarded correlator at separated times. To perform the momentum integral in
Eq.~\eqref{eq:sine}, I first expand in the shift of $p^2$,
\begin{equation}
 \frac{\rho_\beta(\omega, p)}{2\pi^3}
 = f_\nu(p) + \eta c_1 \, \partial_{p^2}f_\nu(p)
 + \eta^2\left[c_2 \, \partial_{p^2} f_\nu(p)
 + \frac{c_1^2}{2} \, \partial_{p^2}^2 f_\nu(p)\right] + O(\eta^3) .
 \label{eq:radial-taylor}
\end{equation}
For the first two terms, use $\partial_{p^2} = (2p)^{-1}\partial_p$ and integrate by parts.
Using the integrals of $f_\nu(p)$ and $p^2 f_\nu(p)$ computed above, then,
\begin{equation}
 \int_0^\infty dp \, p^2\big[f_\nu(p) + \eta c_1 \, \partial_{p^2}f_\nu(p)\big]
 = \frac{\nu(\nu^2 + 1)}{3} + \eta \, \frac{\nu(3\nu^2 + 1)}{2} .
 \label{eq:radial-contact}
\end{equation}
Since $\nu = \beta\omega/(2\pi)$, this is an odd polynomial in $\omega$ and its sine transform
vanishes for $t > 0$. We can therefore restrict our attention to the two terms in square
brackets in Eq.~\eqref{eq:radial-taylor}. As they are already multiplied by $\eta^2 = \mu^2 +
O(\mu^3)$, we can set $\nu = \omega$ in both.

The two terms in $c_2$ with denominators proportional to $p^2 + 4$ and $p^2 + 1$ give the
first two terms in the integral below. To see where the third comes from, write the term
quadratic in $c_1$, including the factor of $p^2$
from the measure, as
\begin{equation}
 \frac{c_1^2}{2}\,p^2\partial_{p^2}^2 f_\omega
 = \frac{c_1^2}{8}\left(\partial_p^2 f_\omega
                    - \frac{1}{p}\partial_p f_\omega\right).
\end{equation}
The term proportional to $1/p$ then comes from the part of $c_1^2$ independent of $p$. After
integrating by parts, all remaining terms give even moments of $f_\omega$ and hence, again,
odd polynomials in $\omega$. Denoting the coefficient of $\mu^2$ at fixed $\omega$ by
$[\mu^2]$, I obtain
\begin{align}
 [\mu^2]\int_0^\infty\frac{p^2dp}{2\pi^3} \, \rho_{\beta(\mu)}(\omega, p)
 &= -\int_0^\infty dp \, \partial_p f_\omega(p)\bigg[
       \frac{(\omega^2 + 1)^2}{64} \frac{p}{p^2 + 4}
       +\frac{\omega^4}{4} \frac{p}{p^2 + 1}
       +\frac{(3\omega^2 - 1)^2}{32p}\bigg]\nonumber\\[-2pt]
 &\quad+\text{contact terms in time}.
 \label{eq:radial-input}
\end{align}
The three factors $p/(p^2 + 4)$, $p/(p^2 + 1)$ and $1/p$ can all be written as $p/(p^2 + b^2)$
by setting $b = 2, 1, 0$, respectively. For $b > 0$, I use the identity
\begin{equation}
 \frac{p}{p^2 + b^2} = \int_0^\infty dk \, e^{-bk} \sin(kp) .
 \label{eq:radial-sine}
\end{equation}
Integrating by parts in $p$, and using the cosine transform of $f_\omega$
found above, then gives
\begin{equation}
 -\int_0^\infty \frac{p \partial_p f_\omega(p)}{p^2 + b^2} \, dp
 = \int_0^\infty dk \, \frac{k e^{-bk} \sin(k\omega)}{\sinh k}.
\end{equation}
For $b = 0$, the result follows by taking $b \to 0^+$.
For positive $t, k$, the remaining frequency integral is
\begin{equation}
 \int_0^\infty d\omega\,\sin(\omega t)\sin(\omega k)
 = \frac{\pi}{2}\delta(k - t).
\end{equation}
Each power of $\omega^2$ multiplying the integrand thus acts as
$-\partial_t^2$.
Substituting the three coefficients from Eq.~\eqref{eq:radial-input} gives the coefficient of
$\mu^2$ in the retarded correlator at fixed $t$, namely,
\begin{equation}
 [\mu^2] G^R_{\beta(\mu)}(t) = \frac{\pi}{2} \left[
 \frac{(1 - \partial_t^2)^2}{64} \frac{te^{-2t}}{\sinh t}
 +\frac{\partial_t^4}{4} \frac{te^{-t}}{\sinh t}
 +\frac{(3\partial_t^2 + 1)^2}{32} \frac{t}{\sinh t}\right].
 \label{eq:tail}
\end{equation}
Eq.~\eqref{eq:tail} can now be continued to $t = i\tau$ with $\partial_t = -i\partial_\tau$.
Since the terms of order $\mu^0$ and $\mu^1$ vanish at separated times, all that is needed
from Eq.~\eqref{eq:mass} is $\mu = -(\beta - 2\pi)/(3\pi) + O((\beta - 2\pi)^2)$. Comparing
with the Taylor expansion of $G^R_\beta$ in
Eq.~\eqref{eq:intro-heat}, we therefore have
\begin{equation}
 \left.\partial_\beta^2 G^R_\beta(i\tau)\right|_{\beta = 2\pi}
 = 2\left(\left.\frac{d\mu}{d\beta}\right|_{\beta = 2\pi}\right)^2
    [\mu^2]G^R_{\beta(\mu)}(i\tau)
 = \frac{2}{9\pi^2}[\mu^2]G^R_{\beta(\mu)}(i\tau).
\end{equation}
Performing the time derivatives gives
\begin{align}
 \left.\partial_\beta^2 G^R_\beta(i\tau)\right|_{\beta = 2\pi}
  =& -\frac{1}{144\pi\sin^5\tau} \big[
 \sin\tau \left(32 + 90 \cos \tau +64 \cos^2\tau + 24 \cos^3 \tau \right)\nonumber\\[-2pt]
 &-\tau \left( 22 + 64 \cos\tau +84 \cos^2 \tau + 32 \cos^3 \tau + 8 \cos^4 \tau \right) \big],
 \quad 0 < \tau < \pi .
 \label{eq:einstein-full}
\end{align}
To this order in $\beta - 2\pi$, the retarded correlator is real throughout
the interval. The origin of its leading pole is visible in
Eq.~\eqref{eq:tail}. In particular, at $t = i\pi$, the factor $t/\sinh t$ has a simple
pole, and the coefficients of its fourth derivative add to
$1/64 - 1/4 + 9/32 = 3/64$. Finally, expanding Eq.~\eqref{eq:einstein-full} about
$\delta = \pi - \tau = 0$, gives the pole and its subleading terms,
\begin{equation}
 \left.\partial_\beta^2 G^R_\beta(i\tau)\right|_{\beta = 2\pi}
 = \frac{1}{8} \left(\frac{1}{\delta^5} - \frac{5}{18\delta^3} + \frac{1}{24\delta}\right) + O(1),
 \qquad \delta = \pi - \tau \to 0^+ .
 \label{eq:poles}
\end{equation}
Multiplying by $(\beta - 2\pi)^2/2$ as in Eq.~\eqref{eq:intro-heat},
I therefore find $G^R_\beta(i\tau) \sim (\beta - 2\pi)^2/(16\delta^5)$
to leading order near the Rindler temperature. The pole indeed occurs at the
limiting bouncing time predicted by Eq.~\eqref{eq:bounce-time}.

\section{The retarded correlator at weak coupling}\label{sec:weak}

In Einstein gravity, the leading change in the retarded correlator as the state is heated
above the Rindler temperature has a fifth-order pole at $\tau = \pi$. Here, I ask what becomes
of this singularity in planar $\mathcal N = 4$ SYM at small $\lambda$. As in
Section~\ref{sec:einstein}, I first expand $G^R_\beta(i\tau)$ in $\beta - 2\pi$ at fixed $0 <
\tau < \pi$, and then take $\tau \to \pi$. At one loop, however, the integral is finite at the
bouncing time after the coincident energy densities have been subtracted. As we will see, at
two loops, the imaginary part of the correlator develops a logarithmic bouncing singularity.
The input at each order in $\lambda$ is the vacuum four-point function of the scalar $\mathcal
O$, which is known analytically through (at least) the three loops considered here
\cite{Caron-Huot:2022sdy,Drummond:2013nda}. In particular, to obtain the thermal correlator,
we will need its expressions for the two orderings of the external scalars, integrated over
the positions of two energy densities.

\subsection{The vacuum four-point function}

Recall from Section~\ref{sec:heating} that to compute the coefficient
of $(\beta - 2\pi)^2$ in $G^R_\beta$, we need to insert two copies
of the Hamiltonian $H$ into the thermal two-point function evaluated
at the Rindler temperature (see Eq.~\eqref{eq:cumulant}). As in the
calculation of the first derivative with respect to $\beta$, I place
the two scalars at $u = \pm \tau/2$, so that, upon mapping the
correlator to the flat space vacuum, $\mathcal O_3$ and $\mathcal O_4$
are inserted at the spatial origin at Euclidean times $x^0 = a$ and
$x^0 = -a$, respectively, where $a = \tan(\tau/4)$.

In the numerator of Eq.~\eqref{eq:response}, varying $\beta$ at
fixed $\tau$ amounts to differentiating $e^{-(\beta - \tau)H}$.
Since $H$ commutes with Euclidean time evolution, we are thus free
to insert the two Hamiltonians anywhere along
the part of the thermal circle of length $\beta - \tau$ between the
two scalars. At $\beta = 2\pi$, it is particularly convenient to
insert them on either side of the midpoint of this interval, at
$u = \pi \pm \epsilon$, and then take $\epsilon \to 0$ (for the
moment, I assume that the two energy densities are inserted at
distinct spatial points and return to the case of coincident
insertions below).

We can now use Eq.~\eqref{eq:exterior-H} for each of the two insertions, with the additive
constant in $H$ again dropping out of Eq.~\eqref{eq:cumulant}. To include the restriction to
the exterior of the unit sphere in the integrand, let me define
\begin{equation}
 k(r) = \frac{r^2 - 1}{2}\Theta(r - 1), \qquad
 r_i = |{\bf x}_i|, \qquad T_i = T_{00}(0,{\bf x}_i).
\end{equation}
The second line of Eq.~\eqref{eq:cumulant} then gives
\begin{align}
 \left.\partial_\beta^2 G_\beta(\tau)\right|_{\beta = 2\pi}
  = \frac{(1 + a^2)^4}{16} \int d^3x_1 \, d^3x_2 \, k(r_1)k(r_2)\big[
 \langle T_1T_2\mathcal O_3\mathcal O_4\rangle_{\rm vac}
 -\langle T_1T_2\rangle_{\rm vac}\langle\mathcal O_3\mathcal O_4\rangle_{\rm vac} \big].
 \label{eq:flat-stresses}
\end{align}
Here, the subtraction in the square brackets comes from
differentiating the denominator of the thermal trace, while the
overall factor of $(1 + a^2)^4/16$ comes from mapping the two
scalar operators back to the thermal cylinder (each scalar, being
of dimension two, contributes a factor of $[(1 + a^2)/2]^2$).

A considerable simplification in $\mathcal N = 4$ SYM comes from
the fact that the energy-mo\-men\-tum tensor and the scalar operator
$\mathcal O$ belong to the same supermultiplet. In particular, the
entire dependence of the mixed four-point function in
Eq.~\eqref{eq:flat-stresses} on the 't Hooft coupling can be
determined from the four-point function of $\mathcal O$ itself
\cite{Korchemsky:2015ssa}. To write the latter explicitly, let
$x_{ij}^2 = |x_i - x_j|^2$ and introduce the two conformal cross-ratios
\begin{equation}\label{eq:cross-ratios}
 U = \frac{x_{12}^2x_{34}^2}{x_{13}^2x_{24}^2}, \qquad
 V = \frac{x_{14}^2x_{23}^2}{x_{13}^2x_{24}^2}.
\end{equation}
For the Hermitian operator $\mathcal O \propto\operatorname{tr}(X_1^2 - X_2^2)$, with the
two-point correlator normalisation chosen in Section~\ref{sec:setup}, the four-point function
is \cite{Caron-Huot:2022sdy}
\begin{multline}
 \langle\mathcal O(x_1)\mathcal O(x_2)\mathcal O(x_3)\mathcal O(x_4)\rangle_{\rm vac}
 = \frac{1}{x_{13}^4x_{24}^4}\bigg[
 1 + \frac{1}{U^2} + \frac{1}{V^2} \\
 {} + \frac{2}{N^2 - 1}\bigg(\frac{1}{U} + \frac{1}{V} + \frac{1}{UV}
       +(1 + U^2 + V^2) \, \mathcal H(U, V)\bigg)\bigg].
\label{eq:weak-four-scalar}
\end{multline}
The first three terms (the first line) arise from products of two-point functions, and the
next three (in the second line) are the connected Wick contractions in the free theory. All
the coupling dependence is contained in the single function $\mathcal H(U, V)$, which vanishes
at $\lambda = 0$.\footnote{Ref.~\cite{Caron-Huot:2022sdy} gives the result for arbitrary
scalar polarisations. To obtain the expression above, write
\begin{equation*}
 \mathcal O = \frac{\mathcal O_++\mathcal O_-}{\sqrt{2}}, \qquad
 \mathcal O_\pm \propto \operatorname{tr}\big[(X_1 \pm iX_2)^2\big], \qquad
 \langle\mathcal O_+(x)\mathcal O_-(0)\rangle = |x|^{-4}.
\end{equation*}
Only the six terms with two operators of each charge survive.
Pairing each ordering with its charge conjugate gives one half of
the sum of three orderings. With $x_{13}^{-4}x_{24}^{-4}$ factored
out, the contributions of $++--$, $+--+$ and $+-+-$ to the
coefficient of $\mathcal H$ thus give
\begin{equation*}
 \frac12 \, \frac{4}{N^2 - 1}\big(U^2 + V^2 + 1\big).
\end{equation*}
}

Before expanding $\mathcal H$ to three loops (i.e., to order
$\lambda^3$), we need to determine what replaces the factor of
$1 + U^2 + V^2$ in Eq.~\eqref{eq:weak-four-scalar} when the first
two insertions are energy densities and how to perform the two
spatial integrals.

\subsection{From the vacuum scalar correlator to the retarded correlator}\label{sec:weak-rindler}

How much of the vacuum four-point function in Eq.~\eqref{eq:weak-four-scalar} do we actually
need? In Eq.~\eqref{eq:flat-stresses}, each of the two energy densities can be anywhere
outside the unit sphere. Nevertheless, as I will now show, the six spatial integrals reduce to
a single integral over $U$, with $V = 1$. Here, I first consider the contribution from
separated energy densities.

The reason for this simplification is that the coupling-dependent part of $\langle
T_1T_2\CO_3\CO_4\rangle$ is a total derivative in each of the two spatial positions. In
particular, for $T_i = T_{00}(0, \mathbf x_i)$ and $\mathbf x_1\ne\mathbf x_2$, the
supersymmetry relation of Ref.~\cite{Korchemsky:2015ssa} gives
\begin{align}
 \langle T_1T_2\mathcal O_3\mathcal O_4\rangle_{\mathrm{vac}, \lambda}
 &= \langle T_1T_2\mathcal O_3\mathcal O_4\rangle_{\mathrm{vac}, \lambda = 0}
 +\partial_{1i}\partial_{1j}\partial_{2k}\partial_{2l} \,
   \mathcal K^{ij, kl}.
 \label{eq:mixed-vac-coupling}
\end{align}

Here, $\partial_{1i}$ denotes a derivative with respect to the $i$th component of $\mathbf
x_1$, and similarly for $\partial_{2k}$. The tensor $\mathcal K^{ij, kl}$ is proportional to
the same $\CH(U, V)$ that appears in Eq.~\eqref{eq:weak-four-scalar}. It is symmetric and
traceless in each pair of spatial indices.

Consider now the integral over $\mathbf x_1$ in Eq.~\eqref{eq:flat-stresses}. We can integrate
by parts twice so that both derivatives act on the much simpler function $k(r_1) = (r_1^2 -
1)\Theta(r_1 - 1)/2$. Thus,
\begin{equation}
 \int d^3\mathbf x_1 \, k(r_1) \, \partial_{1i}\partial_{1j} \mathcal K^{ij, kl}
 = \int d^3\mathbf x_1 \,
    \big[\partial_{1i}\partial_{1j}k(r_1)\big]\mathcal K^{ij, kl}.
\end{equation}
The step function includes the original restriction $r_1 > 1$, so both
integrals here run over all of $\mathbb R^3$. To evaluate the right-hand
side, differentiate $k(r)$, writing $\hat{\mathbf n} = \mathbf x/r$.
Since $r^2 - 1$ vanishes at $r = 1$, the first derivative contains no delta function, and the two derivatives are
\begin{equation}
 \partial_i k = x_i\Theta(r - 1), \qquad
 \partial_j\partial_i k = \delta_{ij}\Theta(r - 1)
             +\hat n_i\hat n_j\delta(r - 1).
\end{equation}
The first term vanishes when contracted with $\mathcal K^{ij, kl}$,
since its trace in $i, j$ is zero. In the second term,
$d^3\mathbf x = r^2dr \, d\Omega$ and $\int_0^\infty r^2dr \, \delta(r - 1) = 1$.
Thus, only the direction of $\mathbf x_1$ is left to integrate over.
Performing the same two integrations by parts at the second insertion
gives the following expression for the scalar correlator,
\begin{equation}
 \left.\partial_\beta^2 G_\beta(\tau)\right|_{\beta = 2\pi}
 = \frac{(1 + a^2)^4}{16} \int d\Omega_1 \, d\Omega_2 \,
       \hat n_{1i}\hat n_{1j} \, \mathcal K^{ij, kl} \,
       \hat n_{2k}\hat n_{2l} + \cdots .
 \label{eq:two-spheres}
\end{equation}
Here, $\mathcal K^{ij, kl}$ is evaluated at
$\mathbf x_1 = \hat{\mathbf n}_1$ and $\mathbf x_2 = \hat{\mathbf n}_2$.
The dots denote collectively the free contribution, including the subtraction in
Eq.~\eqref{eq:flat-stresses}, and possible terms from coincident energy
densities.

We are thus left with two points on the unit sphere. Since both scalars are at the spatial
origin, the only angle on which the integrand can depend is the angle $\theta$ between
$\hat{\mathbf n}_1$ and $\hat{\mathbf n}_2$. Writing $x = (1 - \cos\theta)/2$, we have $x = 0$
for coincident energy densities and $x = 1$ for antipodal ones. With the scalars at Euclidean
times $\pm a$, the squared distances are
\begin{equation}
 x_{12}^2 = 2 - 2\hat{\mathbf n}_1 \cdot \hat{\mathbf n}_2 = 4x, \qquad
 x_{34}^2 = 4a^2, \qquad
 x_{13}^2 = x_{14}^2 = x_{23}^2 = x_{24}^2 = 1 + a^2 .
\end{equation}
Thus, the two conformal cross-ratios become
\begin{equation}\label{defs_UV}
 U = \frac{(4x)(4a^2)}{(1 + a^2)^2} = Yx, \qquad
 V = 1, \qquad Y \equiv \frac{16a^2}{(1 + a^2)^2} = 4\sin^2(\tau/2).
\end{equation}

All that remains is to determine the weight with which $\CH(Yx, 1)$ enters the integral. In
Eq.~\eqref{eq:two-spheres}, we need only one component of $\mathcal K^{ij, kl}$, namely, the
one with both indices at each point along the radius of the sphere. I compute this component
and fix its normalisation in Appendix~\ref{app:angular-weight}. The result is
\begin{align}
 \frac{(1 + a^2)^4}{16} \,
 \hat n_{1i}\hat n_{1j} \mathcal K^{ij, kl}\hat n_{2k}\hat n_{2l}
 &= \frac{1}{1152\pi^4} \, P(Y, x) \, \CH(Yx, 1), \nonumber\\
 P(Y, x) &= 6 + (8Y - 36)x + (Y - 6)^2x^2 .
 \label{eq:ward-sphere-contraction}
\end{align}
The integral over $\hat{\mathbf n}_1$ gives $4\pi$ and the integral over the azimuthal angle
of $\hat{\mathbf n}_2$ gives $2\pi$. Since $\sin\theta \, d\theta = 2 \, dx$, we therefore have, for
any function of the relative angle,
\begin{equation}
 \int d\Omega_1\,d\Omega_2\,f(x)
 = 4\pi \cdot 2\pi\int_0^\pi d\theta\,\sin\theta\,f(x)
 = 16\pi^2\int_0^1 dx\,f(x).
\end{equation}
Substituting Eq.~\eqref{eq:ward-sphere-contraction} into Eq.~\eqref{eq:two-spheres}, I find
\begin{equation}
 \left.\partial_\beta^2 G_\beta(\tau)\right|_{\beta = 2\pi}
 = \frac{1}{72\pi^2}\int_0^1 dx \, P(Y, x) \, \CH(Yx, 1) + \cdots ,
 \label{eq:projection}
\end{equation}
where the dots have the same meaning as in Eq.~\eqref{eq:two-spheres}. I discuss the
contribution from coincident energy densities at one loop in Section~\ref{sec:weak-logs}.

We can now obtain $G^R_\beta(i\tau)$ by taking the difference of the
two orderings in Eq.~\eqref{eq:continue}. The thermal trace gives $G_\beta^<(i\tau) = G_\beta(\tau)$ and
$G_\beta^>(-i\tau) = G_\beta(\tau)$. Thus, to find $G_\beta^>(i\tau)$,
we must continue Eq.~\eqref{eq:projection} from $t = -i\tau$ to $t = +i\tau$ along
the path in Figure~\ref{fig:path}. At fixed $x > 0$, Eq.~\eqref{defs_UV} gives
\begin{equation}
 V = 1, \qquad U(t) = -4x\sinh^2(t/2), \qquad
 U(-i\tau) = U(+i\tau) = 4x\sin^2(\tau/2).
\end{equation}
The two orderings end at the same positive $U$. To see how their values
can differ, follow the small semicircle through positive real time,
\begin{equation}
 t = -i\epsilon e^{i\varphi}, \quad 0 \leq \varphi \leq \pi, \qquad
 U(t) = -xt^2 + O(t^4) = x\epsilon^2 e^{2i\varphi} + O(\epsilon^4).
\end{equation}
Here, the phase of $U$ increases by $2\pi$. A term $\ln U$ therefore gives
$\ln U + 2\pi i$ in $G_\beta^>$ and $\ln U$ in $G_\beta^<$.

The polynomial $P(Y, x)$ gives the same value in both orderings. So do
the free Wick contractions, which are even and rational in $a$, with
$r_i^2 + a^2\ne0$ for $r_i \geq 1$ and $|a| < 1$. For separated energy densities,
it remains to subtract the two values of $\CH_\lambda$. At $V = 1$, its
coefficient in the square brackets of Eq.~\eqref{eq:weak-four-scalar}
is $2(2 + U^2)/(N^2 - 1)$. Subtracting the two orderings in that equation gives
\begin{align}
 \Delta\CH_\lambda(U, 1)
 &\equiv \underbrace{\left.\CH_\lambda(U, 1)\right|_{\arg U = 2\pi}}_{\text{in }G_\beta^>(i\tau)}
       - \underbrace{\left.\CH_\lambda(U, 1)\right|_{\arg U = 0}}_{\text{in }G_\beta^<(i\tau)}
       \nonumber\\[2pt]
 &= \frac{N^2 - 1}{2(2 + U^2)} \,
 \Delta\!\left[x_{13}^4x_{24}^4
 \langle\mathcal O_1\mathcal O_2\mathcal O_3\mathcal O_4\rangle_{\rm vac}\right]_{V = 1}.
 \label{eq:scalar-difference}
\end{align}
Here, $\arg U$ is followed continuously from the Euclidean value, and $\Delta$
on the second line takes the same difference of the two scalar orderings.

Finally, replacing $\CH$ by $\Delta\CH_\lambda$ in Eq.~\eqref{eq:projection}
and changing variables to $U = Yx$ gives the leading term in the retarded
correlator, with the factor of $i$ from Eq.~\eqref{eq:continue} and the
temperature dependence from Eq.~\eqref{eq:intro-heat},
\begin{equation}
 G^R_\beta(i\tau)
 = \frac{(\beta - 2\pi)^2}{2} \left[
 \frac{i}{72\pi^2Y}\int_0^Y dU \, P(Y, U/Y) \, \Delta\CH_\lambda(U, 1)
 +\text{local terms}\right] + O\big((\beta - 2\pi)^3\big).
 \label{eq:continued-projection}
\end{equation}
Here, the local terms arise when the two energy densities coincide with
each other, at $U = 0$, while the two external scalars remain separated.
Only the difference of these terms between the two orderings can enter $G^R_\beta$.

\subsection{The bouncing singularity in perturbation theory}\label{sec:weak-logs}

For a fixed $0 < \tau < \pi$, the largest value of $U$ in
Eq.~\eqref{eq:continued-projection} occurs when the two energy densities
are on opposite sides of the sphere. At that angle $x = 1$, so
$U = Y = 4\sin^2(\tau/2) < 4$. As $\tau$ approaches the bouncing time $\pi$, this upper limit
approaches four. Writing $\tau = \pi - \delta$
makes the dependence of the upper limit on the time separation explicit (cf.~Eq.~\eqref{defs_UV}),
\begin{equation}
 Y = 4\cos^2(\delta/2), \qquad
 4 - Y = 4\sin^2(\delta/2) = \delta^2 + O(\delta^4).
 \label{eq:endpointcriterion}
\end{equation}
At $Y = 4$ and $U = 4$, the weight in Eq.~\eqref{eq:continued-projection} has the finite,
nonzero value $P(4, 1)/4 = 3/2$, by Eq.~\eqref{eq:ward-sphere-contraction}. Thus, at each loop
order, we need to see whether $\Delta\CH_\lambda(U, 1)$ is integrable as $U$ approaches four.

\paragraph{One loop.} In the conventions of Ref.~\cite{Caron-Huot:2022sdy},
the term linear in $\lambda$ in the vacuum correlator is given by the
scalar box integral $B$.\footnote{The name ``box'' refers to the four
massless scalar propagators around the loop in momentum space. In position
space, the integral is
\begin{equation*}
 B(U, V) = \frac{x_{13}^2 x_{24}^2}{\pi^2}
 \int_{\mathbb R^4}
 \frac{d^4y}{(y - x_1)^2 (y - x_2)^2 (y - x_3)^2 (y - x_4)^2},
\end{equation*}
where $x_{ij}^2 = (x_i - x_j)^2$.}
At $V = 1$, writing $B(U) \equiv B(U, 1)$, one finds
\begin{equation}
 \big[\mathcal H(U, 1)\big]_{O(\lambda)}
 = -\frac{2g^2}{U}B(U), \qquad
 B(U) = -\int_0^1 du \, \frac{\ln[Uu(1 - u)]}{1 - Uu(1 - u)}, \qquad
 g^2 = \frac{\lambda}{16\pi^2}.
 \label{eq:box}
\end{equation}
At $U = 4$, the Euclidean integrand is finite even at $u = 1/2$, since
$-\ln s/(1 - s) \to 1$ as $s = Uu(1 - u) \to 1$. For $0 < U < 4$, the denominator
has the same value in the two orderings, while the logarithm changes by
$2\pi i$, as in Eq.~\eqref{eq:scalar-difference}. Writing
$U = 4\sin^2(\varphi/2)$ with $0 < \varphi < \pi$, and using the symmetry
about $u = 1/2$ to integrate over $v = 2u - 1$ from zero to one, I find
\begin{align}
 \Delta B(U) &= -2\pi i\int_0^1\frac{du}{1 - Uu(1 - u)}
  = -2\pi i\int_0^1\frac{dv}{\cos^2(\varphi/2) + v^2\sin^2(\varphi/2)}
     \nonumber\\
 &= -2\pi i \, \frac{\varphi}{\sin\varphi}
   = -\frac{2\pi^2 i}{\sqrt{4 - U}} + O(1), \qquad U \to 4^- .
 \label{eq:changedbox}
\end{align}
Inserting $-2g^2\Delta B(U)/U$ in Eq.~\eqref{eq:continued-projection}
gives an integral with measure $dx/x$, where $U = Yx$. At $x = 0$ the two
energy densities coincide and $P(Y, x)\varphi/\sin\varphi$ tends to six.
To isolate the contribution from separated energy densities, I cut the
integral off at $x = \epsilon$ and subtract the term proportional to
$\ln(1/\epsilon)$. With this choice, the separated contribution is
\begin{align}
 \big[G^R_\beta(i\tau)\big]_{O(\lambda)}^{\rm separated}
 &= -\frac{g^2(\beta - 2\pi)^2}{36\pi Y}\int_0^1\frac{dx}{x}
       \left[P(Y, x)\frac{\varphi}{\sin\varphi} - 6\right]
       +O\big(g^2(\beta - 2\pi)^3\big), \nonumber\\
 &\hspace{35mm} \varphi = 2\arcsin\sqrt{Yx/4}.
\end{align}
To see whether this expression is singular at the bouncing time, consider
its \emph{upper} limit. By Eq.~\eqref{eq:changedbox}, the only singular
factor there is $1/\sqrt{4 - U}$, which gives, on integrating from, say, $U = 2$ to $Y$,
\begin{equation}
 \int_2^Y\frac{dU}{\sqrt{4 - U}} = 2\sqrt{2} - 2\sqrt{4 - Y}.
\end{equation}
There is therefore no one-loop bouncing singularity from the upper
limit. With the subtraction above, setting $Y = 4$ and
$x = \sin^2(\varphi/2)$ gives
\begin{equation}
 \lim_{\tau \to \pi^-}\frac12
 \left.\partial_\beta^2 \big[G^R_\beta(i\tau)\big]_{O(\lambda)}^{\rm separated}
 \right|_{\beta = 2\pi}
 = -\frac{g^2}{288\pi}(28 - \pi^2).
\end{equation}
Changing the subtraction
scale adds a term proportional to $1/Y$, which is regular at $Y = 4$.
Fixing the finite value of the physical correlator would require
matching the coincident contribution to the product of Hamiltonians in the
thermal trace. The same distinction applies at higher orders, where
logarithms at $U = 0$ must also be subtracted before studying the upper limit.

\paragraph{Two loops.} At this order, the published four-point function contains the square of the
same box, with coefficient $g^4(1 + U + V)/(UV)$ \cite{Drummond:2013nda}.
Its two values are $B^2$ and $(B + \Delta B)^2$. Subtracting the first
from the second and setting $V = 1$ gives
\begin{equation}
 \big[\Delta\mathcal H_\lambda(U, 1)\big]_{O(\lambda^2)}
 = g^4\frac{2 + U}{U} \big[2B(U) \Delta B(U) + (\Delta B(U))^2\big]
 +\cdots .
\end{equation}
Here, the term $2B \Delta B$ has the same integrable behaviour as at one
loop, since $B(4)$ is finite. The last term, however, contains
$(\Delta B)^2 \sim -4\pi^4/(4 - U)$. It is the only term in the two-loop
vacuum correlator whose integral diverges at $Y = 4$.\footnote{The other terms are two-loop
ladder integrals \cite{Drummond:2013nda,Maldacena:2015iua}. Writing $U = h\bar h$ and $V = (1
- h)(1 - \bar h) = 1$, one has $(h - \bar h)^2 = U(U - 4)$. Each ladder contains only one
inverse power of $h - \bar h$, and its continued polylogarithms are regular at $h = \bar h =
2$. Its singularity can therefore scale at most as $1/\sqrt{4 - U}$.}

At $U = 4$, the coefficient of $(\Delta B)^2$ tends to $3g^4/2$.
Hence, by Eq.~\eqref{eq:changedbox},
\begin{equation}
 \Re\big[\Delta\mathcal H_\lambda(U, 1)\big]_{O(\lambda^2)}
 \sim g^4 \frac{2 + 4}{4}\left(-\frac{2\pi^2 i}{\sqrt{4 - U}}\right)^2
 = -\frac{6\pi^4 g^4}{4 - U}.
\end{equation}
It is the imaginary part of $G^R_\beta$ that receives this term, since
Eq.~\eqref{eq:continued-projection} multiplies the difference by $i$.
Using $P(4, 1)/4 = 3/2$, I find
\begin{align}
  \Im\big[G^R_\beta(i\tau)\big]_{O(\lambda^2)}
 &\sim -\frac{(\beta - 2\pi)^2g^4\pi^2}{16}\int_2^Y\frac{dU}{4 - U}
 \sim \frac{(\beta - 2\pi)^2\lambda^2}{2048\pi^2} \ln(\pi - \tau).
 \label{eq:two-loop}
\end{align}
Here, the integral is $\ln 2 - \ln(4 - Y)$, and Eq.~\eqref{eq:endpointcriterion} gives $\ln(4
- Y) = 2\ln(\pi - \tau) + O((\pi - \tau)^2)$. The real part remains finite at this order.

\paragraph{Three loops.} The three-loop $\mathcal H$ is also known analytically
\cite{Drummond:2013nda}. To find the highest power of $\ln\delta$ in $ \Im G^R_\beta$,
Eq.~\eqref{eq:continued-projection} requires only the leading real part of its change under
continuation near $U = 4$. As derived from the published expression in
Appendix~\ref{app:weak-three}, the two-loop term $-6\pi^4g^4/(4 - U)$ is multiplied by
$-4g^2\ln^2(4 - U)$ at this order. Thus, the three-loop term to be integrated is
\begin{equation}
  \Re \big[\Delta\mathcal H_\lambda(U, 1)\big]_{O(\lambda^3)}
 \sim 24\pi^4g^6 \frac{\ln^2(4 - U)}{4 - U}.
\end{equation}
With the same angular weight as at two loops, the integral is now
\begin{equation}
 \int_2^Y dU \, \frac{\ln^2(4 - U)}{4 - U}
 = \frac{\ln^3 2 - \ln^3(4 - Y)}{3}.
\end{equation}
Since $4 - Y = \delta^2 + O(\delta^4)$, the highest logarithm in the retarded
correlator at three loops is
\begin{equation}
   \Im\big[G^R_\beta(i\tau)\big]_{O(\lambda^3)}
 \sim -\frac{(\beta - 2\pi)^2\lambda^3}{6144\pi^4} \ln^3(\pi - \tau),
\end{equation}
where, as at two loops, the temperature expansion is taken first. Whether the sum of the
logarithms gives a finite answer at fixed weak coupling remains an open problem (see also
Ref.~\cite{Maldacena:2015iua}).

\section{The first string correction at large \texorpdfstring{$\lambda$}{lambda}}\label{sec:iib}

In Section~\ref{sec:einstein}, the ingoing scalar wave gave
$G^R_\beta(i\tau) \sim (\beta - 2\pi)^2/(16\delta^5)$ as $\delta = \pi - \tau$
approaches zero. Here, I compute the first correction to this result
at large $\lambda$, still in the planar limit. Since the black-hole mass
$\mu$ vanishes linearly in $\beta - 2\pi$, the term of interest is the
one proportional to $\mu^2$ in the scalar two-point function.

\subsection{The background and the scalar wave equation}
In AdS units, the string coupling $g_s$ and the string length $\ell_s$ are related
to the parameters of the gauge theory by \cite{Aharony:1999ti}
\begin{equation}
 g_s = \frac{\lambda}{4\pi N}, \qquad \ell_s^2 = \alpha' = \frac{1}{\sqrt{\lambda}} .
\end{equation}
Taking $N \to \infty$ at fixed $\lambda$ sets $g_s$ to zero. At tree
level, finite $\lambda$ still enters through the string length, which
becomes small compared with the AdS radius as $\lambda$ increases.
For bulk energies well below $1/\ell_s$, the scattering amplitude can
be expanded in powers of the energy. In the action, the first correction
to the two-derivative equations of supergravity has eight derivatives
and is proportional to $\ell_s^6 = \alpha'^3 = \lambda^{-3/2}$.

To find its contribution to $G^R_\beta$, one needs the part of this
interaction quadratic in the bulk field dual to $\mathcal O$. In five
dimensions this field is the scalar in Eq.~\eqref{eq:wave}. In ten
dimensions, the same scalar deforms the metric of the internal
five-sphere and the five-form flux supporting it
\cite{Arutyunov:1999en}. Both variations enter the interaction usually
denoted by $R^4$.

With constant dilaton, the relevant type IIB action in
the Einstein frame is (see, e.g., Ref.~\cite{Paulos:2008tn})
\begin{equation}
 I_{\rm IIB} = \frac1{2\kappa_{10}^2} \int d^{10}X\sqrt{-g}
 \left[R - \frac{F_{ABCDE}F^{ABCDE}}{4\cdot 5!}
       +\frac{\zeta(3)}{8\lambda^{3/2}} \mathcal W(C, \mathcal T)\right].
 \label{eq:IIB}
\end{equation}
Here, $\kappa_{10}$ fixes the 10$d$ Newton's constant and $R$ is the
Ricci scalar. At two derivatives, $F_5$ is varied in the action and its
self-duality condition $F_5 = *F_5$ is then imposed. On the background of
Eq.~\eqref{eq:metric} times a unit $S^5$, one has
$F_5 = 4(\mathrm{vol}_5 + \mathrm{vol}_{S^5})$, with the volume forms of the
black hole and the sphere, respectively. The interaction $\mathcal W$ is quartic in the 10$d$ Weyl tensor
$C$ and a tensor $\mathcal T$ built from $F_5$ and its derivative
\cite{Paulos:2008tn}. On the black-hole background,
$\bar{\mathcal T} = 0$ and $\bar C$ is proportional to $\mu/r^4$.
Consequently, the first variation of $\mathcal W$, which enters the
background equations, contains at least three powers of $\bar C$.
The scalar wave equation is obtained from the second variation. For
example, suppressing the index contractions in $C^4$, the terms linear
and quadratic in the fluctuation of $C$ are proportional to
\begin{equation}
 \bar C^3 \, \delta C = O(\mu^3) \, \delta C, \qquad
 \bar C^2 \, (\delta C)^2 = O(\mu^2) \, (\delta C)^2
 \qquad (r\ \text{fixed}) .
\end{equation}
Terms containing $\delta\mathcal T$ also enter at quadratic order
(Appendix~\ref{sec:ten}). Thus, the scalar propagates differently already
at order $\alpha'^3\mu^2$, even though the geometry first changes at
order $\alpha'^3\mu^3$.

Since the boundary correlator is computed at fixed $\beta$, we must also
check whether the correction shifts the horizon at this order. Let $r_h$
be the Einstein horizon radius at that $\beta$, as given by
Eq.~\eqref{eq:mass}. At the same temperature, Ref.~\cite{Galante:2013wta} finds the
following shift to first order in $\alpha'^3$ (in AdS units):
\begin{equation}
 \delta r_h = -\frac{5\zeta(3)}{4\lambda^{3/2}} \,
    \frac{(r_h^2 - 1)^3(1 + 3r_h^2)}{r_h^6(1 + 2r_h^2)} .
\end{equation}
By Eq.~\eqref{eq:metric}, $(r_h^2 - 1)^3 = \mu^3/r_h^6$, and the remaining
factors are finite at $r_h = 1$. Fixing the temperature therefore introduces
no horizon shift at the order $\alpha'^3\mu^2$ needed for the correlator.

\subsection{The first string correction from the ingoing scalar wave}

Let $\phi_{\rm Einstein}(r;\mu)$ denote the ingoing Einstein solution of
Eq.~\eqref{eq:wave} with unit source, and let $\phi_0(r) = \phi_{\rm Einstein}(r;0)$
be the Rindler solution in Eq.~\eqref{eq:unit-rindler-wave}. To keep the
first string correction to the leading change in the correlator, we can write
\begin{equation}
 \phi(r) = \phi_{\rm Einstein}(r;\mu)
       +\frac{\zeta(3)\mu^2}{\lambda^{3/2}} \, \phi_1(r) + \cdots .
\end{equation}
The factor multiplying $\phi_1$ already contains $\mu^2$, so the wave
operator acting on $\phi_1$ and the Einstein solution that appears on its
right-hand side can both be evaluated at $\mu = 0$. Expanding the quadratic action in Appendix~\ref{sec:ten} then gives
\begin{equation}
 \mathcal L_0\phi_1 = V_{\rm reg}\phi_0, \qquad
 \mathcal L_0 = \frac1{r^3}\partial_r(r^3 f_0\partial_r)
                +\frac{\omega^2}{f_0} - \frac{1 + p^2}{r^2} + 4, \qquad f_0 = r^2 - 1 .
 \label{eq:exterior-string-source}
\end{equation}
In Appendix~\ref{sec:ten}, I eliminate higher radial derivatives using
$\mathcal L_0\phi_0 = 0$ and choose the field variable in which
$V_{\rm reg}$ is regular at the horizon.

The correction $\phi_1$ must itself be ingoing at the horizon. At the boundary, the
coefficient of $r^{-2} \ln(r^{-2})$ is already fixed to one by the
uncorrected wave, so $\phi_1$ has zero source. Its remaining boundary
coefficient $B_1$ therefore gives the correction to the correlator,
\begin{equation}
 \phi_1(r) = \frac{1}{r^2} \big[B_1 + \cdots\big], \qquad
 \big[G^R_{\beta(\mu)}(\omega, p)\big]_{O(\alpha'^3\mu^2)}
   = -\pi^2 \, \frac{\zeta(3)\mu^2}{\lambda^{3/2}} \, B_1
      +\text{local terms},
\end{equation}
where the second equality follows from Eq.~\eqref{eq:ingoing-response}.

To obtain $B_1$ directly, multiply Eq.~\eqref{eq:exterior-string-source}
by $r^3\phi_0$ and subtract the unperturbed equation multiplied by $r^3\phi_1$. The left-hand side is a total derivative,
\begin{equation}
 \partial_r\big[r^3 f_0(\phi_0\partial_r\phi_1 - \phi_1\partial_r\phi_0)\big]
 = r^3 V_{\rm reg}\phi_0^2 .
\end{equation}
Integrating from the horizon to the boundary then gives
\begin{equation}
 2B_1 = \left[r^3 f_0(\phi_0 \partial_r \phi_1 - \partial_r \phi_0 \phi_1)\right]_{1}^{\infty}
      = \int_1^\infty dr \, r^3 V_{\rm reg}(r) \, \phi_0(r)^2 .
 \label{eq:exterior-string-integral}
\end{equation}
The factor of two follows from differentiating $\ln(1/r^{2})$ at the
boundary. The horizon term vanishes if the integral is first evaluated
sufficiently far in the upper half of the $\omega$ plane, where the
ingoing wave decays at the horizon. The retarded value at real frequency
is obtained by continuation from there. Since the identity uses the
wave equation twice at the same frequency, it is $\phi_0^2$ that appears
in the integral.

To evaluate the part of this integral that gives the leading pole, I use
the known Rindler response $B_0$, the boundary coefficient of $\phi_0$.
Differentiating $\mathcal L_0\phi_0 = 0$ with respect to $p^2$ and applying
the same boundary identity as in Eq.~\eqref{eq:exterior-string-integral} gives
\begin{equation}
 \mathcal L_0 \, \partial_{p^2}\phi_0 = \frac{\phi_0}{r^2}, \qquad
 2\partial_{p^2}B_0 = \int_1^\infty dr \, r \, \phi_0^2 .
\end{equation}
In Appendix~\ref{sec:ten}, I reduce the radial integral for $B_1$ to this
one by integration by parts. The term that supplies ten time derivatives
in the Fourier transform, and hence the leading pole, is
\begin{equation}
 B_1 = \omega^{10} \, \partial_{p^2} B_0
          \sum_{b = 1}^5\frac{s_b}{p^2 + b^2} + \cdots , \qquad
 (s_1, s_2, s_3, s_4, s_5) = \frac{1}{2048}(56, -64, -9, 16, 1).
 \label{eq:exterior-string-weights}
\end{equation}
The omitted terms give lower-order poles. To insert the displayed term
in the Fourier transform of Eq.~\eqref{eq:sine}, use the spectral density
of the Rindler solution,
\begin{equation}
 -2\pi^2 \Im\partial_{p^2}B_0
   = \partial_{p^2}\rho_{2\pi}(\omega, p)
   = \frac{\pi^3}{p} \, \partial_p f_\omega(p) ,
\end{equation}
where the last equality follows from $\rho_{2\pi}(\omega, p) = 2\pi^3 f_\omega(p)$.
With the momentum measure $p^2\,dp/(2\pi^2)$, the contribution to the retarded correlator is therefore
\begin{equation}
 \big[G^R_{\beta(\mu)}(t)\big]_{O(\alpha'^3\mu^2)}
 = \frac{\zeta(3)\mu^2}{2\lambda^{3/2}}
   \sum_{b = 1}^5 s_b\int_0^\infty d\omega \, \omega^{10} \sin(\omega t)
      \int_0^\infty dp \, \frac{p \partial_p f_\omega(p)}{p^2 + b^2} + \cdots .
\end{equation}
The two integrals are the ones evaluated in Section~\ref{sec:einstein}. Without the factor $\omega^{10}$, they give
$-\pi t e^{-bt}/(2\sinh t)$ for each $b$. Since
$\omega^{10} \sin(\omega t) = -\partial_t^{10} \sin(\omega t)$, this gives
\begin{equation}
 \big[G^R_{\beta(\mu)}(t)\big]_{O(\alpha'^3\mu^2)}
 = \frac{\pi}{4} \frac{\zeta(3)\mu^2}{\lambda^{3/2}} \,
    \partial_t^{10}\sum_{b = 1}^5 s_b \, \frac{t e^{-bt}}{\sinh t} + \cdots .
\end{equation}
The function differentiated here has a simple pole at $t = i\pi$.
Indeed, using Eq.~\eqref{eq:exterior-string-weights}, we have
\begin{equation}
 \sum_{b = 1}^5 s_b\,\frac{t e^{-bt}}{\sinh t}
 \sim -\frac{i\pi}{t - i\pi}\sum_{b = 1}^5(-1)^b s_b
 = \frac{3i\pi}{64(t - i\pi)} .
\end{equation}
Taking the ten time derivatives and continuing to $t = i\tau$,
we thus obtain
\begin{equation}
 \frac{3i\pi}{64}\,\frac{10!}{(t - i\pi)^{11}}
 \bigg|_{t = i(\pi - \delta)}
 = \frac{3\pi\,10!}{64\,\delta^{11}} .
\end{equation}
To this order, Eq.~\eqref{eq:mass} gives
$\mu^2 = (\beta - 2\pi)^2/(9\pi^2)$. Hence the first string correction to the retarded correlator is
\begin{equation}
 \big[G^R_\beta(i\tau)\big]_{O(\alpha'^3)}
 \sim \frac{(\beta - 2\pi)^2}{16} \,
       \frac{75600 \, \zeta(3)}{\lambda^{3/2}\delta^{11}} ,
 \qquad \delta \to 0^+ ,
\end{equation}
at leading order in $\beta - 2\pi$. This fixes the order of the pole and
its coefficient directly from the bulk wave equation. Only one
combination of terms in the quadratic action enters this coefficient,
as shown in Appendix~\ref{sec:ten}.

\subsection{Why the corrected geodesic misses the first stringy correction}
\label{sec:geo-limit}

Recall that in Einstein gravity, since the highest derivatives in
the scalar wave equation are contracted with the inverse metric, the
propagation of a short-wavelength disturbance is determined by the
lightcone of the background metric. It was precisely this property
of the wave equation that allowed us, by the Hadamard argument of
Section~\ref{sec:geodesic} (see also
Refs.~\cite{Grozdanov:2026cut,Grozdanov:2026ktq}), to determine the
location of the bouncing singularity by following a null geodesic
in the black-hole geometry.

In view of the calculation presented above, it is interesting to
consider what we would have obtained had we simply repeated the
geodesic calculation in the $\alpha'^3$-corrected black-hole
geometry. Since, at any fixed radial position outside the horizon,
the first correction to the metric is of order $\alpha'^3\mu^3$,
for a minimally coupled scalar propagating in this geometry we would
have found
\begin{equation}
 \big[G^R_{\beta(\mu)}(i\tau)\big]_{O(\alpha'^3\mu^2)} = 0
 \qquad\text{from the change in the metric alone}.
\end{equation}
For the scalar operator $\mathcal O$ studied in this paper, however,
we have just computed a nonzero contribution at precisely this order,
which, moreover, has an eleventh-order pole at $\tau = \pi$.
The origin of the discrepancy is particularly easy to see by
inspecting the first term in Eq.~\eqref{eq:vrad}, which is
proportional to the fourth power of the spatial momentum
($-6p^4/r^{12}$), whereas any correction to the metric in
Eq.~\eqref{eq:wave} can at most modify the coefficient of $p^2$.
It is also clear that the eleventh-order pole could not have arisen
from a perturbative shift of the bouncing time predicted by Einstein
gravity, since
\begin{equation}
 \frac{1}{(\delta + \Delta\tau_b)^5}
 = \frac{1}{\delta^5} - \frac{5\Delta\tau_b}{\delta^6}
 + O\left(\frac{(\Delta\tau_b)^2}{\delta^7}\right).
\end{equation}
To first order in $\Delta\tau_b$, we would thus obtain a sixth-order
pole (while a correction to the residue would, of course, leave the
order of the pole unchanged).

More generally, in theories of gravity with higher-derivative
corrections, one should therefore be somewhat careful when
identifying the time separation between the endpoints of a bouncing
geodesic with the location of a singularity in a dual CFT correlator.
If one is interested in the propagation of a minimally coupled
scalar in a given black-hole geometry, the usual geometric optics
argument still applies (see, for example, Ref.~\cite{Chen:2026efa},
where the geodesic prediction was checked against the scalar wave
equation in regular AdS black-hole backgrounds). In a holographic
calculation at finite 't Hooft coupling, however, one also needs
to determine how the higher-derivative interactions modify the
equation of motion of the bulk field dual to the operator of
interest. Note that the possibility that stringy corrections could
modify the bouncing singularity was already discussed in
Ref.~\cite{Fidkowski:2003nf}.

There is an additional difficulty with computing the correction to
the bouncing times $\tau_\pm$ themselves at fixed positive black-hole
mass, even if we restrict our attention to the geodesic calculation.
Namely, the expansion in $\alpha'$ performed above at a fixed radial
position outside the horizon breaks down as we approach the curvature
singularity at $r = 0$. To see this explicitly, recall that, at fixed
$\mu > 0$ and for sufficiently small $r$, the Einstein gravity
expression for $dt/dr = 1/f$ is of order $r^2/\mu$, while the formal
relative correction to the metric of Ref.~\cite{Galante:2013wta}
is of order $\alpha'^3\mu^3/r^{12}$. Expanding the integrand in
the expression for the bouncing time in powers of $\alpha'$ would
therefore give a divergent contribution proportional to
\begin{equation}
 \int_0 dr\,\frac{r^2}{\mu}\,\frac{\alpha'^3\mu^3}{r^{12}}
 = \alpha'^3\mu^2\int_0\frac{dr}{r^{10}} .
\end{equation}
Hence, while the calculation
presented here allows us to determine the first stringy correction
to the leading change in the retarded correlator as the state is
heated above the Rindler temperature, it does not tell us how either
of the two bouncing times changes at fixed positive mass.

\subsection{An independent calculation from the vacuum four-point function}

Having computed the first stringy correction to the bouncing
singularity by solving the scalar wave equation, we can now repeat
the calculation using the vacuum four-point function, much as we did at weak coupling. In
fact, since Eq.~\eqref{eq:continued-projection}
allows us to compute the coefficient of $(\beta - 2\pi)^2$ for
any $0 < \tau < \pi$, we can compare the two calculations over this
entire interval both at $\lambda = \infty$ and at order $\alpha'^3$.

Interestingly, both the Einstein gravity result and its first
stringy correction can be expressed in terms of derivatives of
the same function that we encountered in the one-loop calculation
at weak coupling (see Eq.~\eqref{eq:changedbox}),
\begin{equation}
 J(U) \equiv -\frac{\Delta B(U)}{2\pi i}
 = \int_0^1 \frac{dv}{1 - Uv(1 - v)}
 = \frac{\varphi}{\sin\varphi}, \qquad U = 4\sin^2(\varphi/2).
\end{equation}

At $\lambda = \infty$, $\mathcal H = -\bar D_{2422}$ in the conventions
of Ref.~\cite{Caron-Huot:2022sdy}. Expressing $\bar D_{2422}$ in terms
of derivatives of the scalar box $\bar D_{1111}$ and continuing its
logarithm as in Eq.~\eqref{eq:changedbox} gives
\begin{align}
 \Delta\mathcal H(U, V)
 &= -(3 + U\partial_U + V\partial_V) \, \partial_U\partial_V
                    \Delta\bar D_{1111}(U, V), \\
 \Delta\bar D_{1111}(U, V)
 &= -2\pi i\int_0^1\frac{dv}{1 + (V - 1)v - Uv(1 - v)} .
\end{align}
Taking the derivatives before setting $V = 1$ and writing $h = v(1 - v)$,
I find
\begin{equation}
 \Delta\mathcal H(U, 1)
 = -12\pi i\int_0^1 dv \, \frac{h^2}{(1 - Uh)^4}
 = -2\pi i \, \partial_U^3\big[U J(U)\big].
 \label{eq:einstein-projection}
\end{equation}

At order $\alpha'^3$, the contribution of the $R^4$ interaction
to the vacuum four-point function can also be written in terms
of the scalar box integral $B(U)$ (as I show in
Appendix~\ref{sec:ten}) \cite{Goncalves:2014ffa,Caron-Huot:2022sdy,Alday:2023mvu},
\begin{equation}
 \big[\mathcal H(U, 1)\big]_{O(\alpha'^3)}
   = \frac{120 \, \zeta(3)}{\lambda^{3/2}} \, L_U^3 B(U), \qquad
 L_U f = \partial_U\big(U\partial_U f\big).
 \label{eq:localvertex}
\end{equation}
Since taking $U$ once around the origin leaves the coefficients
of the differential operator $L_U$ unchanged, we can simply replace
$B$ by $\Delta B$ in taking the difference of the two orderings.
Using the identity $L_U^3 f = \partial_U^3(U^3\partial_U^3 f)$, I
then find
\begin{equation}
 \big[\Delta\mathcal H(U, 1)\big]_{O(\alpha'^3)}
 = -2\pi i \, \frac{120 \, \zeta(3)}{\lambda^{3/2}} \,
     \partial_U^3\big[U^3\partial_U^3 J(U)\big].
\end{equation}

The advantage of having written both contributions to
$\Delta\mathcal H$ in the form $-2\pi i \, \partial_U^3 f$ is that
the polynomial $w(U) = P(Y, U/Y)$ multiplying $\Delta\mathcal H$
in Eq.~\eqref{eq:continued-projection} is only quadratic in $U$.
Hence, after integrating by parts three times, the entire
contribution to the correlator comes from the two endpoints of
the integral,
\begin{equation}
 \frac{1}{36\pi Y}\int_0^Y dU \, w \, \partial_U^3 f
 = \frac{1}{36\pi Y}
 \big[w \, \partial_U^2 f - (\partial_U w)(\partial_U f)
                  + (\partial_U^2 w) f\big]_0^Y .
 \label{eq:contact}
\end{equation}
Consider first the lower limit of the integral, where
$J(U) = 1 + U/6 + O(U^2)$. In Einstein gravity ($f = UJ$), we have $f(0) = 0$,
$\left.\partial_U f(U)\right|_{U = 0} = 1$ and
$\left.\partial_U^2 f(U)\right|_{U = 0} = 1/3$, so that
\begin{equation}
 \left. \big[w \, \partial_U^2 f - (\partial_U w)(\partial_U f)
                  + (\partial_U^2 w) f\big]\right|_{U = 0}
 = \frac{w(0)}{3} - \left.\partial_U w(U)\right|_{U = 0}
 = \frac{36}{Y} - 6 .
\end{equation}
At order $\alpha'^3$, all three terms vanish since $f$ is
proportional to $U^3\partial_U^3 J$. At the upper limit, $Y = 4\sin^2(\tau/2)$, we can make use of the
following two relations,
\begin{equation}
 J(Y) = \frac{\tau}{\sin\tau}, \qquad
 Y(4 - Y) \, \partial_Y J(Y) = 2 + (Y - 2)J(Y).
\end{equation}
Differentiating the second relation as many times as required
and substituting the resulting expressions for the derivatives
of $J$ at $U = Y$, I recover the full Einstein gravity result of
Eq.~\eqref{eq:einstein-full} (including the terms regular at
$\tau = \pi$), while for the first stringy correction, I find
\begin{multline}
 \left.\partial_\beta^2 \big[G^R_\beta(i\tau)\big]_{O(\alpha'^3)}\right|_{\beta = 2\pi}
 = \frac{5 \, \zeta(3)}{6\pi\lambda^{3/2}(1 + \cos\tau)^2\sin^6\tau}\\
 {}\times\bigg[80 + 1187\cos^2\tau + 1376\cos^4\tau + 192\cos^6\tau\\
 {} - 3\cos\tau\left(111 + 502\cos^2\tau + 308\cos^4\tau + 24\cos^6\tau\right)
                    \frac{\tau}{\sin\tau}\bigg] .
 \label{eq:closed-contact}
\end{multline}
Note that we could have read off the orders of both poles directly from the upper limit of the
integral in Eq.~\eqref{eq:contact}.
Indeed, since $w(Y) \to 6$ as $\tau \to \pi^-$, the most singular
contribution comes from $w(Y)\partial_Y^2 f(Y)$, which involves
up to two derivatives of $J$ in Einstein gravity and five at order
$\alpha'^3$. With $J(Y) \sim \pi/\sqrt{4 - Y}$ and $4 - Y \simeq
\delta^2$, we thus obtain a fifth- and an eleventh-order pole,
respectively. More explicitly, expanding Eq.~\eqref{eq:closed-contact}
gives
\begin{equation}
 \left.\partial_\beta^2 \big[G^R_\beta(i\tau)\big]_{O(\alpha'^3)}\right|_{\beta = 2\pi}
 \sim \frac{1}{8} \, \frac{75600\zeta(3)}{\lambda^{3/2}\delta^{11}},
 \qquad \delta \to 0^+ .
 \label{eq:r4}
\end{equation}
Multiplying this expression by $(\beta - 2\pi)^2/2$, we thus
recover both the order and the coefficient of the pole obtained
above by solving the corrected scalar wave equation. In fact, as shown
in Appendix~\ref{sec:ten}, the wave equation reproduces the full
expression in Eq.~\eqref{eq:closed-contact}, including the terms regular
at $\tau = \pi$.

\section{Resolution of the bouncing singularity at tree level in string theory}\label{sec:string}

When $\delta = \pi - \tau$ is held fixed and the string length is taken to
zero, the expansion in Section~\ref{sec:iib} recovers the Einstein pole.
It is less clear what happens if one approaches the bouncing time at
large but finite $\lambda$. Indeed, the first correction grows relative
to the Einstein answer as $(\ell_s/\delta)^6$. Here, I keep the leading
term in $\beta - 2\pi$ and take $\ell_s = \lambda^{-1/4}$ and $\delta$ to
zero together, with their ratio $z = \delta/\ell_s$ held fixed and $N$
infinite. This gives a function of $z$. Its large positive $z$ behaviour
can be compared with the wave calculation, while its value at $z = 0$
determines whether the bouncing singularity survives in this limit.

\subsection{The energy and angle of the collision}

Since the two derivatives with respect to $\beta$ in
Eq.~\eqref{eq:flat-stresses} insert two energy densities, the
scattering process in the bulk that we would naturally consider
is that of two gravitons and two scalars. It is somewhat simpler,
however, to start directly from Eq.~\eqref{eq:continued-projection},
where I have already performed the two radial integrals, in which
case all we need is the flat-space limit of the vacuum four-point
function of four scalars of dimension two
\cite{Gary:2009ae,Okuda:2010ym,Maldacena:2015iua}.

Consider first the positions of the four insertions in the limit
$\tau \to \pi^-$, in which the upper limit $Y = 4\sin^2(\tau/2)$
of the integral in Eq.~\eqref{eq:continued-projection} approaches
four. At $U = 4$ and $V = 1$, the two energy densities are inserted
at antipodal points on the unit two-sphere, while the two scalars
are inserted at the spatial origin at Euclidean times $\pm 1$.
In flat Euclidean space, the four insertions therefore lie at the
ends of two perpendicular diameters of the unit three-sphere.
On the sheet reached by taking $U$ once around zero, all four
points can be connected by null rays to a common point in the bulk
\cite{Maldacena:2015iua}, with the two diameters determining the
directions of the incoming and outgoing particles in the local
centre-of-mass frame. Equivalently, in the notation of
Ref.~\cite{Okuda:2010ym}, the scattering angle $\theta$ is given by
\begin{equation}
 \sin^2(\theta/2) = -\frac{t}{s}
 = \lim_{U \to 4^-} \frac{1}{\sqrt{U}} = \frac{1}{2}.
\end{equation}
The particles thus scatter at a \emph{right angle} and, denoting
the energy of either incoming particle by $E$, the three Mandelstam
variables are
\begin{equation}
 s = 4E^2, \qquad t = u = -2E^2 .
\end{equation}

Near $U = 4$, the leading contribution to the analytically continued
four-point function can be written as an integral of the flat-space
scattering amplitude over the energy $E$
\cite{Okuda:2010ym,Maldacena:2015iua}. The dependence of this
integral on how close we are to $U = 4$ enters through the propagation
of the four external waves to and from the point in the bulk at which
they scatter. More precisely, this propagation gives rise to a
modified Bessel function with argument $\xi \ell_s \sqrt{s}$, where
$\ell_s \sqrt{s}$ is the total energy in string units and $\xi$ is
determined by the positions of the four boundary insertions.
To express $\xi$ in terms of our cross ratios, we can use the fact that the determinant of the matrix of
squared distances is
\begin{equation}
 \det\big(x_{ij}^2\big) = (x_{13}^2 x_{24}^2)^2
 \big[(1 - U - V)^2 - 4UV\big],
\end{equation}
where, for $V = 1$, the expression in square brackets reduces to
$U(U - 4)$. Writing
$q = \sqrt{4 - U}$ and setting the AdS radius to one, Eq.~(2.8)
of Ref.~\cite{Okuda:2010ym} then gives
\begin{equation}
 \xi^2 = -\frac{1}{\ell_s^2}
 \left.\frac{(1 - U - V)^2 - 4UV}{4U\sqrt V}\right|_{V = 1}
 = \frac{4 - U}{4\ell_s^2}, \qquad \xi \ell_s \sqrt{s} = Eq .
\end{equation}
In four boundary dimensions, the dependence on $U$ is particularly
simple, since the Bessel function appearing in Eq.~(2.9) of the
same reference gives
\begin{equation}
 (Eq)^{-1/2} K_{1/2}(Eq) = \sqrt{\frac{\pi}{2}} \, \frac{e^{-Eq}}{Eq}.
\end{equation}

In addition, each of the four external scalars of dimension $\Delta$
contributes a factor of $E^{\Delta - 1}$ to the energy integral
\cite{Okuda:2010ym,Maldacena:2015iua}, giving a total of $E^4$
in our case. To extract $\Delta\mathcal H$ from the four-point
function, recall that the free terms in Eq.~\eqref{eq:weak-four-scalar}
give no difference between the two orderings and that the factor
$1 + U^2 + V^2$ multiplying $\mathcal H$ is finite and nonzero at
$U = 4$ and $V = 1$. Hence, denoting the flat-space scattering
amplitude of the four scalars by $\mathcal A$, we have, to leading
order near $U = 4$,
\begin{equation}
 \Delta\mathcal H(U, 1) \propto
 \int_\gamma dE \, E^4 \, \frac{e^{-Eq}}{Eq} \,
              \mathcal A(4E^2, -2E^2, -2E^2).
 \label{eq:thermal-scattering}
\end{equation}
Here, the choice of the integration contour $\gamma$ depends on the
ordering of the four operators, as I discuss below.

To fix the overall normalisation in Eq.~\eqref{eq:thermal-scattering},
we can make use of the fact that at $\lambda = \infty$, we have
already computed $\Delta\mathcal H$ in Eq.~\eqref{eq:einstein-projection}.
At a fixed scattering angle, the two-derivative supergravity
amplitude is proportional to $E^2$, so that the integrand in
Eq.~\eqref{eq:thermal-scattering} is proportional to
$E^6 e^{-Eq}/(Eq)$. Indeed, using $J(U) \sim \pi/q$, we find
\begin{equation}
 \Delta\mathcal H_\infty(U, 1)
 = -2\pi i \, \partial_U^3\big[U J(U)\big]
 \sim -\frac{15 i\pi^2}{q^7}
 = -\frac{i\pi^2}{8}\int_0^\infty dE \, E^6 \, \frac{e^{-Eq}}{Eq}.
 \label{eq:scalar-energy}
\end{equation}

It is interesting to note that the factor of $1/q$ coming from the
propagation of the external waves, which is itself singular at
$U = 4$, gives a perfectly finite contribution to the thermal
two-point function at any fixed positive $E$. Indeed, changing
the integration variable from $U$ to $q$ in
Eq.~\eqref{eq:continued-projection}, we have $dU = -2q \, dq$, so that
\begin{equation}
 \int_0^Y dU \, \frac{e^{-Eq}}{Eq}
 = \frac{2}{E}\int_{\sqrt{4 - Y}}^2 dq \, e^{-Eq}
 = \frac{2}{E^2} \left(e^{-E\sqrt{4 - Y}} - e^{-2E}\right).
 \label{eq:integrated-kernel}
\end{equation}
Whether or not the thermal correlator is singular at $\tau = \pi$
therefore depends on the convergence of the remaining integral
over $E$ at large energies.

To see this explicitly, consider large $E$ with $E\delta$ held
fixed. In this limit, the exponential in
Eq.~\eqref{eq:integrated-kernel} restricts the integral to values
of $q$ of order $1/E$, so that
\begin{equation}
 4 - U = q^2 = O(E^{-2}), \qquad
 4 - Y = 4\sin^2(\delta/2) = \delta^2 + O(\delta^4) = O(E^{-2}).
\end{equation}
To leading order, we can therefore set $U = Y = 4$ in the polynomial
weight in Eq.~\eqref{eq:continued-projection}, while keeping the
dependence on $\delta$ in the exponential in
Eq.~\eqref{eq:integrated-kernel}. Thus,
\begin{equation}
 \frac{P(Y, U/Y)}{Y} \simeq \frac{P(4, 1)}{4} = \frac32, \qquad
 \int_0^Y dU\,\frac{e^{-Eq}}{Eq} \simeq \frac{2}{E^2}e^{-E\delta}.
\end{equation}
Substituting Eq.~\eqref{eq:scalar-energy}
into Eq.~\eqref{eq:continued-projection}, I then recover the
Einstein gravity result of Section~\ref{sec:einstein},
\begin{equation}
 G^R_\beta(i\tau) \sim \frac{(\beta - 2\pi)^2}{384}
       \int_0^\infty dE \, E^4 e^{-E\delta}
   = \frac{(\beta - 2\pi)^2}{16\delta^5}.
 \label{eq:laplace}
\end{equation}
We can now also see directly from Eq.~\eqref{eq:laplace} that the
energies responsible for the bouncing singularity are of order
$1/(\pi - \tau)$. Hence, already at $\pi - \tau \sim \ell_s$,
the calculation of the thermal two-point function requires knowledge
of the scattering amplitude at energies of order the string scale.

\subsection{From the scattering amplitude to the boundary retarded correlator}
At $E \gg 1$ in AdS units, the external particles can be treated as
massless, although the string states they exchange can be massive. Let
$\mathcal A_{\rm string}$ and $\mathcal A_{\rm sugra}$ be the tree-level
flat-space amplitudes in string theory and in two-derivative supergravity,
respectively. Their ratio is the Virasoro-Shapiro factor
\cite{Green:1987sp,Alday:2023mvu},
\begin{equation}
 \frac{\mathcal A_{\rm string}(s, t, u)}{\mathcal A_{\rm sugra}(s, t, u)}
 = \prod_{v = s, t, u}
      \frac{\Gamma(1 - \alpha' v/4)}{\Gamma(1 + \alpha' v/4)},
 \qquad s + t + u = 0 .
\end{equation}
For the correlator, we need this ratio at a right angle, where
$t = u = -s/2$. It then depends on a single variable, $S = \alpha' s/4 = \ell_s^2E^2$.
Denoting the ratio at this angle by $\mathcal V(S)$ gives
\begin{equation}
 \mathcal V(S) \equiv
 \frac{\mathcal A_{\rm string}(s, -s/2, -s/2)}{\mathcal A_{\rm sugra}(s, -s/2, -s/2)}
 = \frac{\Gamma(1 - S) \, \Gamma(1 + S/2)^2}
        {\Gamma(1 + S) \, \Gamma(1 - S/2)^2}.
 \label{eq:virasoro}
\end{equation}
The dependence on the external polarisations cancels in the ratio.
In particular, the same factor multiplies the supergravity amplitude
for the scattering of two scalars and two gravitational perturbations
in Eq.~\eqref{eq:flat-stresses}. At low energy, $\mathcal V(0) = 1$,
as required by the Einstein limit.

To include the string corrections, we therefore only need to multiply
the integrand in Eq.~\eqref{eq:scalar-energy} by $\mathcal V(\ell_s^2 E^2)$.
Since this factor is independent of $U$ at the angle considered here,
the integral in Eq.~\eqref{eq:integrated-kernel} is unchanged. Hence,
\begin{equation}
 G^R_\beta(i\tau)
 \simeq \frac{(\beta - 2\pi)^2}{384}
       \int_\gamma dE \, E^4 e^{-E\delta} \, \mathcal V(\ell_s^2E^2).
 \label{eq:energy-response}
\end{equation}
Here, I have kept the coefficient of $(\beta - 2\pi)^2$ to leading
order at large $\lambda$ and fixed $z = \delta/\ell_s$.

To fix $\gamma$, consider the poles on the positive energy axis. In Eq.~\eqref{eq:virasoro}, the poles at even
positive $S$ are cancelled by the denominator. The poles at odd
positive $S$ remain, and correspond to the production of a massive
intermediate string state. Which side of these poles is appropriate
for $G^R_\beta$? In Section~\ref{sec:ordering}, the continuation $a \to e^{i\pi}a$ interchanges the scalar positions
at $\pm a$, so that an OPE term transforms as
\begin{equation}
 a^\Delta \to e^{i\pi\Delta}a^\Delta .
\end{equation}
On the other hand, for an exchanged operator of spin $\ell$, the
prescription $s + i0$ gives the phase \cite{Maldacena:2015iua,Caron-Huot:2024tzr}
\begin{equation}
 e^{-i\pi(\Delta - \ell - 2\Delta_{\mathcal O})} = e^{-i\pi\Delta},
\end{equation}
where I used the fact that $\Delta_{\mathcal O} = 2$ and only even
spins occur in the OPE of two identical scalars.
The ordering used here
therefore requires the conjugate prescription $s - i0$.

\begin{figure}[tb]
\centering
\raisebox{-\height}{\includegraphics{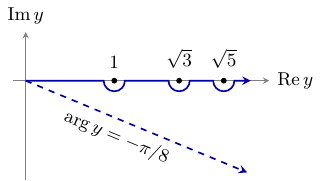}}
\caption{Integration over string energy $y = \ell_s E$ in Eq.~\eqref{eq:profile}. The solid
contour passes below the poles at $y = 1, \sqrt{3}, \sqrt{5}, \ldots$, as required by the
boundary ordering in Figure~\ref{fig:path}. The integral can be evaluated on the dashed ray by
deforming the contour without crossing a pole.}\label{fig:energy-path}
\end{figure}

In terms of $y = \ell_s E$, the prescription $s - i0$ requires the path
from zero to positive infinity to pass \emph{below} the poles at
$y = 1, \sqrt 3, \sqrt 5, \ldots$, as shown in Figure~\ref{fig:energy-path}.
Each small semicircle therefore contributes $+i\pi$ times the residue
of the integrand at that pole, in addition to the principal value.
The angle of the dashed ray in Figure~\ref{fig:energy-path} can be
chosen for convenience. Indeed, for
\begin{equation}
 y = re^{i\varphi}, \qquad -\frac{\pi}{4} < \varphi < 0,
\end{equation}
the ray passes below all the poles and, since $S = y^2$, we have
$\Re S = r^2\cos(2\varphi) > 0$. As shown in Section~\ref{sec:string-limits}, $\mathcal V(S)$
decays as $4^{- \Re S}$ in magnitude at
large $r$ on these rays. To deform the original contour onto such a ray, we can
close it with arcs of radii $\sqrt{2n}$, with $n$ a positive integer.
The arcs then meet the real axis halfway between successive poles
in $S$, and the tangent in Eq.~\eqref{eq:string-pole-residues} stays
bounded on them. Their contribution vanishes as $n \to \infty$. Here, for concreteness, I choose $\varphi = -\pi/8$. With
$z = \delta/\ell_s$, Eq.~\eqref{eq:energy-response} then becomes
\begin{equation}
 G^R_\beta \big(i(\pi - \ell_s z)\big)
 \simeq \frac{(\beta - 2\pi)^2}{16\ell_s^5} \, F(z), \qquad
 F(z) = \frac{1}{24}\int_0^{e^{-i\pi/8}\infty}
             dy \, y^4e^{-zy} \mathcal V(y^2).
 \label{eq:profile}
\end{equation}

\subsection{The Einstein gravity limit and the value at the bouncing time}\label{sec:string-limits}

Consider first separations $\ell_s \ll \delta \ll 1$. In this regime, $z \gg 1$ and
the exponential in Eq.~\eqref{eq:profile} restricts the integral to
$y$ of order $1/z$, where $\mathcal V(y^2)$ can be expanded at zero.
For $|x| < 1$, one has
\begin{equation}
 \ln\Gamma(1 + x) = -\gamma_{\rm E}x
       + \sum_{k \geq 2}\frac{(-1)^k\zeta(k)}{k}x^k.
\end{equation}
In the logarithm of Eq.~\eqref{eq:virasoro}, the even powers cancel between numerator and
denominator and the linear term vanishes because $s + t + u = 0$. This gives
\begin{equation}
 \ln\mathcal V(S) = \frac{\zeta(3)}{2}S^3
              + \frac{3\zeta(5)}{8}S^5 + O(S^7).
\end{equation}
For a term $c_k S^k$ in the amplitude, the energy integral in
Eq.~\eqref{eq:profile} is simply the Laplace integral
\begin{equation}
 \frac{c_k}{24}\int_0^\infty dy\,y^{2k + 4}e^{-zy}
 = \frac{c_k(2k + 4)!}{24z^{2k + 5}},
\end{equation}
where, for each individual term, we can rotate the contour back to
the positive real axis. In particular, the first correction,
$\zeta(3)S^3/2$, has coefficient $10!\, \zeta(3)/(2\cdot 4!) = 75600 \, \zeta(3)$
after integration. Including the next terms gives us
\begin{align}
 F(z)&\sim z^{-5} + 75600 \, \zeta(3)z^{-11}
       +1362160800 \, \zeta(5)z^{-15}\nonumber\\
     &\qquad + 108972864000 \, \zeta(3)^2z^{-17} + \cdots, \qquad z \to +\infty .
 \label{eq:limits}
\end{align}
Restoring $\delta = \ell_s z$ and the prefactor in Eq.~\eqref{eq:profile}
therefore gives the following expansion of the retarded correlator,
\begin{equation}
 G^R_\beta(i\tau) \sim \frac{(\beta - 2\pi)^2}{16}
 \left[\frac{1}{\delta^5}
 +\frac{75600 \, \zeta(3)\ell_s^6}{\delta^{11}} + \cdots\right],
 \qquad \ell_s \ll \delta \ll 1 .
\end{equation}
The first term is the Einstein result in Eq.~\eqref{eq:poles}, and the
second reproduces the pole and coefficient obtained from the corrected
scalar wave equation in Section~\ref{sec:iib}. Finally, note that the factorial from the
energy integral explains why this expansion is an asymptotic series.

At the bouncing time, $z = 0$, the factor $e^{-zy}$ no longer suppresses
large energies. With the Einstein amplitude, one is left with the
divergent integral of $y^4$. For the string amplitude,
the reflection formula for the gamma function gives
\begin{equation}
 \mathcal V(S) = \frac{S\Gamma(S/2)^4}{8\pi\Gamma(S)^2} \tan\frac{\pi S}{2}.
 \label{eq:string-pole-residues}
\end{equation}
To see which part of this expression suppresses large energies, use the
duplication formula for $\Gamma(S)$ in the denominator. This gives
\begin{equation}
 \mathcal V(S) = 4^{-S} \, \frac{S}{2}
   \left[\frac{\Gamma(S/2)}{\Gamma((S + 1)/2)}\right]^2
   \tan\frac{\pi S}{2}.
\end{equation}
By Stirling's formula, the ratio of gamma functions is asymptotic to
$(S/2)^{-1/2}$, so its square cancels $S/2$ at large $|S|$. With $S = y^2$
and $-\pi/4 < \arg y < 0$, the tangent is bounded at large energy. The
suppression therefore comes from $|4^{-S}| = \exp[-2(\ln2) \Re S]$,
uniformly between any two fixed rays in this sector.

\begin{figure}[tb]
\centering
\makebox[\linewidth][c]{\includegraphics{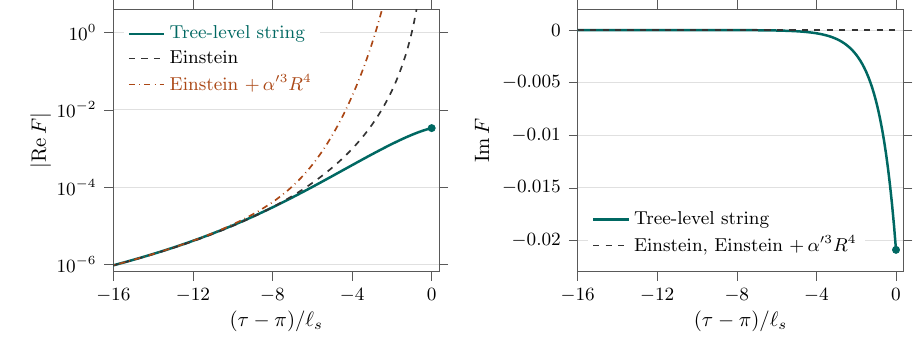}}
\caption{The function $F$ that gives the leading tree-level string contribution to the
retarded correlator near the Rindler temperature, $G^R_\beta(i\tau) \simeq (\beta - 2\pi)^2
F/(16\ell_s^5)$. In both panels the separation $\tau$ increases towards the bouncing time
$\pi$, where the dots mark the string result.
{\bf (Left:)} Magnitude of the real part, shown on a logarithmic scale. The Einstein gravity
prediction and the sum of the Einstein gravity and $\alpha'^3 R^4$ terms both diverge, while
the string result reaches a finite value.
{\bf (Right:)} Imaginary part for the retarded ordering, shown on a linear scale. The dashed
line at zero is common to both gravitational approximations. The string result approaches $
\Im F(0) \simeq -0.02091$.}
\label{fig:profile}
\end{figure}

On the ray $y = re^{-i\pi/8}$ used in Eq.~\eqref{eq:profile},
$ \Re S = r^2/\sqrt{2}$. The integrand at $z = 0$ is consequently
bounded at large $r$ by a constant times $r^4\exp[-\sqrt{2}(\ln2)r^2]$.
For complex $z$, the factor $e^{-zy}$ adds at most $e^{|z|r}$,
and each derivative with respect to $z$ adds only a power of $r$.
Hence, at large $r$,
\begin{equation}
 \left|\partial_z^n\left[y^4 e^{-zy}\mathcal V(y^2)\right]\right|
 \leq C\, r^{4 + n}\exp\left[-\sqrt{2}(\ln 2) r^2 + |z|r\right] .
\end{equation}
The integral and
all of its derivatives thus converge uniformly on compact sets of $z$.
It follows that $F$ is entire. Evaluating the integral at the bouncing
time, $z = 0$, I find
\begin{align}
 G^R_\beta(i\pi) &\simeq
 \frac{(\beta - 2\pi)^2}{16\ell_s^5} \, F(0) = \frac{(\beta - 2\pi)^2}{16} \lambda^{5/4} F(0), \\
 F(0) &= 0.003363061824 - 0.020905837602 \, i .
\end{align}
As a check of the procedure, integrating along $\arg y = -\pi/6$ gives the same value to
all the digits shown. Thus, the leading term in the retarded correlator near the Rindler
temperature is smooth through the bouncing time in the string calculation,
and its coefficient there grows as $\ell_s^{-5} = \lambda^{5/4}$.
Figure~\ref{fig:profile} shows how this limit is approached. The Einstein result and its first
supergravity correction are both real, while the string result also has an imaginary part.

\subsection{Exchange of massive string states}

The imaginary part of $F(z)$ shown in Figure~\ref{fig:profile}
comes entirely from the exchange of massive string states. Indeed,
since for real $z > 0$ the integrand in Eq.~\eqref{eq:profile} is
real between any two successive poles on the positive real axis,
we can obtain $F(z)^*$ simply by reflecting the contour about this
axis (so that it now passes above the poles). In taking the
difference $F(z) - F(z)^* = 2i \Im F(z)$, we thus integrate
counterclockwise around the positive-energy poles, picking up
$2\pi i$ times the sum of their residues.

Changing the integration variable from $y$ to $S = y^2$ (so that
$y^4dy = S^{3/2}dS/2$) and using the fact that the residue of
$\tan(\pi S/2)$ at any odd integer $S = m$ is $-2/\pi$, I find from Eq.~\eqref{eq:string-pole-residues} that
\begin{equation}
 \underset{S = m}{\mathrm{Res}}\,\mathcal V(S)
 = -\frac{m}{4\pi^2}\frac{\Gamma(m/2)^4}{\Gamma(m)^2},
 \qquad m = 1, 3, 5, \ldots .
\end{equation}
Multiplying by the measure and the exponential evaluated at $S = m$,
and including the factor of $1/24$ in Eq.~\eqref{eq:profile}, I thus find
\begin{equation}
 - \Im F(z) = \frac1{192\pi}
 \sum_{m = 1, 3, 5, \ldots}m^{5/2}
 \frac{\Gamma(m/2)^4}{\Gamma(m)^2}e^{-z\sqrt m}.
 \label{eq:levels}
\end{equation}
Here, each term in the sum includes all the string states at a
given mass level $m$ (recall that only the odd levels contribute
at a right angle). Even at the bouncing time, where
$e^{-z\sqrt m} = 1$, the contributions of the successive levels
decrease as $4^{-m}$ times a power of $m$. In fact, the lightest
massive level alone contributes $\pi e^{-z}/192$, accounting for
about $78\%$ of $-\Im F(0)$ at $\tau = \pi$.

The same exponential suppression ensures that the sum in
Eq.~\eqref{eq:levels} converges also for real $\tau > \pi$, i.e.,
for negative $z = (\pi - \tau)/\ell_s$. As we increase $\tau$
past the bouncing time, however, successively heavier string
states dominate the sum. Indeed, writing $z = -L$, with $L$ large
and positive, we can complete the square in the exponent in Eq.~\eqref{eq:levels},
\begin{equation}
 -2(\ln 2)m + L\sqrt m
 = \frac{L^2}{8\ln 2}
   -2(\ln 2)\left(\sqrt m - \frac{L}{4\ln 2}\right)^2 .
\end{equation}
The exponential factor is thus largest for $\sqrt m \simeq L/(4\ln 2)$.
Hence, up to powers of $L$, $-\Im F(-L)$
grows as $\exp[L^2/(8\ln2)]$, as does $|F(-L)|$ to leading
exponential accuracy.\footnote{Equation~\eqref{eq:levels} gives $-\Im F(-L)$ as a sum of residues,
and $|F(-L)| \geq |\Im F(-L)|$. For an upper bound use any fixed ray $y = r e^{-i\theta}$
in \eqref{eq:profile}, $0 < \theta < \pi/4$. The large-$r$ exponential
has magnitude bounded by a constant times
$\exp[-2(\ln2)r^2\cos(2\theta) + L r\cos\theta]$ times a polynomial.
Maximising over $r$ and then taking $\theta \to 0^+$ gives
$\limsup_{L \to \infty}L^{-2} \ln|F(-L)| \leq 1/(8\ln2)$.}
For example, $|F(-2)| = 0.3044$ and $|F(-4)| = 11.84$. Thus, on
the same scale $\ell_s$ on which the Einstein gravity approximation
breaks down as we approach $\tau = \pi$ from below, the magnitude
of the correlator grows rapidly as we continue past the bouncing
time (where, for real $\tau > \pi$, we are already outside the
Rindler OPE domain $|\Re\tau| < \pi$ discussed in
Section~\ref{sec:finite-rank}).

\paragraph{Range of validity.}
In deriving Eq.~\eqref{eq:profile}, I first took $\lambda \to \infty$
at fixed $z = (\pi - \tau)/\ell_s > 0$ and only then continued
$F(z)$ to $z = 0$ (and subsequently to negative $z$). To determine
whether the correlator is regular at $\tau = \pi$ for a given finite
$\lambda$, one would need to know how the curvature of AdS affects
the scattering amplitude at arbitrarily high energies.

More explicitly, denoting the AdS radius in string units by
$R = 1/\ell_s$, consider the limit $R \to \infty$ at fixed $|S|/R$.
In this limit, the first correction due to the curvature of AdS
multiplies the flat-space amplitude by a factor of the form
$\exp[(S^2/R^2)W]$, where $W$ depends only on the scattering angle
\cite{Alday:2023pzu}. Thus, at a right angle, the correction to the
exponent is of order one, while the flat-space amplitude decreases
exponentially with $|S|$ along our contour. At fixed $R$, however,
the integral extends to arbitrarily large $|S|/R$, for which the
above estimate gives no bound on the amplitude.

We can also see how far past the bouncing time we might expect
to trust the flat-space calculation. Since for large negative $z$
the dominant string levels have $S \sim z^2$, the correction to
the exponent is of order $z^4/R^2$ and can thus become of order
one already at $|z| \sim \sqrt R = \lambda^{1/8}$ (i.e., while $|\tau - \pi| = |z|/R \ll 1$).

\section{The correlator at fixed temperature and at finite $N$}\label{sec:string-loop}

In Sections~\ref{sec:einstein}--\ref{sec:string}, I expanded
$G^R_\beta(i\tau)$ about $\beta = 2\pi$ at fixed $\tau$. If, instead, the
state is held at a specified fixed temperature, $0 < \beta < 2\pi$, Eq.~\eqref{eq:bounce-time}
gives two distinct bouncing times. The purpose of this section is to determine how much we can
say, at this point, about the nature of the singularity at finite $N$. In particular, I first
ask, in general, whether the correlator is
regular at each of these distinct singularities, and then return to the leading change near the
Rindler temperature (as above), now at finite $N$.

\subsection{The two bouncing times at fixed temperature}\label{sec:finite-rank}\label{sec:weak-fixed}

As in Section~\ref{sec:heating}, place the two scalars at flat Euclidean times
$x^0 = \pm a$, where $a = \tan(\tau/4)$, and expand their product in local
operators at $x^0 = 0$. The identity contributes $(2a)^{-4}$ in flat
coordinates. Multiplying by the two scalar Weyl factors in
Eq.~\eqref{eq:flat-stresses} gives the familiar factor
$[2\sin(\tau/2)]^{-4}$. Relative to the identity, an operator of
dimension $D$ contributes a power $a^D$. Taking the thermal expectation
value of the expansion therefore gives
\begin{equation}
 G_\beta(\tau) = \frac{1}{[2\sin(\tau/2)]^4}
          \left[1 + \sum_{D > 0}b_D(\beta) \, a^D\right].
 \label{eq:thermal-ope}
\end{equation}
Here, $b_D(\beta)$ sums the OPE coefficients times the one-point functions
of operators of dimension $D$ in this state, with any spin indices contracted
with the unit vector along the flat Euclidean time axis, since the
scalars are at $(a, \mathbf 0)$ and $(-a, \mathbf 0)$. I first keep $N$ finite and use
the dimensions and coefficients of the full theory.

The question is whether the two orderings in Eq.~\eqref{eq:continue}
can both be continued to $\tau_+$ and $\tau_-$. I follow Komargodski's
argument for the thermal state in flat space \cite{Komargodski:2026oob}.
The assumption we need on $H^3$ concerns real Euclidean separations.
If a ball encloses the two insertions and fits inside the thermal
geometry without overlapping a periodic copy of itself, I assume that
Eq.~\eqref{eq:thermal-ope}, summed in order of increasing dimension,
converges to the Euclidean correlator
\cite{Pappadopulo:2012jk,Iliesiu:2018fao}. The remaining question is then how large can $|a|$ be for such a ball to exist?

For real $a$, a ball of radius $r$ centred at the flat Euclidean origin, $(x^0, \mathbf X) =
(0, \mathbf 0)$, encloses both scalars when $|a| < r$. To find which of these balls fit
inside one thermal period, we can invert the map in Eq.~\eqref{eq:thermal-ball-map} to obtain
\begin{equation}
 \tan u = \frac{2x^0}{1 - |x|^2}, \qquad |x|^2 = (x^0)^2 + |\mathbf X|^2 .
\end{equation}
For $|x| \leq r < 1$, the largest and smallest values of $u$ occur
at $x^0 = \pm r$ and are $\pm 2\arctan r$. The ball thus occupies an interval of length $4\arctan r$ in $u$.
Since $u$ is identified with $u + \beta$, it is sufficient to require
\begin{equation}
 |a| < r < 1, \qquad 4\arctan r < \beta .
\end{equation}
For $\beta < \pi$, the second inequality requires $r < \tan(\beta/4)$.
For $\beta \geq \pi$, it holds for every $r < 1$. Hence a ball enclosing
both insertions can be chosen for any real $|a| < R_\beta$, where
\begin{equation}
 R_\beta =
 \begin{cases}
  \tan(\beta/4),&0 < \beta < \pi, \\[2pt]
  1,&\pi \leq \beta \leq 2\pi .
 \end{cases}
 \label{eq:thermal-radius}
\end{equation}

How does convergence at real separation help us with the retarded
ordering? Take a complex $a$ with $0 < |a| < R_\beta$, and choose a
positive real $r_0$ between $|a|$ and $R_\beta$. We already know that
the sum in Eq.~\eqref{eq:thermal-ope} converges at $a = r_0$. The thermal coefficients $b_D$ can have either sign,
so it is useful to keep all terms up to a given dimension together.
Denote their sum by
\begin{equation}
 A(L) = \sum_{0 < D \leq L} b_D r_0^D .
\end{equation}
As $L$
increases, $A(L)$ approaches a finite limit and is therefore bounded. Now write
$a^D = r_0^D e^{-wD}$, where $w = \ln(r_0/a)$ is taken on the branch reached
by continuing the two scalars. Summing by parts up to a finite dimension $L_0$, we have
\begin{equation}
 \sum_{0 < D \leq L_0} b_D a^D
 = e^{-wL_0}A(L_0) + w\int_0^{L_0} dL\,e^{-wL}A(L).
\end{equation}
Indeed, a term $b_D r_0^D$ first enters $A(L)$ at $L = D$, so that
its coefficient on the right-hand side is
\begin{equation}
 e^{-wL_0} + w\int_D^{L_0}dL\,e^{-wL} = e^{-wD}.
\end{equation}
Since $A(L_0)$ is bounded
and $\Re w = \ln(r_0/|a|) > 0$, the boundary term $e^{-wL_0}A(L_0)$ vanishes as
$L_0 \to \infty$. The correlator can thus be written as
\begin{equation}
G_\beta(\tau) = \frac{1}{[2\sin(\tau/2)]^4}
       \left[1 + w\int_0^\infty e^{-wL} A(L) \, dL\right], \qquad
     \Re w = \ln(r_0/|a|) > 0 .
 \label{eq:thermal-ab}
\end{equation}
The advantage of Eq.~\eqref{eq:thermal-ab} is that the convergence of
the integral can be read off from its exponential. For $\Re w \geq w_0 > 0$,
its magnitude is bounded by $|w|\sup_L|A(L)|\int_0^\infty e^{-w_0 L}dL$.
Differentiating $e^{-wL}$ brings down powers of $L$, and
\begin{equation}
 \int_0^\infty dL\,L^k e^{-w_0 L} = \frac{k!}{w_0^{k + 1}} .
\end{equation}
We can
therefore differentiate under the integral on any compact subset of
$\Re w > 0$. In particular, on interchanging the insertions, we have
\begin{equation}
 a \to e^{i\pi}a, \qquad w \to w - i\pi, \qquad
 \Re w = \ln(r_0/|a|) > 0 .
\end{equation}
The integral thus gives an analytic
continuation for each ordering at every $0 < |a| < R_\beta$, with the
branch fixed by its path around $a = 0$.

\begin{figure}[tb]
\centering
\includegraphics{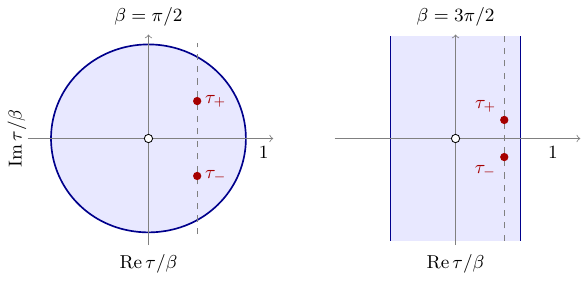}
\caption{The shaded regions in the complex $\tau/\beta$ plane show where
the thermal OPE implies that the continued retarded correlator is regular
at finite $N$, assuming the convergence discussed in the text. At
$\beta = \pi/2$ ({\bf left}), the region is bounded. At $\beta = 3\pi/2$ ({\bf right}),
it is the strip $|\Re\tau| < \pi$, which extends to all imaginary times.
In each panel, the open circle at $\tau = 0$ marks coincident insertions
and is excluded. The red dots mark the two classical bouncing times
$\tau_\pm$. Both lie inside the shaded region on the dashed line
$\Re\tau = \beta/2$. In the limit of the Rindler temperature, as $\beta \to 2\pi$, the two bouncing times meet at
$\tau = \pi$, on the right boundary of the strip.}\label{fig:finite-domain}
\end{figure}

What remains is for us to locate $\tau_+$ and $\tau_-$ inside this domain. From
\eqref{eq:mass} and \eqref{eq:bounce-time},
$\tau_\pm = \beta(1 \pm i v)/2$, where $v = \sqrt{1 - r_h^{-2}} < 1$.
For $0 < \beta < \pi$, one therefore has $|\tau_\pm| < \beta/\sqrt{2}$. The nonzero Taylor
coefficients of the tangent function are all
positive, giving
\begin{equation}
 \left|\tan\frac{\tau_\pm}{4}\right|
 \leq \tan\frac{|\tau_\pm|}{4}
 < \tan\frac{\beta}{4} = R_\beta .
\end{equation}
For $\pi \leq \beta < 2\pi$, the connected component of
$|\tan(\tau/4)| < 1$ reached from small positive Euclidean $\tau$ is the strip
$| \Re\tau| < \pi$, with the coincidence point removed.
Indeed, since
\begin{equation}
 \left|\tan\frac{\tau}{4}\right|^2
 = \frac{\cosh(\Im\tau/2) - \cos(\Re\tau/2)}
        {\cosh(\Im\tau/2) + \cos(\Re\tau/2)},
\end{equation}
the squared modulus of the tangent is less than one precisely
when $\cos(\Re\tau/2) > 0$. This also explains the change of shape
in Figure~\ref{fig:finite-domain}. For $R_\beta < 1$, the region
containing small positive $\tau$ is bounded in imaginary time because
$|\tan(\tau/4)|$ tends to one as $|\Im\tau|$ grows. At $R_\beta = 1$,
the condition depends only on $\Re\tau$. In particular, along the
two-sided line one finds
\begin{equation}
 \left |\tan\!\left( \frac{\beta/2 + it}{4}\right)\right|^2
  = \frac{\cosh(t/2) - \cos(\beta/4)}{\cosh(t/2) + \cos(\beta/4)} < 1,
 \qquad {\rm with}~ t ~ \hbox{real and finite}.
 \label{eq:thermal-line}
\end{equation}
Since $ \Re\tau_\pm = \beta/2$, both bouncing times lie on this line.
Thus, for every fixed $0 < \beta < 2\pi$, each bouncing time lies strictly
inside the domain where both scalar orderings are analytic. Under the
OPE assumption above, their difference in Eq.~\eqref{eq:continue} gives
a regular $G^R_\beta(i\tau)$ at both $\tau_+$ and $\tau_-$, at finite $N$
and for any 't Hooft coupling $\lambda$. Importantly, for what is to be discussed below, the
coefficients used here include {\em all} instanton
contributions.
At high temperature,
the domain reduces to $|\tau/\beta| < 1$, with
$\tau_\pm/\beta \to (1 \pm i)/2$, recovering the flat black brane result of
Ref.~\cite{Komargodski:2026oob}. Figure~\ref{fig:finite-domain} illustrates the domain at two temperatures.

\paragraph{The planar correlator at one loop.}
At each finite $N$, the preceding argument uses boundedness of the
partial sums $A(L)$. The bound can itself grow with $N$, so taking
$N \to \infty$ requires a separate argument. At the same fixed $\beta$, one can check the term linear in
$\lambda$ directly at $N = \infty$. Write the sum in Eq.~\eqref{eq:thermal-ope}
over individual operators $j$ of dimension $D_j$. In the first ordering
of Eq.~\eqref{eq:continue}, $a$ reaches $-a$ through the upper half plane,
so $a^{D_j}$ acquires a factor $e^{i\pi D_j}$. The second ordering gives
the Euclidean value, and the prefactor is even in $\tau$. Hence,
\begin{equation}
 G^R_\beta(i\tau) = \frac{i}{[2\sin(\tau/2)]^4}
      \sum_j b_j(\beta)\big(e^{i\pi D_j} - 1\big)a^{D_j}.
\end{equation}
Since the thermal state preserves the $SU(4)$ R-symmetry, only singlet
operators can have a nonzero thermal one-point function. Moreover,
exchanging the two identical scalars reverses their separation vector,
so the tensor structure multiplying a spin-$\ell$ primary in the OPE
acquires a factor of $(-1)^\ell$. The product is invariant under this
exchange, so only even spins contribute. In the free theory, the
dimensions $d_j$ of these operators are also even.\footnote{On the
elementary free fields and their derivatives, the phase $e^{i\pi d}$
equals the action of $i\mathbf 1$ in the centre of $SU(4)$ together
with $-\mathbf 1$ in the left-handed Lorentz spin group. The first
acts trivially on an $SU(4)$ singlet, while the second gives a factor
of $-1$ for each vector index. Thus, for a symmetric traceless tensor
of rank $\ell$, $e^{i\pi d_j} = (-1)^\ell = 1$ when $\ell$ is even.}
Therefore, the factor $e^{i\pi d_j} - 1$ vanishes term by term in the
free theory. Write
$D_j = d_j + \lambda\gamma_j + O(\lambda^2)$ in a basis that diagonalises the
one-loop dilatation operator. The first nonzero term then comes from
\begin{equation}
 i\big(e^{i\pi D_j} - 1\big) = -\pi\lambda\gamma_j + O(\lambda^2).
\end{equation}
Since this factor already supplies one power of $\lambda$, only the free
values of $b_j(\beta)$ and $a^{D_j}$ enter at this order, giving
\begin{equation}
 G^R_\beta(i\tau) = -\frac{\pi\lambda}{[2\sin(\tau/2)]^4}
      \sum_j b_j^{(0)}(\beta) \, \gamma_j \, a^{d_j} + o(\lambda).
 \label{eq:fixed-one-loop}
\end{equation}

To test whether Eq.~\eqref{eq:fixed-one-loop} converges, choose $r$
so that $\max(|a(\tau_+)|,|a(\tau_-)|) < r < R_\beta$. Each term of
dimension $d$ then carries a factor $(a/r)^d$ relative to its value
at $r$. Its magnitude decreases exponentially with $d$. What we
must check is how rapidly the coefficients multiplying this factor
can grow.

Here, each external operator contains only two elementary scalars.
In the free theory, their product therefore contains at most four
fields, however many derivatives act on them. As I show in Appendix~\ref{app:planar-one-loop},
the sum of $|b_j^{(0)}(\beta)|\, r^d$ at fixed dimension $d$ then grows
at most as a power of $d$. The one-loop anomalous dimensions
$|\gamma_j|$ grow at most logarithmically \cite{Beisert:2003tq}.
Thus, for some constants $C'_r$ and $p$, the contribution of all
operators of dimension $d_0$ and above is bounded by
\begin{equation}
 \sum_{j:\, d_j \geq d_0} \big|b_j^{(0)}(\beta) \, \gamma_j \, a^{d_j} \big|
 \leq C'_r \sum_{d \geq d_0}(1 + d)^p \,[1 + \ln(1 + d)]
                        \left(\frac{|a|}{r}\right)^d .
 \label{eq:one-loop-bound}
\end{equation}
The factor $(|a|/r)^d$ suppresses both the power of $d$ and the
logarithm in this bound. Since $|a(\tau_\pm)| < r$ strictly, the same
estimate holds with $|a|/r \leq \kappa < 1$ throughout a small neighbourhood
of either bouncing time. The series converges uniformly there and the prefactor in
Eq.~\eqref{eq:fixed-one-loop} is finite, so the planar one-loop
correction is analytic at both times.

As $\beta \to 2\pi$, both times approach $\tau = \pi$, where $a = 1 = R_{2\pi}$,
so there is no longer an $r$ strictly between $|a|$ and $R_{2\pi}$.
The convergence argument gives no bound at this limiting point. At the Rindler temperature,
Eq.~\eqref{eq:intro-vac} gives $G_{2\pi}(\pi) = 1/16$ in either ordering,
so $G^R_{2\pi}(i\pi) = 0$. What remains to be determined at finite $N$ is
the leading change away from this value, of order $(\beta - 2\pi)^2$.

\subsection{A closed-string loop}

Recall that at tree level, we could set $\tau = \pi$ in the energy
integral because of the rapid decrease of the scattering amplitude
at high energies and at a fixed angle of $\pi/2$. To see what
happens when we include the first closed-string loop, I take both
$\lambda$ and $N$ large, keeping $g_s = \lambda/(4\pi N) \ll 1$
and, as before, $z = (\pi - \tau)/\ell_s$ fixed. Denoting the
first correction to $F(z)$ by $g_s^2 F_{\rm loop}(z)$, we have
\begin{equation}
 G^R_\beta\big(i(\pi - \ell_s z)\big)
 \simeq \frac{(\beta - 2\pi)^2}{16\ell_s^5}
 \left[ F(z) + g_s^2 F_{\rm loop}(z) + O(g_s^4) \right].
 \label{eq:loop-response}
\end{equation}
To compute $F_{\rm loop}(z)$, we again need the amplitude for the
four scalars to scatter at a right angle, allowing now for a closed
string to split into two strings which subsequently rejoin. The
worldsheet is then a torus and, fixing one insertion at the origin,
we integrate over the positions of the other three insertions
and over the shape of the torus \cite{Baccianti:2025whd}. At a right angle, this
integral, which I denote by $\mathcal J_-(S)$, depends only on
$S = \alpha' s/4 = \ell_s^2 E^2$ (the minus sign refers to the
$s - i0$ prescription required by the retarded ordering). In units
of the tree-level supergravity amplitude, we then have
\begin{equation}
 \frac{\mathcal A_{\rm one\mbox{-}loop}}{\mathcal A_{\rm sugra}}
 = \frac{\pi}{2} g_s^2 S^3 \mathcal J_-(S).
 \label{eq:torus-amplitude-ratio}
\end{equation}
Here, the factor of $S^3$ arises from dividing by the factor of
$1/(stu)$ in the supergravity amplitude (with $t = u = -s/2$),
while the overall normalisation can be fixed by matching the
coefficient of the $R^4$ interaction at low energies.%
\footnote{At zero energy, the exponential in Eq.~(1.1) of
Ref.~\cite{Baccianti:2025whd} is one. Writing the torus modulus as
$u + iv$, each of the three position integrals gives $v$, leaving
$\mathcal J_-(0) = \int_{-1/2}^{1/2} du \int_{\sqrt{1 - u^2}}^\infty
dv/v^2 = \pi/3$. The $R^4$ term
in the tree-level amplitude ratio is $\zeta(3) S^3/2$. At one loop
the corresponding term is $g_s^2 \pi^2 S^3/6$
\cite{Green:1997tv,Green:1998by,Chester:2019jas}, which fixes the
coefficient in Eq.~\eqref{eq:torus-amplitude-ratio} to $\pi/2$.}
Substituting this ratio into Eq.~\eqref{eq:energy-response} and
again writing $y = \ell_s E$, so that $S = y^2$, I find
\begin{equation}
 F_{\rm loop}(z)
 = \frac{\pi}{48} \int_0^{e^{-i\pi/8}\infty}
   dy \, y^{10} e^{-zy} \mathcal J_-(y^2).
 \label{eq:loop-profile}
\end{equation}

At the bouncing time ($z = 0$), the integrand vanishes as $y^{10}$
at the lower limit, since $\mathcal J_-(y^2) \to \pi/3$. To see
what happens at large energies, recall that for a real scattering
angle, $\mathcal J_-(S)$ is the complex conjugate of the torus
integral evaluated at $S^*$ with the $s + i0$ prescription. Hence,
at a right angle, the bound derived in the upper half-plane in
Eq.~(4.15) of Ref.~\cite{Baccianti:2026lpc} gives
\begin{equation}
 |\mathcal J_-(S)| \leq C_\epsilon \exp[-(\ln 2)\Re S],
 \qquad \Re S \geq 0, \qquad \Im S \leq -\epsilon < 0 .
\end{equation}
Along our contour
($y = r e^{-i\pi/8}$, so that $\Re S = r^2/\sqrt{2}$), we thus
have, for sufficiently large $r$,
\begin{equation}
 \left| y^{10} \mathcal J_-(y^2) \right|
 \leq C r^{10} \exp\!\left[-\frac{\ln 2}{\sqrt{2}} r^2\right].
 \label{eq:torus-bound}
\end{equation}
As at tree level, the energy integral thus converges even at
$\tau = \pi$. In fact, since the Gaussian in the above bound
suppresses the growth of $e^{-zy}$ for any complex $z$ (as well
as any power of $y$ brought down by differentiating with respect
to $z$), $F_{\rm loop}(z)$ is again entire.

Farther from the bouncing time, at $\ell_s \ll \pi - \tau \ll 1$
(i.e., $z \gg 1$), the dominant contribution to the integral comes
from $y$ of order $1/z$. Replacing $\mathcal J_-(y^2)$ by
$\mathcal J_-(0) = \pi/3$, we then recover the one-loop contribution
of the $R^4$ interaction,
\begin{equation}
 F_{\rm loop}(z)
 \sim \frac{\pi^2}{144} \int_0^\infty dy \, y^{10} e^{-zy}
 = \frac{25200 \pi^2}{z^{11}}, \qquad z \gg 1 .
 \label{eq:loop-large-z}
\end{equation}
As at tree level, the apparent divergence at $\tau = \pi$ arises
from extrapolating the low-energy expansion to separations
$\pi - \tau$ of order $\ell_s$ or smaller, where we have to use
the full energy dependence of the amplitude in
Eq.~\eqref{eq:loop-profile}.

\subsection{Instantons at finite \texorpdfstring{$N$}{N}}\label{sec:instanton}

There is also a finite-$N$ contribution which cannot be obtained at any
order in the closed-string loop expansion. By Eq.~\eqref{eq:theta-action},
a gauge-theory instanton of unit charge and its anti-instanton carry
weights $e^{-8\pi^2/g_{\rm YM}^2 \pm i\theta_{\rm YM}}
=e^{-2\pi/g_s \pm i\theta_{\rm YM}}$. Their sum is proportional to
$\cos\theta_{\rm YM}$ and vanishes in the planar limit at fixed
$\lambda$. I denote their leading semiclassical contribution to the
vacuum four-point function by $\mathcal H_{\rm instanton}$, and the
corresponding contribution to the thermal correlator by
$G^{R, \mathrm{instanton}}_\beta$.

The gauge theory gives a particularly direct calculation, since the
four-scalar function is known in a single instanton background at
finite $N$ \cite{Alday:2016bkq}. To put the
published expression in the conventions of Section~\ref{sec:weak}, one
can compare the one-loop box in the two conventions. At $V = 1$, the ratio of the result in Ref.~\cite{Alday:2016bkq}
to that in Eq.~\eqref{eq:box} is
\begin{equation}
 \frac{-2[\lambda/(4\pi^2)]\,U B(U)}
      {-2[\lambda/(16\pi^2)]\,B(U)/U} = 4U^2 .
\end{equation}
After division by this factor, the contribution of the two charges
in our conventions is therefore
\begin{equation}
 \mathcal H_{\rm instanton}(U, 1)
  = \frac{Q_N}{2} \, e^{-8\pi^2/g_{\rm YM}^2} \cos\theta_{\rm YM} \, L_U^3 B(U),
 \qquad Q_N = \frac{120 \, \Gamma(N - \tfrac12)}
            {\sqrt{\pi}(N^2 - 1)\Gamma(N - 1)} .
\end{equation}
Thus, the entire $U$ dependence is the same as for the $R^4$
interaction in Eq.~\eqref{eq:localvertex}. Since the thermal integral is
linear in $\mathcal H$, its value can be read from Eq.~\eqref{eq:closed-contact}
by making the replacement
\begin{equation}
 \frac{\zeta(3)}{\lambda^{3/2}}
 \to \frac{Q_N}{240}\,e^{-8\pi^2/g_{\rm YM}^2}\cos\theta_{\rm YM}.
\end{equation}
In particular,
restoring the temperature factor, the leading semiclassical term at
fixed $N$ near the bouncing time is
\begin{equation}
 G^{R, \mathrm{instanton}}_\beta(i\tau)
 \sim \frac{(\beta - 2\pi)^2}{16} \,
       \frac{315 \, Q_N}{\delta^{11}} \,
       e^{-8\pi^2/g_{\rm YM}^2} \cos\theta_{\rm YM}.
 \label{eq:finite-instanton}
\end{equation}

The bulk calculation also gives a way to test how close to $\tau = \pi$
the leading instanton term can be trusted. I first compare its prediction
at large $N$ with Eq.~\eqref{eq:finite-instanton}. In type IIB string theory, the instanton is a source localised
in Euclidean spacetime, called a D-instanton. At leading order, each
of the four external fields couples to it through its own disk
worldsheet, with the boundaries of all four disks on the same
D-instanton. For either charge, the amplitude relative to Einstein
gravity is \cite{Agmon:2022vdj}
\begin{equation}
 \frac{\mathcal A_{\rm D\text{-}instanton}^{(\pm)}}{\mathcal A_{\rm sugra}}
 = g_s^{3/2} e^{-2\pi/g_s \pm i\theta_{\rm YM}} \,
       \frac{\pi}{16} \, \alpha'^3 stu
 = \pi g_s^{3/2} e^{-2\pi/g_s \pm i\theta_{\rm YM}} \, y^6 .
\end{equation}
The second equality follows from $t = u = -s/2$ and $\alpha' s = 4y^2$.
At this order in the expansion about the instanton, the result holds
at all energies \cite{Agmon:2022vdj,Maldacena:2015iua}. Thus, adding the two charges in Eq.~\eqref{eq:profile} amounts
to making the replacement
\begin{equation}
 \mathcal V(y^2) \to 2\pi g_s^{3/2}e^{-2\pi/g_s}\cos\theta_{\rm YM}\,y^6 .
\end{equation}
For $z > 0$, the energy integral is proportional to
\begin{equation}
 \int_0^\infty dy\,y^{10}e^{-zy} = \frac{10!}{z^{11}}, \qquad z > 0.
\end{equation}
With $\delta = \ell_s z$ and $g_s = \lambda/(4\pi N)$, the result is
\begin{equation}
 G^{R, \mathrm{instanton}}_\beta(i\tau)
 \simeq \frac{(\beta - 2\pi)^2}{16} \,
 \frac{302400\pi \, e^{-8\pi^2N/\lambda} \cos\theta_{\rm YM}}
      {(4\pi N)^{3/2} \, \delta^{11}} .
 \label{eq:instant-response}
\end{equation}
Indeed, $Q_N \sim 120/(\sqrt{\pi} N^{3/2})$ at large $N$, so this is
precisely the large-$N$ coefficient in Eq.~\eqref{eq:finite-instanton}.

To determine when the approximation breaks down, one can also insert
the first fluctuation about the D-instanton in the same energy integral.
Denoting the corresponding change in the leading amplitude by
$\delta\mathcal A_{\rm inst}$, setting $t = u = -s/2$, and using results from  Ref.~\cite{Agmon:2022vdj}, I find
\begin{equation}
 \frac{\delta\mathcal A_{\rm inst}}{\mathcal A_{\rm inst}}
 = g_s\left[\frac{3}{16\pi}
     +\frac{2S}{\pi} \big(\psi(1 + S/2) - \psi(1 - S)\big)\right],
 \qquad \psi(x) = \frac{d}{dx} \ln\Gamma(x).
\end{equation}
In the integral for the leading instanton result, $y$ is of order $1/z$.
Close to the bouncing time, $0 < z \ll 1$, the relevant $|S| = |y|^2$ is
therefore large. On the chosen ray, $\arg S = -\pi/4$ and $\arg(-S) = 3\pi/4$,
so that
\begin{equation}
 \psi(1 + S/2) - \psi(1 - S)
 = \ln(S/2) - \ln(-S) + O(S^{-1})
 = -\ln 2 - i\pi + O(S^{-1}).
\end{equation}
The extra power of $S = y^2$ therefore changes the energy integral
by a factor of
\begin{equation}
 \frac{\displaystyle\int_0^\infty dy\,y^{12}e^{-zy}}
      {\displaystyle\int_0^\infty dy\,y^{10}e^{-zy}}
 = \frac{12!}{10!}\frac{1}{z^2} = \frac{132}{z^2}.
\end{equation}
Thus, for
the ratio of the first correction to the leading instanton result
in Eq.~\eqref{eq:instant-response}, I find
\begin{equation}
 \frac{\delta G^{R, \mathrm{instanton}}_\beta(i\tau)}
      {G^{R, \mathrm{instanton}}_\beta(i\tau)}
 = -\frac{264}{\pi}(\ln2 + i\pi)\frac{g_s}{z^2} + O(g_s),
 \qquad 0 < z \ll 1 .
 \label{eq:instant-ratio}
\end{equation}
Here, I have assumed that $\cos\theta_{\rm YM}\ne 0$, so that the
common instanton weight cancels in the ratio. For $\sqrt{g_s} \ll z \ll 1$, the first
fluctuation is small compared with the leading instanton term. The two become comparable
already at $z \sim \sqrt{g_s}$, or $\pi - \tau \sim \ell_s\sqrt{g_s}$.
The isolated instanton pole therefore does not determine the behaviour of
the full finite-$N$ coefficient of $(\beta - 2\pi)^2$ at the bouncing time.

\section{Discussion}

In this paper, I have studied how the bouncing singularity is resolved in a concrete and explicitly calculable example of a thermal two-point function of 4$d$ $\mathcal N = 4$ SYM in hyperbolic space. In particular, I  considered the leading change in the planar ($N \to \infty$) retarded correlator of a scalar operator as the state is heated above the Rindler temperature. At time separations $\ell_s = \lambda^{-1/4} \ll \pi - \tau \ll 1$, the string amplitude can be expanded in the string length (at strong coupling), and the first two terms reproduce the poles obtained from the bulk IIB supergravity scalar wave equation, including their coefficients. Closer to the bouncing time, when $\pi - \tau$ is of order $\ell_s$, the correlator probes scattering at energies of order the string scale. At the angle selected by the four boundary insertions, the tree-level amplitude falls sufficiently rapidly with energy that the integral for the correlator converges even at $\tau = \pi$, thereby resolving the singularity. On the other hand, at weak coupling, the first bouncing singularity appears as a logarithm at two loops. Whether the weak-coupling expansion also sums to a finite answer remains an open problem for the future.

What does this tell us about the black-hole interior? For a black hole of positive mass, the classical curvature invariant in Eq.~\eqref{eq:kretsch} diverges at $r = 0$. Already at order $\alpha'^3$, the scalar couples directly to the background curvature and flux, and following a geodesic in the corrected metric misses the leading correction to the correlator. Thus, while one can see how string scattering resolves the bouncing singularity in the boundary observable, the fate of an observer falling towards $r = 0$ remains an open question in this setup. A related example of stringy resolution was found in the near-horizon geometry of near-extremal NS5 branes \cite{Buric:2026sit}. There, the bouncing singularity in the reflection amplitude persists at every finite order in the inverse coset level, while the exact worldsheet calculation gives an amplitude that is entire in complex time. Other mechanisms can also give a smooth correlator, among them a regular bulk metric \cite{Chen:2026efa}, probe backreaction \cite{Batra:2026gbq} and tidal excitation outside the horizon \cite{Dodelson:2020lal}. A recent example is the calculation of Ref.~\cite{Almheiri:2026krv} in JT gravity at finite $G_N$. For the thermal two-point function on the disk, they find that matter backreaction smooths the bouncing singularity, up to a divergence inherited from coincident insertions. It would be interesting to compare what can be learnt about the interior from these correlators with what can be inferred from highly damped quasinormal modes and thermal spectral functions \cite{Hartnoll:2026vhu,Ceplak:2026ard,Coviello:2026tol,Chakravarty:2026fdm,Oh:2026qcm}.

There are two questions that I would particularly like to understand in the planar theory. The first is whether the correlator remains regular at the bouncing time for a given finite value of $\lambda$. The string calculation presented here determines the leading behaviour at large $\lambda$ with $(\pi - \tau) / \ell_s$ held fixed. To answer the question at fixed $\lambda$, one would need to control the corrections due to the curvature of AdS in the scattering amplitude at arbitrarily high energies. The second question is what happens at each of the two bouncing times when the mass of the black hole is held fixed. By Eq.~\eqref{eq:bounce-time}, the two times are separated by an amount of order $\sqrt{2\pi - \beta}$, which becomes comparable to the string length $\ell_s = \lambda^{-1/4}$ when $(2\pi - \beta)\sqrt{\lambda} \sim 1$. To distinguish the two times in the correlator, one must therefore go beyond the expansion to order $(\beta - 2\pi)^2$. It would be very interesting, if undoubtedly extremely difficult,  to do the full string calculation at fixed positive mass, both for the hyperbolic black hole studied here and for the planar black brane.

Finally, what can be said at finite $N$? For a black hole of fixed positive mass, assuming convergence of the thermal OPE as discussed in Section~\ref{sec:finite-rank}, both bouncing times lie inside its domain of convergence and the continued retarded correlator is regular at both times for any $\lambda$. As the mass is taken to zero (and the temperature approaches the special Rindler value), however, the two bouncing times meet at $\tau = \pi$, precisely on the boundary of this domain. The OPE argument then leaves open whether the coefficient of $(\beta - 2\pi)^2$ is regular there. At strong coupling, the first closed-string loop gives a finite contribution to this coefficient, whereas the leading semiclassical instanton contribution gives a pole. How seriously should one take this pole? For $g_s \ll 1$, the first correction to the one-instanton amplitude gives a contribution to the correlator comparable to the leading instanton term already at $\pi - \tau \sim \ell_s \sqrt{g_s}$. The expansion about the instanton therefore breaks down before the bouncing time is reached. Whether the pole survives in the full finite-$N$ coefficient of $(\beta - 2\pi)^2$ therefore remains another  open question that should be addressed in the future.


\section*{Acknowledgements}

My work is supported by the STFC Ernest Rutherford Fellowship ST/T00388X/1, and also by the research programme  P1-0402 and the project J7-60121 of the Slovenian Research and Innovation Agency (ARIS). 

The main ideas in this paper, as well as the results, are of human origin. However, the human acknowledges the help of ChatGPT and Claude in executing some of the calculations, checking of derivations and calculations, and help with editing and writing of parts of the text. In particular, AI assistance was  instrumental in  explaining and interpreting the existing literature  on perturbative (weakly-coupled) $\CN = 4$ SYM used in Section~\ref{sec:weak} 
and Appendices~\ref{app:angular-weight} and \ref{app:weak-three}, and for discussing the physics of finite-$N$ instanton effects in Section~\ref{sec:instanton}. While these sections do not directly affect the main message of the paper (the stringy resolution of the singularity), they give a more complete account of the bouncing singularity as the state is heated above the Rindler temperature. 


\appendix

\section{Technical details of the correlator calculations}

\subsection{The angular integral of the two energy densities}\label{app:angular-weight}

In Section~\ref{sec:weak-rindler}, integrating by parts left us with the component
\begin{equation}
 \mathcal K_{rr, rr} \equiv
 \hat n_{1i}\hat n_{1j} \mathcal K^{ij, kl}\hat n_{2k}\hat n_{2l}
 \label{eq:angular-radial}
\end{equation}
of the tensor in Eq.~\eqref{eq:mixed-vac-coupling}. To see why only spatial derivatives occur
in that equation, recall that in Eq.~(4.19) of Ref.~\cite{Korchemsky:2015ssa} each stress
tensor contributes two derivatives. For $T_{00}$, a time derivative would contract two
symmetric spinor indices with the antisymmetric tensor $\epsilon_{\alpha\beta}$ and thus gives zero.

Here, I first compute its dependence on the angle between the two energy densities and then
fix the overall constant by bringing the two points close together.

\paragraph{The angular dependence.}
At each point, choose the third axis along the outward normal to the sphere and the second
axis perpendicular to the plane of the two normals. In these two frames, we need the $33, 33$
component of $\mathcal K$. It is convenient to extract it by first contracting each pair of
indices with an auxiliary vector.

Consider first a single symmetric traceless tensor $A^{ij}$. Contract it with two copies of the vector
\begin{equation}
 \mathbf e_\pm (w) = \frac{1}{\sqrt{6}} \big(1 - w^2,\, \pm i(1 + w^2),\, 2w\big).
\end{equation}
The result is a polynomial in $w$. Denoting the coefficient of $w^2$ by $[w^2]$, we have, for either sign,
\begin{equation}
 [w^2] \, e_{\pm i}(w)e_{\pm j}(w)A^{ij}
 = \frac{-A^{11} - A^{22} + 2A^{33}}{3} = A^{33}.
\end{equation}
Thus, taking the coefficient of $w^2$ does precisely what is needed at each point. Applying this observation twice gives
\begin{align}
 \mathcal K(w_1, w_2) &=
 e_{+i}(w_1)e_{+j}(w_1)\mathcal K^{ij, kl}e_{-k}(w_2)e_{-l}(w_2), \nonumber\\
 \mathcal K_{rr, rr} &= [w_1^2w_2^2] \, \mathcal K(w_1, w_2).
 \label{eq:angular-coefficient}
\end{align}

In Eq.~(4.19) of Ref.~\cite{Korchemsky:2015ssa}, the two factors inside the derivatives come
from the two scalar insertions at $x^0 = a$ and $x^0 = -a$. Denoting them by $L_+$ and $L_-$,
respectively, and taking out a factor of $1 + a^2$ from each, the expression for the tensor on
the sphere takes the form
\begin{equation}
 \frac{(1 + a^2)^4}{16} \, \mathcal K(w_1, w_2)
 = C \, \CH(Yx, 1) \, L_+^2 L_-^2 .
 \label{eq:ward-sphere-polynomial}
\end{equation}
Here, $C$ is independent of the positions. To compute $L_\pm$, it is convenient to choose a
separate frame at each of the two energy densities, with the third axis in each frame pointing
along the corresponding radius. In the first frame,
\begin{equation}
 \hat{\mathbf n}_1 = (0, 0, 1), \qquad
 \hat{\mathbf n}_2 = (\sin\theta, 0, \cos\theta).
\end{equation}
I represent a Euclidean separation by the matrix $x^0\mathbf 1 + i\mathbf x \cdot
\boldsymbol\sigma$, where $\boldsymbol\sigma$ are the Pauli matrices. The separation from
either scalar to the first energy density is $(\mp a, \hat{\mathbf n}_1)$, so its matrix is
diagonal in the first frame. The separation $(\pm a, -\hat{\mathbf n}_2)$ from the second
energy density to the same scalar enters with the conjugate matrix, diagonal in the second
frame. The matrix between the two rotates from one frame to the other. Thus, with $c =
\cos(\theta/2)$ and $s = \sin(\theta/2)$,
\begin{equation}
 L_\pm = -\frac{1}{1 + a^2} \, (w_1, 1)
 \begin{pmatrix}\mp a + i&0\\0&\mp a - i\end{pmatrix}
 \begin{pmatrix}c&-s\\s&c\end{pmatrix}
 \begin{pmatrix}\pm a + i&0\\0&\pm a - i\end{pmatrix}
 \binom{w_2}{1}.
\end{equation}
Since $a = \tan(\tau/4)$, we have $(1 \pm ia)^2/(1 + a^2) = e^{\pm i\tau/2}$, and hence,
\begin{equation}
 L_\pm = c(1 + w_1w_2) + s\big(e^{\pm i\tau/2}w_1 - e^{\mp i\tau/2}w_2\big).
\end{equation}
It is now sufficient to multiply these two polynomials and square the result. Using $s^2 = x$,
$c^2 = 1 - x$ and $\cos\tau = 1 - Y/2$, I find
\begin{align}
 P(Y, x) &\equiv [w_1^2 w_2^2] \, L_+^2 L_-^2 \nonumber\\
 &= 6(1 - x)^2 - 8(1 + 2\cos\tau)x(1 - x) + (4 + 2\cos 2\tau)x^2 \nonumber\\
 &= 6 + (8Y - 36)x + (Y - 6)^2x^2 .
 \label{eq:weak-angle}
\end{align}

\paragraph{The normalisation.}
To fix $C$, I compare the contributions of the Konishi operator
$K$ to the four-point functions in Eqs.~\eqref{eq:mixed-vac-coupling}
and \eqref{eq:weak-four-scalar} as we bring the first two insertions
together ($d = |\hat{\mathbf n}_1 - \hat{\mathbf n}_2| \to 0$).
Indeed, the same scalar singlet appears in the OPE of the two
energy densities and in that of the two scalars. Writing
$X_I = g_{\rm YM}\sum_b\phi_I^b T^b$ in Eq.~\eqref{eq:ym-action},
we can express $K$ and $\CO$ in terms of the canonically normalised
fields $\phi_I^b$ (with free propagator $1/(4\pi^2 d^2)$) as
\begin{equation}
 K = \sum_{I, b}(\phi_I^b)^2, \qquad
 \CO = \frac{2\pi^2}{\sqrt{N^2 - 1}}\sum_b\big[(\phi_1^b)^2 - (\phi_2^b)^2\big] .
\end{equation}
At zero coupling, the terms proportional to $K$ in the two products are
\begin{equation}
 \CO_1\CO_2 \supset \frac{4\pi^2}{3(N^2 - 1)d^2} \, K, \qquad
 T_1T_2 \supset \frac{2}{3\pi^2 d^6} \, K .
 \label{eq:angular-free-ope}
\end{equation}
In the first product, there are four ways of contracting a pair of
fields, with the singlet part of the remaining sum of squares
giving $2K/6$ (since only two of the six scalars appear in $\CO$).
In the second, to leave one undifferentiated field at each point,
we need to retain the term $\sum_{I, b}\phi_I^b\nabla^2\phi_I^b/3$
in each of the two improved energy densities. Contracting the two
differentiated fields then gives $\nabla^4[1/(4\pi^2d^2)]/9
= 2/(3\pi^2d^6)$, where the Laplacian acts in the three spatial
directions.

To see why it suffices to compute these two coefficients in the
free theory, recall that the leading logarithm at one loop comes
from expanding $U^{(\Delta_K - 2)/2}$ to first order in the
anomalous dimension of the Konishi operator. Hence, in taking
the ratio of the leading logarithms, both the factor of
$(\Delta_K - 2)\ln U/2$ and the three-point function
$\langle K\CO_3\CO_4\rangle$ cancel, leaving us with the ratio of
the two OPE coefficients in Eq.~\eqref{eq:angular-free-ope},
\begin{equation}
 \frac{\big[\langle T_1T_2\CO_3\CO_4\rangle\big]_{\ln U}}
      {\big[\langle\CO_1\CO_2\CO_3\CO_4\rangle\big]_{\ln U}}
 \simeq \frac{N^2 - 1}{2\pi^4 d^4}, \qquad d \to 0 .
 \label{eq:angular-log-ratio}
\end{equation}

To compute the same ratio from Eq.~\eqref{eq:ward-sphere-polynomial},
consider first the coefficients of $\CH$ before acting with the
four derivatives in Eq.~\eqref{eq:mixed-vac-coupling}. Since $P(Y, 0) = 6$ and, at $x = 0$, we
have $U = 0$ and $V = 1$, the ratio
of the coefficient in $\mathcal K_{rr, rr}$ to that in the four-scalar
correlator is
\begin{equation}
 \frac{16\,(6C)/(1 + a^2)^4}{4/[(N^2 - 1)(1 + a^2)^4]}
 = 24C(N^2 - 1).
\end{equation}

As $d \to 0$, the two frames coincide, so that
$L_+^2L_-^2 \to (1 + w_1w_2)^4 =
9(\mathbf e_+(w_1) \cdot \mathbf e_-(w_2))^2$. Hence, to leading
order in $d$, $\mathcal K^{ij, kl}$ is proportional to the
identity on symmetric traceless tensors,
\begin{equation}
 \Pi^{ij, kl} = \tfrac12(\delta^{ik}\delta^{jl} + \delta^{il}\delta^{jk})
                    -\tfrac13\delta^{ij}\delta^{kl}.
\end{equation}
Now, since $U = 4a^2 d^2/(1 + a^2)^2$, the term $\ln U/U$ in
$\CH$ gives a contribution proportional to $d^{-2}\ln U$ in
$\mathcal K$. To obtain the leading logarithm, all four derivatives
must act on $d^{-2}$ (differentiating $\ln U$ even once removes
the logarithm), giving us, relative to the contraction with the
common normal $\hat{\mathbf n}$, an additional factor of
\begin{equation}
 \frac{\Pi^{ij, kl}\partial_{1i}\partial_{1j}\partial_{2k}\partial_{2l} \, d^{-2}}
      {\Pi^{ij, kl}\hat n_i\hat n_j\hat n_k\hat n_l \, d^{-2}}
 = \frac{(2/3)\nabla^4 d^{-2}}{(2/3)d^{-2}} = \frac{24}{d^4}.
\end{equation}
Combining the two factors and comparing with Eq.~\eqref{eq:angular-log-ratio}, we obtain
\begin{equation}
 24C(N^2 - 1) \, \frac{24}{d^4} = \frac{N^2 - 1}{2\pi^4 d^4},
 \qquad C = \frac{1}{1152\pi^4} ,
\end{equation}
which fixes the normalisation in Eq.~\eqref{eq:ward-sphere-contraction}.

\subsection{The leading logarithm at three loops}\label{app:weak-three}
At two loops, the term in the angular integral for $G^R_\beta$ that gives
the bouncing singularity is $ \Re\Delta\mathcal H_\lambda
\sim - 6\pi^4g^4/(4 - U)$. Here, I derive the factor that multiplies this
term at three loops. It is sufficient to keep the highest power of $\ln(4 - U)$,
since the integral for the correlator is already given in
Eq.~\eqref{eq:continued-projection}.

In the notation of Ref.~\cite{Drummond:2013nda}, $U = h\bar h$ and
$V = (1 - h)(1 - \bar h)$. Thus, at $V = 1$,
\begin{equation}
 h + \bar h = U, \qquad (h - \bar h)^2 = U(U - 4).
\end{equation}
As $U \to 4$, both $h$ and $\bar h$ approach two. To obtain a term
proportional to $\ln^2(4 - U)/(4 - U)$, we therefore need two things from
the four-point function, a denominator $(h - \bar h)^2$ and a numerator
with two logarithms of $h - \bar h$. In the three-loop correlator of
Ref.~\cite{Drummond:2013nda}, only the three terms containing the function
called $H^{(a)}$ have both properties. They have the common denominator
$(h - \bar h)^2$. Their numerators are
\begin{equation}
 H^{(a)}(h, \bar h), \qquad H^{(a)}(1 - h, 1 - \bar h), \qquad
 H^{(a)}(1/h, 1/\bar h).
\end{equation}
For the coefficient of the two logarithms one can use the differential
equations for the three-loop integrals in Ref.~\cite{Drummond:2013nda}. Consider first
$H^{(a)}(1 - h, 1 - \bar h)$. The differentials that occur there are
\begin{equation}
 d\ln\frac{h}{\bar h}, \qquad
 d\ln\frac{1 - h}{1 - \bar h}, \qquad d\ln(h - \bar h).
\end{equation}
Only the last is singular at $h = \bar h = 2$, so a term with two logarithms
can only come from integrating it twice. In the expression for
$H^{(a)}$, the only function where this occurs is called $F_6$.
Keeping the term proportional to $d\ln(h - \bar h)$ in each of the two
differential equations gives
\begin{align}
 dF_6 &= 32F_5 \, d\ln(h - \bar h) + \cdots, \\
 dF_5 &= \tfrac14\big[(h - \bar h)B\big]^2 \, d\ln(h - \bar h) + \cdots .
\end{align}
Here, $B$ is the scalar box of Eq.~\eqref{eq:box}. To evaluate it
in the first ordering we continue $U$ once counterclockwise around
zero, just as for the four-point function.\footnote{In the notation of
Ref.~\cite{Drummond:2013nda}, the coefficient in the second line is
$\mathcal L_{0011} + \mathcal L_{1100} - \mathcal L_{0110} - \mathcal L_{1001}
=\tfrac14(\mathcal L_{01} - \mathcal L_{10})^2$.
The equality follows by multiplying the nested integrals and summing
over the possible orders of their integration variables. The difference
$\mathcal L_{01} - \mathcal L_{10}$ is the box numerator,
$2[\operatorname{Li}_2(h)-\operatorname{Li}_2(\bar h)]
+\ln U[\ln(1 - h) - \ln(1 - \bar h)]$.}
By Eq.~\eqref{eq:changedbox}, $[(h - \bar h)B]^2$ tends to $16\pi^4$
on the continued sheet, whereas on the Euclidean sheet, $B(4)$ is finite.

The first integration gives a single logarithm in $F_5$. Inserting it
in $dF_6$ and integrating once more gives a factor $\tfrac12\ln^2(h - \bar h)$.
Since $\ln(h - \bar h) = \tfrac12\ln(4 - U) + O(1)$, the factor multiplying $[(h - \bar h)B]^2$ is
\begin{equation}
 32 \cdot \frac14 \cdot \frac12\ln^2(h - \bar h)
 = \ln^2(4 - U) + O(\ln(4 - U)).
\end{equation}
Hence, the resulting term in the numerator is
\begin{equation}
 H^{(a)}(1 - h, 1- \bar h)
 = \big[(h - \bar h)B\big]^2 \, \ln^2(4 - U) + O(\ln(4 - U)).
\end{equation}
The two other permutations give the same coefficient, since a permutation
changes the box numerator at most by a sign.

It remains to include the coefficients of the three terms in the
four-point function. In Ref.~\cite{Drummond:2013nda}, they
are $1 + V$, $1 + U$ and $U + V$, which tend to $2$, $5$ and $5$. In the same
normalisation the squared box at two loops has coefficient $3$, and the
relative coupling of the three-loop term is $-g^2$. Thus,
\begin{equation}
 \frac{ \Re[\Delta\mathcal H_\lambda(U, 1)]_{O(\lambda^3)}}
      { \Re[\Delta\mathcal H_\lambda(U, 1)]_{O(\lambda^2)}}
 \sim -g^2 \, \frac{2 + 5 + 5}{3} \, \ln^2(4 - U)
 = -4g^2\ln^2(4 - U).
\end{equation}
Multiplying by the two-loop result quoted above gives
$24\pi^4g^6\ln^2(4 - U)/(4 - U)$. Its integral in
Section~\ref{sec:weak-logs} gives the term proportional to
$\ln^3(\pi - \tau)$ in the retarded correlator.

\subsection{The type IIB scalar and its radial equation}\label{sec:ten}
In Section~\ref{sec:iib}, the correction to $G^R_\beta(\omega, p)$ is
determined by $B_1$ (the coefficient of $r^{-2}$ in the corrected ingoing
wave with its boundary source held fixed). Here, I first obtain the source
$V_{\rm reg}\phi_0$ in the wave equation for that correction. I then use
the integral for $B_1$ to compute the correlator at separated times.

\paragraph{The scalar fluctuation in 10$d$.}
Let $s$ denote the 5$d$ scalar whose radial wave function $\phi(r)$ satisfies
Eq.~\eqref{eq:wave} at infinite 't Hooft coupling, i.e., $(\Box_5 + 4)s = 0$. From the 10$d$ point
of view, exciting this scalar perturbs both the metric and the five-form flux, with the
dependence on the coordinates of the unit five-sphere determined by a scalar harmonic $Y_2$
satisfying
\begin{equation}
 D^2Y_2 = -12Y_2, \qquad \int_{S^5}Y_2^2 = 1 .
\end{equation}
Denote indices on the black hole by $a, b, \ldots$ and indices on the sphere
by $i, j, \ldots$, with $D$ and $\epsilon$ the corresponding covariant
derivatives and volume forms. In one choice of gauge, the metric perturbation
$h$ and the perturbation $\delta F$ of the flux are (see Ref.~\cite{Arutyunov:1999en} for details)
\begin{align}
 h_{ab} &= -\tfrac43sY_2 g_{ab}, \quad h_{ij} = s(4Y_2g_{ij} + \tfrac43 D_iD_jY_2), \quad h_{ai} = 0, \nonumber\\
 \delta F_{abcde} &= -\tfrac{16}3 sY_2\epsilon_{abcde}, \quad
 \delta F_{ijklm} = 16sY_2\epsilon_{ijklm}, \nonumber\\
 \delta F_{abcd i} &= \tfrac43\epsilon_{abcde}D^es \, D_iY_2, \quad
 \delta F_{aijkl} = -\tfrac43D_as \, \epsilon_{ijklm}D^mY_2.
\end{align}
These are, explicitly, the fields that need to be substituted into the eight-derivative term
$\mathcal W$ in Eq.~\eqref{eq:IIB}. Its dependence on the five-form is
through the tensor \cite{Paulos:2008tn}
\begin{equation}
 \mathcal T_{ABCDEF} = \mathbb P\left[
 i\nabla_A F^+_{BCDEF} + \frac{F^+_{ABCMN}F^{+MN}_{DEF} - 3F^+_{ABFMN}F^{+MN}_{DEC}}{16}
 \right].
\end{equation}
Here, $F^+ = (F_5+*F_5)/2$. The projection $\mathbb P$ antisymmetrises
each triple of indices, makes the expression symmetric under exchange
of the triples and selects its traceless, self-dual part.

On the background, $\mathcal T = 0$, the Weyl tensor $C$ is of order $\mu$
and $\mathcal W = 180\mu^4/r^{16}$. To obtain the term of order $\mu^2s^2$
in the action, two of the four tensors in $\mathcal W$ must be background
Weyl tensors. The other two are varied to first order in $s$. Thus, only
the terms $C^4$, $C^3\mathcal T$ and $C^2\mathcal T^2$ in the action
contribute at this order.

Consider, for example, the term with four spatial derivatives along
the hyperbolic directions. For a wave with local spatial momentum $k_H$
in an orthonormal frame on $H^3$, these derivatives give a factor $k_H^4$.
Substituting the fluctuations above in the contractions of
Ref.~\cite{Paulos:2008tn}, the corresponding term in the action is
\begin{equation}\label{angular_integral_app}
 \int_{S^5} \mathcal W^{(2)}
 = \frac{\mu^2}{r^8}k_H^4s^2
 \int_{S^5} \left[-512Y_2^2 + \frac{128}3|DY_2|^2 + \frac{64}3|D_iD_jY_2|^2\right] + \cdots .
\end{equation}
Here, $\mathcal W^{(2)}$ denotes the part quadratic in $s$. The three integrals can be
evaluated using the harmonic equation for $Y_2$.
Integrating by parts gives $\int_{S^5}|DY_2|^2 = -\int_{S^5}Y_2D^2Y_2 = 12$.
For the Hessian, commuting the derivatives on $D_iY_2$ produces the Ricci
tensor of the unit five-sphere, $R_{ij} = 4g_{ij}$, and hence,
\begin{equation}
 \int_{S^5}|D_iD_jY_2|^2
  = \int_{S^5} \big[(D^2Y_2)^2 - 4|DY_2|^2\big]
  = 12^2 - 4\cdot 12 = 96 .
\end{equation}
The angular factor (the integral on the right-hand side of Eq.~\eqref{angular_integral_app})
is therefore, term-by-term, $-512 + (128/3)12 + (64/3)96 = 2048$.
To pass from the action to the wave equation, varying $s^2$ gives a
factor of two, the action in Eq.~\eqref{eq:IIB} supplies a factor of $1/8$
after $\zeta(3)\lambda^{-3/2}$ is taken out, and the free kinetic
coefficient is $256/3$. Together these give $2(2048)/[8(256/3)] = 6$.
Since the hyperbolic Laplacian has eigenvalue $-(1 + p^2)$ and the spatial
metric is $r^2dH_3^2$, the highest power of $p$ in $k_H^4$ is $p^4/r^4$.
This accounts for the coefficient and the power of $r$ in the first
term of $V_{\rm rad}$ below.

Collecting also the terms with fewer spatial derivatives, and using the
free equation to eliminate higher radial derivatives at this order, gives
the potential in $\mathcal L_0\widetilde\phi_1 = V_{\rm rad}\phi_0$ before
a change of field variable. In terms of the Euclidean frequency
$\omega_E$ and $f_0 = r^2 - 1$, it is
\begin{align}
 V_{\rm rad} = {}&-\frac{6p^4}{r^{12} }
 +\frac{3(12r^4 - 13r^2 + 3) \omega_E^2}{2r^{10}f_0^2}
 +\frac{(316r^4 -703r^2+ 390)p^2}{2r^{12}f_0}\nonumber\\
 &+\frac{-1392r^8+ 6310r^6 -11015r^4 + 8629r^2 - 2538}{2r^{12} f_0^2}.
 \label{eq:vrad}
\end{align}
Near the horizon, with $y = 1/r^2$, $u = 1 - y$ and
$\omega_E^2 = -\omega^2$, one has
\begin{equation}
 V_{\rm rad} = -\frac{3(1 + \omega^2)}{u^2} + O(u^{-1}).
\end{equation}
For the ingoing wave $\phi_0 \sim (1 - y)^{-i\omega/2}$ at generic
$\omega$, this forces a term proportional to $1/u$ in $\widetilde\phi_1/\phi_0$. To remove it, write $\phi_0 = yh_0$,
$\widetilde\phi_1 = y\widetilde h_1$ and define
\begin{equation}
 \phi_1 = y\left[\widetilde h_1 - \frac32\left(vP\,\partial_y h_0
          -\frac12 P(\partial_y v)h_0\right)\right], \qquad
 P = y(1 - y), \qquad v = \frac{y^4}{1 - y}.
\end{equation}
This substitution is singular at the horizon and is used only at first
order in the correction. To see how the ingoing condition is implemented,
first work at generic complex $\omega$ with $\Im\omega > 2$.
On the ingoing branch, the term forced by the source and the term
that we subtract are, respectively,
\begin{align}
 \frac{\widetilde\phi_1}{\phi_0} &=
 -\frac{3(1 - i\omega)}{4u} + O(1), \\
 \frac32\left(vP\,\frac{\partial_y h_0}{h_0}
          -\frac12 P\,\partial_y v\right)
 &= \frac32\left(\frac{i\omega}{2u} - \frac{1}{2u}\right) + O(1).
\end{align}
The two poles thus cancel, so that $\phi_1/\phi_0$ is regular on
the ingoing branch. Acting on the ingoing wave, radial derivatives and multiplication by
functions meromorphic at $u = 0$ can shift the power $-i\omega/2$ by
integers only. They cannot generate the outgoing power $i\omega/2$
when $i\omega\notin\mathbb Z$.
At the boundary,
$\phi_1 - \widetilde\phi_1 = O(y^5\ln y)$, leaving both the source and $B_1$
unchanged. Substitution gives
Eq.~\eqref{eq:exterior-string-source} with
\begin{equation}
 V_{\rm reg} = -(6p^4 + 195p^2 + 1269)y^6
          +\frac{3169 + 289p^2 - 9\omega^2}{2}\,y^5 - 504y^4 .
\end{equation}

\paragraph{From the radial equation to the correlator.}
Using $y = 1/r^2$ and $\phi_0 = r^{-2}h_0(y)$ in
Eq.~\eqref{eq:exterior-string-integral} gives the correction to the
boundary coefficient as an integral over the unperturbed wave,
\begin{equation}
 B_1 = \int_0^1 dy \, \frac{V_{\rm reg}}{4y} \, h_0(y)^2 .
\end{equation}
To extract its leading pole, we need the term proportional to
$\omega^{10}\partial_{p^2}B_0$. As shown in Section~\ref{sec:iib}, the
factor $\omega^{10}$ gives ten time derivatives of a function with a
simple pole at $t = i\pi$. The radial integrals that supply these powers
of $\omega$ are
\begin{equation}
 M_j = \int_0^1dy \, y^j h_0(y)^2, \qquad M_0 = 4\partial_{p^2}B_0 .
\end{equation}
The second equality follows by differentiating the free wave equation
with respect to $p^2$, as in Section~\ref{sec:iib}.

To express the higher moments in terms of $M_0$, write the same wave
equation as
\begin{equation}
 \partial_y(P\,\partial_y h_0) + Qh_0 = 0,
\end{equation}
where
\begin{equation}
 P = y(1 - y), \qquad Q = \frac{\omega^2}{4(1 - y)} - \frac{1 + p^2}{4} .
\end{equation}
For a weight $v(y)$, differentiate the expression below with respect
to $y$ and use $\partial_y(P \, \partial_y h_0) = -Qh_0$ to eliminate the
second derivative of $h_0$,
\begin{equation}
 v(P \, \partial_y h_0)^2
    - (P \, \partial_y v) \, h_0(P \, \partial_y h_0)
    + \big[vPQ + \tfrac12 P \, \partial_y(P \, \partial_y v)\big]h_0^2 .
\end{equation}
The terms containing $\partial_y h_0$ cancel. At the boundary, $h_0 = \ln y + B_0 + \cdots$
and $P \, \partial_y h_0 \to 1$, so the expression approaches $v(0)$ for the weights
used below. At the horizon, it vanishes if $ \Im\omega$ is
initially taken sufficiently large. Integrating the derivative therefore gives
\begin{equation}
 \int_0^1 dy \, h_0^2 \left[
      2(\partial_y v)P Q + v \, \partial_y(PQ)
      + \tfrac12\partial_y\!\left(P \, \partial_y(P \, \partial_y v)\right)
      \right] = -v(0).
 \label{eq:exterior-moment-identity}
\end{equation}
For $v = y^4/(1 - y)$, the square bracket in
Eq.~\eqref{eq:exterior-moment-identity} equals $(V_{\rm reg} - V_{\rm rad})/(6y)$.
The boundary term vanishes since $v(0) = 0$, while the horizon term is
$O(u^{-1 - i\omega})$ and vanishes for $\Im\omega > 2$. Hence,
\begin{equation}
 \int_0^1 dy\,\frac{V_{\rm rad}}{4y}\,h_0^2
 = \int_0^1 dy\,\frac{V_{\rm reg}}{4y}\,h_0^2
 = B_1, \qquad \Im\omega > 2 .
\end{equation}
The two
integrals for $B_1$ agree on an open set in the upper half-plane and
have the same analytic continuation. In particular, at exceptional
frequencies one must continue the integral before specialising $\omega$.

For $v = y^{j - 1}$, $j \geq 1$, I find
\begin{equation}
 \frac{j(p^2 + j^2)}{2}M_j
 +\frac{2j - 1}{4}\big[\omega^2 - p^2 - 1 - 2j(j - 1)\big]M_{j - 1}
 +\frac{(j - 1)^3}{2}M_{j - 2} = -\delta_{j1},
\end{equation}
where the last term on the left is absent for $j = 1$.
Thus, at each step from $M_{j - 1}$ to
$M_j$, the highest power of $\omega$ multiplying $M_0$ increases by two.
Starting with $M_0$ gives
\begin{equation}
 M_j = (-\omega^2)^j C_j M_0 + \cdots, \qquad
 C_j = \prod_{b = 1}^{j} \frac{2b - 1}{2b(p^2 + b^2)} .
\end{equation}
For example, for $j = 1$, the term with the highest power of $\omega$ is $-\omega^2 M_0/[2(p^2 + 1)]$.

Substituting $V_{\rm reg}$ into the integral for $B_1$ gives
\begin{equation}
 4B_1 = -(6p^4 + 195p^2 + 1269)M_5
        +\frac{3169 + 289p^2 - 9\omega^2}{2}\,M_4 - 504M_3 .
\end{equation}
For the leading pole, it is enough to keep the terms proportional to
$M_5$ and $\omega^2 M_4$. They give
\begin{align}
 B_1 &= -\tfrac14(6p^4 + 195p^2 + 1269)M_5 - \tfrac98\omega^2 M_4 + \cdots\\
 &= \omega^{10}\partial_{p^2}B_0
    \big[(6p^4 + 195p^2 + 1269)C_5 - \tfrac92 C_4\big] + \cdots .
\end{align}
Expanding the square bracket in partial fractions gives precisely
$\sum_{b = 1}^5s_b/(p^2 + b^2)$ in Eq.~\eqref{eq:exterior-string-weights}.
The residue at $t = i\pi$ depends only on $\sum_b(-1)^b s_b$. In fact,
for a general polynomial $Ap^4 + Bp^2 + C$ multiplying $C_5$ and a term
$-D C_4$, the same partial fractions give
\begin{equation}
 \sum_{b = 1}^5(-1)^b s_b = -\frac{76A - 7B + C - 20D}{5760}.
\end{equation}
For the wave equation above, $76(6) - 7(195) + 1269 - 20(9/2) = 270$, giving
$-3/64$. It is this single combination of radial coefficients that is
tested by the agreement of the two calculations of the eleventh-order pole.

To compare the full correlators, I retain all terms in the recurrence
and decompose the coefficient of $\partial_{p^2}B_0$ in $B_1$ into
partial fractions in $p^2$. Denote the residue at $p^2 = -b^2$ by $A_b(\omega^2)$,
so that, up to terms which do not contribute at separated times,
\begin{equation}
 B_1 = \partial_{p^2}B_0\sum_{b = 1}^5\frac{A_b(\omega^2)}{p^2 + b^2}
 + \cdots, \qquad A_b(\omega^2) = s_b\omega^{10} + \cdots .
\end{equation}
The polynomial part
gives only contact terms in time after the momentum integral, as in
Section~\ref{sec:einstein}, while the terms independent of $B_0$ and
its derivatives are real for real $\omega$ and $p$. Repeating the
Fourier transform of Section~\ref{sec:iib} with $s_b\omega^{10}$
replaced by $A_b(\omega^2)$ then gives
\begin{equation}
 \left.\partial_\beta^2 \big[G^R_\beta(i\tau)\big]_{O(\alpha'^3)}\right|_{\beta = 2\pi}
 = -\frac{\zeta(3)}{18\pi\lambda^{3/2}}\sum_{b = 1}^5
 A_b(\partial_\tau^2)\left[\frac{\tau e^{-ib\tau}}{\sin\tau}\right].
\end{equation}
Performing the derivatives and summing over $b$, I recover
Eq.~\eqref{eq:closed-contact} for all $0 < \tau < \pi$.

\paragraph{The same interaction in the vacuum four-point function.}
To obtain the correction to the correlator at separated times in Section~\ref{sec:iib}, we also need the contribution of the
eight-derivative interaction to $\mathcal H(U, 1)$. In the reduced Mellin
amplitude of Refs.~\cite{Goncalves:2014ffa,Alday:2023mvu}, this interaction
contributes a constant, $120\zeta(3)/\lambda^{3/2}$. The following
calculation explains why the corresponding function of $U$ is a
derivative of the one-loop box $B(U)$, as stated in Eq.~\eqref{eq:localvertex}.

First, the Mellin transform of $-\ln s/(1 - s)$ is
$\Gamma(a)^2\Gamma(1 - a)^2$ for $0 < \Re a < 1$.
In the box integral in Eq.~\eqref{eq:box}, $s = Uv(1 - v)$. Inserting
the inverse transform and evaluating the remaining integral,
$\int_0^1dv \,[v(1 - v)]^{-a} = \Gamma(1 - a)^2/\Gamma(2 - 2a)$, gives
\begin{equation}
 B(U) = \int\frac{da}{2\pi i} \, U^{-a} \,
       \frac{\Gamma(a)^2\Gamma(1 - a)^4}{\Gamma(2 - 2a)},
 \qquad 0 < \Re a < 1 .
\end{equation}
For the local interaction, $V = 1$ allows one of the two Mellin integrals
in the cited four-point function to be done directly. By Barnes' first lemma, its value is
\begin{equation}
 \int\frac{db}{2\pi i} \, \Gamma(b)^2\Gamma(4 - a - b)^2
    = \frac{\Gamma(4 - a)^4}{\Gamma(8 - 2a)}, \qquad
      0 < \Re b < 4- \Re a .
\end{equation}
The four-point function is therefore
\begin{equation}
 \big[\mathcal H(U, 1)\big]_{O(\alpha'^3)}
 = \frac{120\zeta(3)}{\lambda^{3/2}} \int\frac{da}{2\pi i} \, U^{-a} \,
      \frac{\Gamma(a)^2\Gamma(4 - a)^4}{\Gamma(8 - 2a)},
 \qquad 0 < \Re a < 4 .
\end{equation}
Each integral runs upwards on a vertical line in the indicated strip, where the two sets of
gamma-function poles are on opposite sides.

To compare the two functions of $U$, apply
$L_U = \partial_U(U\partial_U)$ to a single power in the box integral. Since $L_U U^{-a} = a^2
U^{-a - 1}$, three applications give
\begin{equation}
 L_U^3\big[\Gamma(a)^2 U^{-a}\big]
 = a^2(a + 1)^2(a + 2)^2\Gamma(a)^2 U^{-a - 3}
 = \Gamma(a + 3)^2 U^{-a - 3}.
\end{equation}
Relabelling $a + 3$
as $a$ gives the integral for the local interaction, on a line with $3 < \Re a < 4$, inside its strip of convergence. Thus,
\begin{equation}
 \big[\mathcal H(U, 1)\big]_{O(\alpha'^3)}
     = \frac{120\zeta(3)}{\lambda^{3/2}} \, L_U^3 B(U).
\end{equation}
This equality holds before continuing $U$ around zero, so the two orderings required for
$G^R_\beta$ follow from those of the same box computed in Section~\ref{sec:weak-logs}.

\subsection{Convergence of the planar one-loop correlator}\label{app:planar-one-loop}

To obtain the bound in Eq.~\eqref{eq:one-loop-bound}, consider first
the free coefficients $b_j^{(0)}(\beta)$ at fixed dimension $d$.
Wick contracting the two external operators leaves at most four
fields, with derivatives distributed among them. On the sphere of radius $r$ around the OPE origin, we can count
these states by expanding each free field in spherical harmonics.
For example, a scalar harmonic of degree $n$ on $S^3$ has $(n + 1)^2$
components and contributes $n + 1$ to the free dimension. For a term with $k$ fields, we therefore have
\begin{equation}
 \sum_{i = 1}^{k}(n_i + 1) = d, \qquad k \leq 4 .
\end{equation}
With at most four fields there are consequently at most polynomially many choices of degrees
and components, and only finitely many ways to contract the colour indices.

How large can the contribution of a single mode be? Its coefficient is obtained
by integrating the free contractions on the sphere against the
corresponding harmonics. After subtracting the vacuum short-distance
terms, the contractions are distributions of finite order on this
compact sphere. In practice, this means that the integral against a
smooth function is bounded by the size of that function and a fixed
number of its angular derivatives. For a harmonic of degree $n$ each
such derivative costs at most a power of $1 + n$. Both the contribution
per mode and the number of modes at dimension $d$ are thus bounded by
powers of $1 + d$. Evaluating at radius $r$ supplies the factor $r^d$,
so in the notation of Eq.~\eqref{eq:fixed-one-loop}, this gives
\begin{equation}
 \sum_{j:\, d_j = d} |b_j^{(0)}(\beta)|\, r^d \leq C_r(1 + d)^p
\end{equation}
for some finite $C_r$ and $p$. This estimate also holds in the basis
that diagonalises the one-loop dilatation operator.%
\footnote{At fixed $d$, write $b_j^{(0)}r^d = c_j t_j$, where $c_j$
is the coefficient with which the scalar pair creates the normalised
state $j$ on the sphere and $t_j$ is its thermal expectation outside
the sphere, with the radial factors included. The free-field mode
estimate bounds each of these two sets of components by powers of
$d$. An orthonormal change of basis preserves their squared norms,
and the Cauchy-Schwarz inequality gives
\begin{equation*}
 \sum_{j:\,d_j = d} |c_jt_j|
 \leq \left(\sum_{j:\,d_j = d}|c_j|^2\right)^{1/2}
      \left(\sum_{j:\,d_j = d}|t_j|^2\right)^{1/2}.
\end{equation*}
}

At one loop, the dilatation operator acts on two fields at a time and
preserves the total number of fields. For two fields, the possible
eigenvalues of their interaction are proportional to the harmonic
numbers $H_J = \sum_{k = 1}^J 1/k$ \cite{Beisert:2003tq}. For an operator
of free dimension $d_j$, the index $J$ is at most $d_j$, so
$H_J \leq 1 + \ln d_j$. Since we have at most four fields, the number
of pairs cannot grow with $d_j$. Thus, the one-loop anomalous
dimensions $|\gamma_j|$ grow at most logarithmically with $d_j$. Finally, multiplying the
bound on $\sum_{j:\, d_j = d}|b_j^{(0)}|\, r^d$ by
the largest $|\gamma_j|$ at each $d$ and by $(|a|/r)^d$, and
summing over $d \geq d_0$, gives Eq.~\eqref{eq:one-loop-bound}.

\bibliographystyle{JHEP}
\bibliography{references}

\providecommand{\href}[2]{#2}\begingroup\raggedright\begin{thebibliography}{10}

\bibitem{Maldacena:1997re}
J.~M. Maldacena, \emph{{The Large $N$ limit of superconformal field theories
  and supergravity}},
  \href{https://doi.org/10.4310/ATMP.1998.v2.n2.a1}{\emph{Adv. Theor. Math.
  Phys.} {\bfseries 2} (1998) 231}
  [\href{https://arxiv.org/abs/hep-th/9711200}{{\ttfamily hep-th/9711200}}].

\bibitem{Gubser:1998bc}
S.~S. Gubser, I.~R. Klebanov and A.~M. Polyakov, \emph{{Gauge theory
  correlators from noncritical string theory}},
  \href{https://doi.org/10.1016/S0370-2693(98)00377-3}{\emph{Phys. Lett. B}
  {\bfseries 428} (1998) 105}
  [\href{https://arxiv.org/abs/hep-th/9802109}{{\ttfamily hep-th/9802109}}].

\bibitem{Witten:1998qj}
E.~Witten, \emph{{Anti de Sitter space and holography}},
  \href{https://doi.org/10.4310/ATMP.1998.v2.n2.a2}{\emph{Adv. Theor. Math.
  Phys.} {\bfseries 2} (1998) 253}
  [\href{https://arxiv.org/abs/hep-th/9802150}{{\ttfamily hep-th/9802150}}].

\bibitem{Fidkowski:2003nf}
L.~Fidkowski, V.~Hubeny, M.~Kleban and S.~Shenker, \emph{{The Black hole
  singularity in AdS / CFT}},
  \href{https://doi.org/10.1088/1126-6708/2004/02/014}{\emph{JHEP} {\bfseries
  02} (2004) 014} [\href{https://arxiv.org/abs/hep-th/0306170}{{\ttfamily
  hep-th/0306170}}].

\bibitem{Festuccia:2005pi}
G.~Festuccia and H.~Liu, \emph{{Excursions beyond the horizon: Black hole
  singularities in Yang-Mills theories. I.}},
  \href{https://doi.org/10.1088/1126-6708/2006/04/044}{\emph{JHEP} {\bfseries
  04} (2006) 044} [\href{https://arxiv.org/abs/hep-th/0506202}{{\ttfamily
  hep-th/0506202}}].

\bibitem{Ceplak:2024bja}
N.~{\v{C}}eplak, H.~Liu, A.~Parnachev and S.~Valach, \emph{{Black hole
  singularity from OPE}},
  \href{https://doi.org/10.1007/JHEP10(2024)105}{\emph{JHEP} {\bfseries 10}
  (2024) 105} [\href{https://arxiv.org/abs/2404.17286}{{\ttfamily
  2404.17286}}].

\bibitem{Dodelson:2025jff}
M.~Dodelson, C.~Iossa and R.~Karlsson, \emph{{Bouncing off a stringy
  singularity}}, \href{https://doi.org/10.1007/JHEP07(2026)161}{\emph{JHEP}
  {\bfseries 07} (2026) 161}
  [\href{https://arxiv.org/abs/2511.09616}{{\ttfamily 2511.09616}}].

\bibitem{Grozdanov:2026cut}
S.~Grozdanov, S.~Valach and M.~Vrbica, \emph{{Bouncing geodesics, black hole
  singularities, and singularities of thermal correlators}},
  \href{https://doi.org/10.1007/JHEP08(2026)022}{\emph{JHEP} {\bfseries 08}
  (2026) 022} [\href{https://arxiv.org/abs/2603.15598}{{\ttfamily
  2603.15598}}].

\bibitem{Grozdanov:2026ktq}
S.~Grozdanov, V.~Movrin and S.~Valach, \emph{{Bouncing Geodesics,
  Singularities, and the Cavity Thermal Product Formula in Asymptotically Flat
  and de Sitter Black Holes}},
  \href{https://arxiv.org/abs/2606.11297}{{\ttfamily 2606.11297}}.

\bibitem{Afkhami-Jeddi:2025wra}
N.~Afkhami-Jeddi, S.~Caron-Huot, J.~Chakravarty and A.~Maloney, \emph{{Imprint
  of the black hole singularity on thermal two-point functions}},
  \href{https://doi.org/10.1103/1j3s-fzjl}{\emph{Phys. Rev. D} {\bfseries 114}
  (2026) 025005} [\href{https://arxiv.org/abs/2510.21673}{{\ttfamily
  2510.21673}}].

\bibitem{Jia:2025jbi}
H.~F. Jia and M.~Rangamani, \emph{{Thermal spectral function asymptotics and
  black hole singularity in holography}},
  \href{https://doi.org/10.1103/tzm2-jjvg}{\emph{Phys. Rev. D} {\bfseries 114}
  (2026) 046025} [\href{https://arxiv.org/abs/2512.15114}{{\ttfamily
  2512.15114}}].

\bibitem{Jia:2026ryl}
H.~F. Jia and M.~Rangamani, \emph{{Exact holographic thermal spectral
  functions: OPE, non-perturbative corrections, and black hole singularity}},
  \href{https://arxiv.org/abs/2604.10803}{{\ttfamily 2604.10803}}.

\bibitem{Jia:2026qvp}
H.~F. Jia and M.~Rangamani, \emph{{Expiscating the black hole singularity in
  holography}},  \href{https://arxiv.org/abs/2611.13261}{{\ttfamily
  2611.13261}}.

\bibitem{Valach:2026xjk}
S.~Valach and M.~Vrbica, \emph{{The Spectral Anatomy of Complex-Time
  Singularities}},  \href{https://arxiv.org/abs/2611.18520}{{\ttfamily
  2611.18520}}.

\bibitem{Giombi:2026kdz}
S.~Giombi, Y.-Z. Li and J.~Shan, \emph{{Bouncing singularities and thermal
  correlators on line defects}},
  \href{https://doi.org/10.1007/JHEP07(2026)170}{\emph{JHEP} {\bfseries 07}
  (2026) 170} [\href{https://arxiv.org/abs/2603.11012}{{\ttfamily
  2603.11012}}].

\bibitem{Grozdanov:2026lnc}
S.~Grozdanov, V.~Movrin and S.~Valach, \emph{{Quasinormal modes as exterior
  probes of black hole interiors in our Universe}},
  \href{https://arxiv.org/abs/2608.13643}{{\ttfamily 2608.13643}}.

\bibitem{Casini:2011kv}
H.~Casini, M.~Huerta and R.~C. Myers, \emph{{Towards a derivation of
  holographic entanglement entropy}},
  \href{https://doi.org/10.1007/JHEP05(2011)036}{\emph{JHEP} {\bfseries 05}
  (2011) 036} [\href{https://arxiv.org/abs/1102.0440}{{\ttfamily 1102.0440}}].

\bibitem{Son:2002sd}
D.~T. Son and A.~O. Starinets, \emph{{Minkowski space correlators in AdS / CFT
  correspondence: Recipe and applications}},
  \href{https://doi.org/10.1088/1126-6708/2002/09/042}{\emph{JHEP} {\bfseries
  09} (2002) 042} [\href{https://arxiv.org/abs/hep-th/0205051}{{\ttfamily
  hep-th/0205051}}].

\bibitem{Osborn:1993cr}
H.~Osborn and A.~C. Petkou, \emph{{Implications of conformal invariance in
  field theories for general dimensions}},
  \href{https://doi.org/10.1006/aphy.1994.1045}{\emph{Annals Phys.} {\bfseries
  231} (1994) 311} [\href{https://arxiv.org/abs/hep-th/9307010}{{\ttfamily
  hep-th/9307010}}].

\bibitem{Lee:2014zaa}
J.~Lee, A.~Lewkowycz, E.~Perlmutter and B.~R. Safdi, \emph{{R{\'e}nyi entropy,
  stationarity, and entanglement of the conformal scalar}},
  \href{https://doi.org/10.1007/JHEP03(2015)075}{\emph{JHEP} {\bfseries 03}
  (2015) 075} [\href{https://arxiv.org/abs/1407.7816}{{\ttfamily 1407.7816}}].

\bibitem{Gubser:1998nz}
S.~S. Gubser, I.~R. Klebanov and A.~A. Tseytlin, \emph{{Coupling constant
  dependence in the thermodynamics of N=4 supersymmetric Yang-Mills theory}},
  \href{https://doi.org/10.1016/S0550-3213(98)00514-8}{\emph{Nucl. Phys. B}
  {\bfseries 534} (1998) 202}
  [\href{https://arxiv.org/abs/hep-th/9805156}{{\ttfamily hep-th/9805156}}].

\bibitem{Paulos:2008tn}
M.~F. Paulos, \emph{{Higher derivative terms including the Ramond-Ramond
  five-form}}, \href{https://doi.org/10.1088/1126-6708/2008/10/047}{\emph{JHEP}
  {\bfseries 10} (2008) 047} [\href{https://arxiv.org/abs/0804.0763}{{\ttfamily
  0804.0763}}].

\bibitem{Buchel:2004di}
A.~Buchel, J.~T. Liu and A.~O. Starinets, \emph{{Coupling constant dependence
  of the shear viscosity in N=4 supersymmetric Yang-Mills theory}},
  \href{https://doi.org/10.1016/j.nuclphysb.2004.11.055}{\emph{Nucl. Phys. B}
  {\bfseries 707} (2005) 56}
  [\href{https://arxiv.org/abs/hep-th/0406264}{{\ttfamily hep-th/0406264}}].

\bibitem{Grozdanov:2014kva}
S.~Grozdanov and A.~O. Starinets, \emph{{On the universal identity in second
  order hydrodynamics}},
  \href{https://doi.org/10.1007/JHEP03(2015)007}{\emph{JHEP} {\bfseries 03}
  (2015) 007} [\href{https://arxiv.org/abs/1412.5685}{{\ttfamily 1412.5685}}].

\bibitem{Grozdanov:2016vgg}
S.~Grozdanov, N.~Kaplis and A.~O. Starinets, \emph{{From strong to weak
  coupling in holographic models of thermalization}},
  \href{https://doi.org/10.1007/JHEP07(2016)151}{\emph{JHEP} {\bfseries 07}
  (2016) 151} [\href{https://arxiv.org/abs/1605.02173}{{\ttfamily
  1605.02173}}].

\bibitem{Gary:2009ae}
M.~Gary, S.~B. Giddings and J.~Penedones, \emph{{Local bulk S-matrix elements
  and CFT singularities}},
  \href{https://doi.org/10.1103/PhysRevD.80.085005}{\emph{Phys. Rev. D}
  {\bfseries 80} (2009) 085005}
  [\href{https://arxiv.org/abs/0903.4437}{{\ttfamily 0903.4437}}].

\bibitem{Maldacena:2015iua}
J.~Maldacena, D.~Simmons-Duffin and A.~Zhiboedov, \emph{{Looking for a bulk
  point}}, \href{https://doi.org/10.1007/JHEP01(2017)013}{\emph{JHEP}
  {\bfseries 01} (2017) 013}
  [\href{https://arxiv.org/abs/1509.03612}{{\ttfamily 1509.03612}}].

\bibitem{Gross:1987kza}
D.~J. Gross and P.~F. Mende, \emph{{The High-Energy Behavior of String
  Scattering Amplitudes}},
  \href{https://doi.org/10.1016/0370-2693(87)90355-8}{\emph{Phys. Lett. B}
  {\bfseries 197} (1987) 129}.

\bibitem{Buric:2026qsp}
I.~Buri{\'c}, C.-M. Chang, I.~Gusev, E.~Helfenberger, A.~Parnachev and
  M.~Rangamani, \emph{{Thermal two-point functions in SYK and complex-time
  singularities}}, \href{https://doi.org/10.1007/JHEP10(2026)228}{\emph{JHEP}
  {\bfseries 10} (2026) 228}
  [\href{https://arxiv.org/abs/2607.05258}{{\ttfamily 2607.05258}}].

\bibitem{Buric:2026sit}
I.~Buri{\'c}, I.~Gusev and A.~Parnachev, \emph{{Stringy resolution of bouncing
  singularities}},  \href{https://arxiv.org/abs/2610.12311}{{\ttfamily
  2610.12311}}.

\bibitem{Komargodski:2026oob}
Z.~Komargodski, \emph{{Fate of Bouncing Singularities at Finite $G_N$}},
  \href{https://arxiv.org/abs/2609.31309}{{\ttfamily 2609.31309}}.

\bibitem{Liu:2026luf}
M.-X. Liu and S.-M. Ruan, \emph{{Smoothing the Bouncing-Geodesic Singularity in
  AdS/CFT}},  \href{https://arxiv.org/abs/2611.03347}{{\ttfamily 2611.03347}}.

\bibitem{Aharony:1999ti}
O.~Aharony, S.~S. Gubser, J.~M. Maldacena, H.~Ooguri and Y.~Oz, \emph{{Large N
  field theories, string theory and gravity}},
  \href{https://doi.org/10.1016/S0370-1573(99)00083-6}{\emph{Phys. Rept.}
  {\bfseries 323} (2000) 183}
  [\href{https://arxiv.org/abs/hep-th/9905111}{{\ttfamily hep-th/9905111}}].

\bibitem{Dodelson:2023vrw}
M.~Dodelson, C.~Iossa, R.~Karlsson and A.~Zhiboedov, \emph{{A thermal product
  formula}}, \href{https://doi.org/10.1007/JHEP01(2024)036}{\emph{JHEP}
  {\bfseries 01} (2024) 036}
  [\href{https://arxiv.org/abs/2304.12339}{{\ttfamily 2304.12339}}].

\bibitem{Arnaudo:2026tcy}
P.~Arnaudo and B.~Withers, \emph{{Bouncing singularities in Schwarzschild: a
  geometric origin of the QNM convergence region}},
  \href{https://arxiv.org/abs/2605.16489}{{\ttfamily 2605.16489}}.

\bibitem{Saha:2026ows}
A.~P. Saha and P.~Shivanna, \emph{{Asymptotic expansion of cavity Quasi-Normal
  Modes in Schwarzschild de-Sitter black hole}},
  \href{https://arxiv.org/abs/2609.29243}{{\ttfamily 2609.29243}}.

\bibitem{Barrat:2026jfg}
J.~Barrat, D.~N. Bozkurt, E.~Marchetto, A.~Miscioscia and E.~Pomoni,
  \emph{{Analytic thermal bootstrap in momentum space: From thermal OPE to
  QNMs}},  \href{https://arxiv.org/abs/2607.24919}{{\ttfamily 2607.24919}}.

\bibitem{Caron-Huot:2022sdy}
S.~Caron-Huot, F.~Coronado, A.-K. Trinh and Z.~Zahraee, \emph{{Bootstrapping $
  \mathcal{N} $ = 4 sYM correlators using integrability}},
  \href{https://doi.org/10.1007/JHEP02(2023)083}{\emph{JHEP} {\bfseries 02}
  (2023) 083} [\href{https://arxiv.org/abs/2207.01615}{{\ttfamily
  2207.01615}}].

\bibitem{Drummond:2013nda}
J.~Drummond, C.~Duhr, B.~Eden, P.~Heslop, J.~Pennington and V.~A. Smirnov,
  \emph{{Leading singularities and off-shell conformal integrals}},
  \href{https://doi.org/10.1007/JHEP08(2013)133}{\emph{JHEP} {\bfseries 08}
  (2013) 133} [\href{https://arxiv.org/abs/1303.6909}{{\ttfamily 1303.6909}}].

\bibitem{Korchemsky:2015ssa}
G.~P. Korchemsky and E.~Sokatchev, \emph{{Four-point correlation function of
  stress-energy tensors in $ \mathcal{N}=4 $ superconformal theories}},
  \href{https://doi.org/10.1007/JHEP12(2015)133}{\emph{JHEP} {\bfseries 12}
  (2015) 133} [\href{https://arxiv.org/abs/1504.07904}{{\ttfamily
  1504.07904}}].

\bibitem{Arutyunov:1999en}
G.~Arutyunov and S.~Frolov, \emph{{Some cubic couplings in type IIB
  supergravity on $\mathrm{AdS}_5\times S^5$ and three point functions in
  SYM(4) at large N}},
  \href{https://doi.org/10.1103/PhysRevD.61.064009}{\emph{Phys. Rev. D}
  {\bfseries 61} (2000) 064009}
  [\href{https://arxiv.org/abs/hep-th/9907085}{{\ttfamily hep-th/9907085}}].

\bibitem{Galante:2013wta}
D.~A. Galante and R.~C. Myers, \emph{{Holographic R{\'e}nyi entropies at finite
  coupling}}, \href{https://doi.org/10.1007/JHEP08(2013)063}{\emph{JHEP}
  {\bfseries 08} (2013) 063} [\href{https://arxiv.org/abs/1305.7191}{{\ttfamily
  1305.7191}}].

\bibitem{Chen:2026efa}
H.-Y. Chen, Y.~Hikida and Y.~Koga, \emph{{Quasinormal modes, complex null
  geodesics and singularity resolution in regular AdS black holes}},
  \href{https://arxiv.org/abs/2610.30915}{{\ttfamily 2610.30915}}.

\bibitem{Goncalves:2014ffa}
V.~Gon{\c{c}}alves, \emph{{Four point function of $\mathcal{N}=4$ stress-tensor
  multiplet at strong coupling}},
  \href{https://doi.org/10.1007/JHEP04(2015)150}{\emph{JHEP} {\bfseries 04}
  (2015) 150} [\href{https://arxiv.org/abs/1411.1675}{{\ttfamily 1411.1675}}].

\bibitem{Alday:2023mvu}
L.~F. Alday and T.~Hansen, \emph{{The AdS Virasoro-Shapiro amplitude}},
  \href{https://doi.org/10.1007/JHEP10(2023)023}{\emph{JHEP} {\bfseries 10}
  (2023) 023} [\href{https://arxiv.org/abs/2306.12786}{{\ttfamily
  2306.12786}}].

\bibitem{Okuda:2010ym}
T.~Okuda and J.~Penedones, \emph{{String scattering in flat space and a scaling
  limit of Yang-Mills correlators}},
  \href{https://doi.org/10.1103/PhysRevD.83.086001}{\emph{Phys. Rev. D}
  {\bfseries 83} (2011) 086001}
  [\href{https://arxiv.org/abs/1002.2641}{{\ttfamily 1002.2641}}].

\bibitem{Green:1987sp}
M.~B. Green, J.~H. Schwarz and E.~Witten, \emph{{SUPERSTRING THEORY. VOL. 1:
  INTRODUCTION}}, Cambridge Monographs on Mathematical Physics. 7, 1988.

\bibitem{Caron-Huot:2024tzr}
S.~Caron-Huot, F.~Coronado and Z.~Zahraee, \emph{{Bootstrapping $ \mathcal{N} $
  = 4 sYM correlators using integrability and localization}},
  \href{https://doi.org/10.1007/JHEP05(2025)220}{\emph{JHEP} {\bfseries 05}
  (2025) 220} [\href{https://arxiv.org/abs/2412.00249}{{\ttfamily
  2412.00249}}].

\bibitem{Alday:2023pzu}
L.~F. Alday, T.~Hansen and M.~Nocchi, \emph{{High Energy String Scattering in
  AdS}}, \href{https://doi.org/10.1007/JHEP02(2024)089}{\emph{JHEP} {\bfseries
  02} (2024) 089} [\href{https://arxiv.org/abs/2312.02261}{{\ttfamily
  2312.02261}}].

\bibitem{Pappadopulo:2012jk}
D.~Pappadopulo, S.~Rychkov, J.~Espin and R.~Rattazzi, \emph{{OPE Convergence in
  Conformal Field Theory}},
  \href{https://doi.org/10.1103/PhysRevD.86.105043}{\emph{Phys. Rev. D}
  {\bfseries 86} (2012) 105043}
  [\href{https://arxiv.org/abs/1208.6449}{{\ttfamily 1208.6449}}].

\bibitem{Iliesiu:2018fao}
L.~Iliesiu, M.~Kolo{\u{g}}lu, R.~Mahajan, E.~Perlmutter and D.~Simmons-Duffin,
  \emph{{The Conformal Bootstrap at Finite Temperature}},
  \href{https://doi.org/10.1007/JHEP10(2018)070}{\emph{JHEP} {\bfseries 10}
  (2018) 070} [\href{https://arxiv.org/abs/1802.10266}{{\ttfamily
  1802.10266}}].

\bibitem{Beisert:2003tq}
N.~Beisert, \emph{{The Complete One-Loop Dilatation Operator of N=4 Super
  Yang-Mills Theory}},
  \href{https://doi.org/10.1016/j.nuclphysb.2003.10.019}{\emph{Nucl. Phys. B}
  {\bfseries 676} (2004) 3}
  [\href{https://arxiv.org/abs/hep-th/0307015}{{\ttfamily hep-th/0307015}}].

\bibitem{Baccianti:2025whd}
M.~M. Baccianti, L.~Eberhardt and S.~Mizera, \emph{{One-loop four-graviton
  string amplitude at finite $\alpha'$}},
  \href{https://doi.org/10.21468/SciPostPhys.20.2.052}{\emph{SciPost Phys.}
  {\bfseries 20} (2026) 052}
  [\href{https://arxiv.org/abs/2507.22105}{{\ttfamily 2507.22105}}].

\bibitem{Green:1997tv}
M.~B. Green and M.~Gutperle, \emph{{Effects of D instantons}},
  \href{https://doi.org/10.1016/S0550-3213(97)00269-1}{\emph{Nucl. Phys. B}
  {\bfseries 498} (1997) 195}
  [\href{https://arxiv.org/abs/hep-th/9701093}{{\ttfamily hep-th/9701093}}].

\bibitem{Green:1998by}
M.~B. Green and S.~Sethi, \emph{{Supersymmetry constraints on type IIB
  supergravity}}, \href{https://doi.org/10.1103/PhysRevD.59.046006}{\emph{Phys.
  Rev. D} {\bfseries 59} (1999) 046006}
  [\href{https://arxiv.org/abs/hep-th/9808061}{{\ttfamily hep-th/9808061}}].

\bibitem{Chester:2019jas}
S.~M. Chester, M.~B. Green, S.~S. Pufu, Y.~Wang and C.~Wen, \emph{{Modular
  invariance in superstring theory from $ \mathcal{N} $ = 4 super-Yang-Mills}},
  \href{https://doi.org/10.1007/JHEP11(2020)016}{\emph{JHEP} {\bfseries 11}
  (2020) 016} [\href{https://arxiv.org/abs/1912.13365}{{\ttfamily
  1912.13365}}].

\bibitem{Baccianti:2026lpc}
M.~M. Baccianti, L.~Eberhardt and S.~Mizera, \emph{{Precision asymptotics of
  string amplitudes}},  \href{https://arxiv.org/abs/2601.09707}{{\ttfamily
  2601.09707}}.

\bibitem{Alday:2016bkq}
L.~F. Alday and G.~P. Korchemsky, \emph{{On instanton effects in the operator
  product expansion}},
  \href{https://doi.org/10.1007/JHEP05(2017)049}{\emph{JHEP} {\bfseries 05}
  (2017) 049} [\href{https://arxiv.org/abs/1610.01425}{{\ttfamily
  1610.01425}}].

\bibitem{Agmon:2022vdj}
N.~B. Agmon, B.~Balthazar, M.~Cho, V.~A. Rodriguez and X.~Yin,
  \emph{{D-instanton Effects in Type IIB String Theory}},
  \href{https://arxiv.org/abs/2205.00609}{{\ttfamily 2205.00609}}.

\bibitem{Batra:2026gbq}
G.~Batra, A.~Levine and S.~H. Shenker, \emph{{A backreacted bouncing geodesic
  in 2D}},  \href{https://arxiv.org/abs/2609.32071}{{\ttfamily 2609.32071}}.

\bibitem{Dodelson:2020lal}
M.~Dodelson and H.~Ooguri, \emph{{Singularities of thermal correlators at
  strong coupling}},
  \href{https://doi.org/10.1103/PhysRevD.103.066018}{\emph{Phys. Rev. D}
  {\bfseries 103} (2021) 066018}
  [\href{https://arxiv.org/abs/2010.09734}{{\ttfamily 2010.09734}}].

\bibitem{Almheiri:2026krv}
A.~Almheiri and Y.~Liu, \emph{{Many backreacted bouncing geodesics in JT
  gravity}},  \href{https://arxiv.org/abs/2612.00662}{{\ttfamily 2612.00662}}.

\bibitem{Hartnoll:2026vhu}
S.~A. Hartnoll and A.~Zhiboedov, \emph{{Can one hear the shape of a black hole
  singularity?}},  \href{https://arxiv.org/abs/2609.07514}{{\ttfamily
  2609.07514}}.

\bibitem{Ceplak:2026ard}
N.~{\v{C}}eplak and S.~Valach, \emph{{Where's Kasner? OPE Signature of Kasner
  Exponents}},  \href{https://arxiv.org/abs/2609.23776}{{\ttfamily
  2609.23776}}.

\bibitem{Coviello:2026tol}
C.~Coviello, A.~Gupta, R.~A. Hennigar, K.~Shi and A.~Svesko, \emph{{Looking
  inside a quantum black hole}},
  \href{https://arxiv.org/abs/2609.20788}{{\ttfamily 2609.20788}}.

\bibitem{Chakravarty:2026fdm}
J.~Chakravarty and Y.~Zigdon, \emph{{A signature of the timelike singularity in
  holography}},  \href{https://arxiv.org/abs/2610.30134}{{\ttfamily
  2610.30134}}.

\bibitem{Oh:2026qcm}
H.~Oh, \emph{{Spectral function, OPE, and QNMs detect different singular points
  of black branes with unequal R-charges}},
  \href{https://arxiv.org/abs/2611.10998}{{\ttfamily 2611.10998}}.

\end{thebibliography}\endgroup
\end{document}